\documentclass[twocolumn]{aastex701}

\usepackage{xcolor}
\usepackage{amsmath}

\newif\iffinalrun \finalrunfalse

\shorttitle{Inference of radiation belt transport}
\shortauthors{Vieira et al.}
\submitjournal{ApJS}

\begin{document}

\title{FIRE: Physics-Informed Inference of Fokker--Planck Transport Coefficients for Outer Radiation Belt Electrons from Van Allen Probes Observations}

\author[0000-0002-9376-475X]{Luis Eduardo Antunes Vieira}
\affiliation{Instituto Nacional de Pesquisas Espaciais (INPE), Av.\ dos Astronautas 1758, S\~ao Jos\'e dos Campos, SP 12227-010, Brazil}
\email{luis.vieira@inpe.br}

\author[0000-0002-2904-6411]{Jos\'e Paulo Marchezi}
\affiliation{Instituto Nacional de Pesquisas Espaciais (INPE), Av.\ dos Astronautas 1758, S\~ao Jos\'e dos Campos, SP 12227-010, Brazil}
\email{jose.marchezi@inpe.br}

\author[0000-0002-8822-5030]{Ligia Alves da Silva}
\affiliation{Instituto Nacional de Pesquisas Espaciais (INPE), Av.\ dos Astronautas 1758, S\~ao Jos\'e dos Campos, SP 12227-010, Brazil}
\email{ligia.silva@inpe.br}

\author[0000-0002-8064-5030]{Paulo Ricardo Jauer}
\affiliation{Instituto Nacional de Pesquisas Espaciais (INPE), Av.\ dos Astronautas 1758, S\~ao Jos\'e dos Campos, SP 12227-010, Brazil}
\email{paulo.jauer@inpe.br}

\author[0000-0002-5680-7271]{Livia Ribeiro Alves}
\affiliation{Instituto Nacional de Pesquisas Espaciais (INPE), Av.\ dos Astronautas 1758, S\~ao Jos\'e dos Campos, SP 12227-010, Brazil}
\email{livia.alves@inpe.br}

\author[0000-0002-2514-1200]{Marcos Vinicius Dias Silveira}
\affiliation{Instituto Nacional de Pesquisas Espaciais (INPE), Av.\ dos Astronautas 1758, S\~ao Jos\'e dos Campos, SP 12227-010, Brazil}
\email{marcos.silveira@inpe.br}

\author[0000-0001-7294-7963]{Vitor M. Souza}  %
\affiliation{Instituto Federal de Educa\c{c}\~ao, Ci\^encia e Tecnologia da Bahia (IFBA), Brazil}
\email{vitor.moura@ifba.edu.br}

\author[0009-0007-2353-2594]{Fernando L. Guarnieri}
\affiliation{Instituto Nacional de Pesquisas Espaciais (INPE), Av.\ dos Astronautas 1758, S\~ao Jos\'e dos Campos, SP 12227-010, Brazil}
\email{fernando.guarnieri@inpe.br}

\author[0000-0002-4819-1884]{Paulo J. A. Sim\~oes}
\affiliation{Center for Radio Astronomy and Astrophysics Mackenzie (CRAAM), Engineering School, Mackenzie Presbyterian University S\~ao Paulo, Brazil}
\affiliation{School of Physics and Astronomy, University of Glasgow, Glasgow G12 8QQ, United Kingdom}
\email{paulo@craam.mackenzie.br}

\author[0000-0002-9155-8039]{David B. Jess}
\affiliation{Astrophysics Research Centre, School of Mathematics and Physics, Queen's University Belfast, Belfast, BT7 1NN, UK}
\email{d.jess@qub.ac.uk}

\author[0000-0002-6914-5799]{Claudia Medeiros}
\affiliation{Instituto Nacional de Pesquisas Espaciais (INPE), Av.\ dos Astronautas 1758, S\~ao Jos\'e dos Campos, SP 12227-010, Brazil}
\email{claudia.medeiros@inpe.br}

\author[0000-0002-8332-6051]{Daniele da Silva F. Medeiros}
\affiliation{Instituto Nacional de Pesquisas Espaciais (INPE), Av.\ dos Astronautas 1758, S\~ao Jos\'e dos Campos, SP 12227-010, Brazil}
\email{daniele.medeiros@inpe.br}

\author[0000-0002-5038-4255]{Tiago M. Ferrer}
\affiliation{Center for Radio Astronomy and Astrophysics Mackenzie (CRAAM), Engineering School, Mackenzie Presbyterian University S\~ao Paulo, Brazil}
\affiliation{FIAP, Avenida Lins de Vasconcelos, 1222, Aclima\c{c}\~ao, S\~ao Paulo - SP, CEP: 01538-001, Brazil}
\email{ferrertiago@gmail.com}

\author[0000-0002-4361-6492]{Alisson Dal Lago}
\affiliation{Instituto Nacional de Pesquisas Espaciais (INPE), Av.\ dos Astronautas 1758, S\~ao Jos\'e dos Campos, SP 12227-010, Brazil}
\email{alisson.dallago@inpe.br}

\author[0000-0002-4839-4614]{Hui Li}
\affiliation{State Key Laboratory of Space Weather and Solar Activities, National Space Science Center, Chinese Academy of Sciences, Beijing, China}
\email{hli@nssc.ac.cn}

\author[0000-0002-8351-6779]{Ezequiel Echer}
\affiliation{Instituto Nacional de Pesquisas Espaciais (INPE), Av.\ dos Astronautas 1758, S\~ao Jos\'e dos Campos, SP 12227-010, Brazil}
\email{ezequiel.echer@inpe.br}

\author[0000-0002-9165-9489]{Franciele Carlesso}
\affiliation{Instituto Nacional de Pesquisas Espaciais (INPE), Av.\ dos Astronautas 1758, S\~ao Jos\'e dos Campos, SP 12227-010, Brazil}
\email{franciele.carlesso@inpe.br}

\author[0000-0002-9098-8221]{Adriany Rodrigues Barbosa}
\affiliation{Instituto Nacional de Pesquisas Espaciais (INPE), Av.\ dos Astronautas 1758, S\~ao Jos\'e dos Campos, SP 12227-010, Brazil}
\email{adriany.barbosa@inpe.br}

\author{Ivana Yoshie Sumida}
\affiliation{Instituto Nacional de Pesquisas Espaciais (INPE), Av.\ dos Astronautas 1758, S\~ao Jos\'e dos Campos, SP 12227-010, Brazil}
\email{ivana.yoshie@inpe.br}

\author[0000-0002-6508-3746]{Bruno Fernandes Garcia}
\affiliation{Instituto Nacional de Pesquisas Espaciais (INPE), Av.\ dos Astronautas 1758, S\~ao Jos\'e dos Campos, SP 12227-010, Brazil}
\email{bruno.garcia@inpe.br}

\author[0009-0005-5055-7557]{Jos\'e Matheus Rocha}
\affiliation{Instituto Nacional de Pesquisas Espaciais (INPE), Av.\ dos Astronautas 1758, S\~ao Jos\'e dos Campos, SP 12227-010, Brazil}
\email{jose.matheus@inpe.br}

\author[0000-0002-0334-1500]{Idowu Raji}
\affiliation{Instituto Nacional de Pesquisas Espaciais (INPE), Av.\ dos Astronautas 1758, S\~ao Jos\'e dos Campos, SP 12227-010, Brazil}
\email{idowu.raji@inpe.br}

\correspondingauthor{Luis Eduardo Antunes Vieira}

\begin{abstract}
Relativistic electrons in the outer radiation belt are shaped by radial transport, local acceleration, and loss, observed only through their net effect on the flux. We present FIRE (Fokker--Planck Inference of Radiation-belt Electrons), a physics-informed neural network, conditioned on the solar wind and geomagnetic state, that reconstructs the electron flux from 0.24 to 4.2 MeV over 2014 to 2016 as a function of L-shell, local time, pitch angle, energy, and time from the Van Allen Probes, and returns the fields of the Fokker--Planck equation: three diffusion coefficients, a source rate, and a lifetime. It reproduces the assimilated relativistic fluxes with prediction efficiencies of 0.94 to 0.97 and a withheld channel with 0.89, and follows GOES fluxes at geosynchronous orbit, outside its domain, with dayside correlations of 0.73 to 0.89. In the September 2014 storm, a dropout and a recovery in a high-speed stream, the radial diffusion coefficient and the lifetime remain at their priors, the source is not used, and energy diffusion feeds the recovery at ten times the rate of radial transport, a partition set by the fields left free, not a measurement of local acceleration. The reconstructed phase space density develops an internal maximum at \(L^{*} \approx 5.2\) during the recovery, as observed. The inferred radial diffusion coefficient matches in level that derived from ground magnetometer power, and follows that of a global magnetohydrodynamic simulation across two shocks but not during the stream. The flux alone does not determine the transport coefficients; that requires wave and precipitation measurements.

\end{abstract}


\section{Introduction}\label{sec:1}

Charged particles trapped in a dipole-like magnetic field, gyrating about the field lines, bouncing between mirror points and azimuthally drifting around the body, form radiation belts wherever a magnetized object sustains a magnetic field intense enough to confine them. All five strongly magnetized planets of the solar system have relativistic electron belts \citep{mauk2010}; those of Jupiter contain electrons of tens of MeV, observed through their synchrotron emission \citep{bolton2002}. The same emission has now resolved a radiation belt around an ultra-cool dwarf \citep{kao2023,climent2023}, and the non-thermal radio luminosity of well-ordered magnetospheres (i.e., dominated by a dipolar field) follows a single scaling relation from early-type magnetic stars to brown dwarfs and Jupiter, which points to a common mechanism for the production of relativistic electrons in stable, rotating magnetospheres \citep{leto2021}. On the Sun, electrons accelerated in flares are trapped between the mirror points of closed coronal loops and precipitate from them as they are scattered \citep{melrose1976,Hamilton1990ApJ...354..726H,Allred2020ApJ...902...16A,Simoes2024MNRAS.532..705S}, the same competition between trapping and loss that sets the lifetime of the radiation belt electrons. Outside the solar system and on the Sun the trapped population is known only through its radiation, integrated along the line of sight, and at the other planets, in our Solar System, through flybys and a few orbiters. The Earth's radiation belts are the one case in which the flux of the trapped particles is measured \textit{in situ}, resolved in energy, pitch angle and time, over years, so that the transport, acceleration and loss that shape it can be tested quantitatively.

Earth's outer radiation belt, at roughly 3 to 7 Earth radii in the equatorial plane, is populated by relativistic electrons whose differential flux varies by several orders of magnitude, with depletions of one to three orders within hours and recoveries over days \citep{baker2008,turner2012}. These electrons drive deep dielectric charging and total ionizing dose in spacecraft, with consequences that range from anomalies to the loss of missions \citep{wrenn1996,horne2013,baker2018}, and their precipitation into the atmosphere depletes mesospheric ozone \citep{andersson2014}. Reconstructing the electron population as a function of position, energy, pitch angle and time, and ultimately predicting it, is therefore an objective of both magnetospheric physics and operational space weather, but \textit{in situ} measurements sample it sparsely: even the two Van Allen Probes observe a single point in \(L\)-shell, local time and pitch angle at each instant.

The flux is shaped by a competition among radial transport, local acceleration and loss, driven by different solar wind structures. Interplanetary coronal mass ejections (ICMEs) drive rapid storm main phases, during which magnetopause shadowing, outward radial diffusion driven by ultra-low-frequency (ULF) waves, scattering by electromagnetic ion cyclotron (EMIC) waves and interactions with whistler-mode chorus deplete the outer belt by one to two orders of magnitude within hours \citep{alves2016,alves2017,dasilva2020,medeiros2019}. The depletion may or may not be followed by an enhancement within hours \citep{dasilva2020,dasilva2023}. High-speed solar wind streams (HSSs) sustain the electron flux recovery phases of several days during which inward radial diffusion, driven by ULF wave power in the Pc4 to Pc5 bands, carries seed electrons to progressively lower \(L\)-shells and to multi-MeV energies \citep{dasilva2019,dasilva2021,marchezi2022}, while local acceleration by chorus waves dominates at high \(L\) at the onset of the enhancement \citep{dasilva2021}. Superposed-epoch analyses of Van Allen Probes data associate outer belt relativistic electron flux enhancements with southward interplanetary magnetic field \citep{souza2017acceleration}, elevated Kp and enhanced solar wind speed, with temporal and radial signatures that differ between ICME and HSS drivers \citep{marchezi2022,dasilva2023}.

The mapping from solar wind driver to radiation belt response is, however, neither one-to-one nor memoryless. Geomagnetic storms of similar intensity can increase the relativistic electron flux, decrease it or leave it unchanged \citep{reeves2003}. The binary ICME/HSS classification is itself an idealization: a substantial fraction of the most geoeffective events are compound structures, a shock followed by an ejecta compressed by, or overtaking, a co-rotating stream or a second ejection, with southward fields in the sheath, in the ejecta and in the compressed trailing region \citep{vieira2002,lugaz2017}. The ring current response to a given interval of southward interplanetary magnetic field (IMF) depends on the state established by the preceding structure \citep{kozyra1998}, and sheath fields drive the ring current faster than the fields of magnetic clouds \citep{vieira2004}. The indices that summarize the geomagnetic state are imperfect descriptors as well: the short-period content of the symmetric ring-current index SYM-H, which enters our model both as a driver and in the adiabatic correction of the time derivative, is biased by localized partial-ring and field-aligned currents \citep{vieira2003}. The event analyzed in this paper, 8 to 28 September 2014, is such a compound sequence: two interplanetary shocks and a magnetic cloud, followed a week later by a co-rotating interaction region and a high-speed stream. Because our model is conditioned on the solar wind and geomagnetic state at the time of evaluation, the memory of the driver-to-response relation is a limit to which we return when we assess that conditioning.

The theoretical framework for these processes in the radiation belt is the Fokker--Planck equation for the phase space density \(f\) \citep{schulz1974}. In its bounce- and drift-averaged form, with diffusion in the McIlwain parameter \(L\), in equatorial pitch angle and in energy, together with a source and a loss term, it describes radial transport by ULF waves that violate the third adiabatic invariant and local scattering by whistler-mode chorus, plasmaspheric hiss and EMIC waves that violate the first and second invariants \citep{koskinen2022physics}. The physical content of the problem resides in its coefficients, none of which is observed directly. The forward-modeling codes in current use, VERB (Versatile Electron Radiation Belt) \citep{shprits2009,subbotin2009,subbotin2010}, Salammb\^o \citep{beutier1995}, the BAS-RBM (British Antarctic Survey-Radiation Belt Model) \citep{glauert2014} and DREAM3D (Dynamic Radiation Environment Assimilation Model) \citep{tu2013}, prescribe these coefficients from quasi-linear theory and from empirical parameterizations, for example the Kp-dependent radial diffusion coefficients of \citet{brautigam2000} and \citet{ozeke2014} or the analytic ULF-wave expressions of \citet{fei2006}, and integrate the equation forward. Their fidelity is bounded by the prescribed wave and lifetime models and by the magnetic field model that defines the coordinates.

Which of these prescriptions limits the models is itself an open question. The radial diffusion coefficients of \citet{brautigam2000} and \citet{ozeke2014} agree closely at \(L = 3\) to 5.5 in quiet conditions (Kp = 1) and remain comparable in active conditions (Kp = 5), and the choice between them propagates weakly into three-dimensional simulations: long-term VERB simulations reproduce the Van Allen Probes observations with mean absolute normalized differences, averaged over energy, of 32 to 33 \% with the first and 33 \% with the second, and are less sensitive to that choice than one-dimensional simulations \citep{drozdov2021}. This suggests that the dominant uncertainty of the statistical description lies in the local diffusion, source and loss terms. These parameterizations are, however, averages binned in Kp, and the radial diffusion coefficient of an individual event, in particular behind an interplanetary shock, need not follow them. The Van Allen Probes established that local acceleration is not secondary: the radial profiles of phase space density during the 9 October 2012 storm were characteristic of \textit{in situ} acceleration \citep{reeves2013}, and a chorus-driven model reproduced the acceleration in magnitude, timing and energy dependence \citep{thorne2013}. Radial transport by coherent ULF waves during sudden injections can nonetheless produce a local peak in phase space density on time scales comparable to those of local acceleration, and the two mechanisms often operate together, so that their relative contribution remains unclear for individual events \citep{ripoll2020}.

Neural networks entered radiation belt studies as classifiers, of pitch-angle distributions \citep{souza2016} and of EMIC wave signatures \citep{medeiros2020}, and are now used to reproduce and forecast the relativistic electron flux from the solar wind, geomagnetic indices and low-altitude or geosynchronous measurements \citep{piresdelima2020,chu2021}; these models return the flux alone, not the terms of the transport equation. Physics-informed neural networks (PINNs; \citealp{raissi2019}) add the constraint that the solution respect a governing equation, and have been applied to inverse problems in heliophysics in which observations and equations are not exactly compatible and must be balanced, including the extrapolation of the coronal magnetic field from photospheric magnetograms \citep{jarolim2023,jarolim2024} and the inversion of Stokes profiles \citep{jarolim2025}. In those applications the network maps coordinates to the field and is optimized separately for each observed region.

For the radiation belts, the alternative to prescribing the coefficients is to infer them. Data assimilation established the principle: filtering the observed phase space density through a radial diffusion model, the non-zero Kalman innovation localizes the source region and supplies the physics the prescribed equation omits \citep{koller2007,shprits2007}. \citet{camporeale2022} carried the inference into the equation itself. Applying a PINN to four years of Van Allen Probes data, they recovered the radial transport coefficients as functions of \(L\) and time without prescribing their forms, and found that the data were better described by a drift--diffusion than by a pure diffusion equation. Two features of that work define the starting point of the present one. It was restricted to one spatial dimension at fixed first and second adiabatic invariants, leaving the pitch-angle and energy dependence of the dynamics unaddressed. And its authors were explicit that the inverse problem is ill-posed: the solution is not unique, a trivial one has a vanishing radial diffusion coefficient with the whole rate of change assigned to the source and loss terms, and they averaged an ensemble of realizations to mitigate it. Any extension to more dimensions and more fields must confront that non-uniqueness directly.

In this paper we present FIRE (Fokker--Planck Inference of Radiation-belt Electrons), a physics-informed neural network that extends this inference to \(L\), magnetic local time, equatorial pitch angle, energy and time. Instead of one network per event, a single model is conditioned on the upstream solar wind and on the geomagnetic state through feature-wise linear modulation (FiLM; \citealp{perez2018}) and represents the outer belt electron flux over three years, from January 2014 to December 2016, and from 0.24 to 4.2 MeV, from the seed population measured by the Magnetic Electron Ion Spectrometer (MagEIS; \citealp{blake2013}) to the relativistic electrons measured by the Relativistic Electron-Proton Telescope (REPT; \citealp{baker2013}) on the two Van Allen Probes. The network returns the flux together with the five fields of the bounce- and drift-averaged Fokker--Planck equation: the radial, pitch-angle and energy diffusion coefficients, a source rate and a lifetime. The equation is imposed in the coordinates of the measurements with the Jacobians of \citet{schulz1974}, the radial derivative is taken along lines of constant first and second invariants so that the energization of inward transport is contained in the radial term, and the time derivative is corrected for the adiabatic response of the geomagnetic field to the ring current. The loss cone enters through the \citet{kennel1966} limit, which ties the flux inside the cone to the network's own pitch-angle diffusion coefficient, and empirical priors anchor the order of magnitude of the radial diffusion coefficient and of the lifetime, which the flux data do not determine independently.

We test the model in six ways. The fidelity of the reconstruction is measured over the three years against the assimilated channels and against a REPT channel withheld from training. The closure of the transport equation is measured along the orbits of the probes. The fluxes measured by GOES at geosynchronous orbit, outside the training domain, provide an independent test. The reconstructed phase space density at fixed first and second invariants is compared with the one computed from the measurements during the recovery of the storm. An identifiability analysis shows which of the inferred five fields of the Fokker--Planck equation the data determine and which the priors determine. And the inferred radial diffusion coefficient is compared with two estimates that do not use particle data: the one derived from the ULF wave power of global magnetohydrodynamic simulations of the interplanetary shocks of 11 and 12 September 2014 and of the trailing part of the high-speed stream on 23 and 24 September, and the one derived from the Pc5 power of the IMAGE ground magnetometers. The storm of 8 to 28 September 2014, with different aspects analyzed previously by \citet{alves2016}, \citet{medeiros2019}, \citet{dasilva2019}, and \citet{dasilva2020}, serves as the case study throughout.

We state at the outset what bounds the reach of the model. The diffusion tensor is diagonal in \((L, \alpha_{\mathrm{eq}}, E)\); mixed pitch-angle--energy diffusion, characteristic of chorus-driven acceleration, is neglected. The radial coordinate is the McIlwain \(L\) computed with the OP77Q field model \citep{olson1977}, not the Roederer \(L^{*}\) in which radial diffusion is formally defined, and the conversion to adiabatic invariants and the loss cone are those of a dipole; systematic errors in the field during disturbed intervals therefore propagate into the inferred fields. The model is conditioned on the drivers at the time of evaluation, smoothed with a centered 60-min running mean; beyond that window, the only memory of the drivers that it carries is that of the SYM-H index, on the time scale of the ring current, and the state of the belt is carried by the time coordinate of the network, which ties the model to its training interval. The inverse problem is underdetermined, and the priors that regularize it leave an imprint on the recovered coefficients, which the identifiability analysis quantifies. Finally, the training interval spans the maximum and declining phase of a weak solar cycle, in which large storms driven by high-speed streams were less frequent than in previous cycles \citep{mursula2022}; the range of conditions represented is limited accordingly, and the model, as it stands, is a reconstruction of that interval (Section~\ref{sec:6.2}).

Section~\ref{sec:2} describes the observations, the drivers and the independent data sets, Section~\ref{sec:3} the transport equation, the network, the loss function, the priors and the training, and Section~\ref{sec:4} the evaluation. Section~\ref{sec:5} presents the results, Section~\ref{sec:6} discusses what the data determine, what the priors determine and what the architecture cannot represent, and Section~\ref{sec:7} summarizes. The Supplementary Material documents the identification and the flux-rope fit of the magnetic cloud of 12 to 14 September 2014, the MHD simulations of the shocks and of the trailing part of the high-speed stream, their ULF spectral analysis and their comparison with observations, and the Alfv\'enicity of the solar wind fluctuations of the co-rotating interaction region and the high-speed stream of 17 to 28 September 2014.

\section{Data}\label{sec:2}

\subsection{Van Allen Probes particle data}\label{sec:2.1}

We use the Level 3 products of both Van Allen Probes (A and B; \citealp{mauk2013}) at 1-min cadence from 1 January 2014 to 31 December 2016, that is, 1,578,240 time steps per probe, with the McIlwain parameter \(L\), magnetic local time (MLT), the local and equatorial field magnitudes \(B_{\mathrm{loc}}\) and \(B_{\mathrm{eq}}\) and the bounce integral \(I\) from the Energetic Particle, Composition and Thermal Plasma (ECT) suite, computed with the OP77Q field model \citep{olson1977}. Two instruments enter the data term, each with its native energies, pitch angles, bin widths and errors. There is no interpolation in energy, pitch angle or time, so that no artifact of interpolation can be mistaken for a gradient by the differential operators of Section~\ref{sec:3}.

REPT \citep{baker2013} provides 17 local pitch-angle bins of half-width 5.3\ensuremath{^\circ} and we use the channels at 2.1, 2.6, 3.4 and 4.2 MeV. The 1.8 MeV channel is excluded: at 90\ensuremath{^\circ} local pitch angle it lies a factor of 2.8 above MagEIS at the same energy over the three years (2.7 for probe B in September 2014), consistent with \citet{boyd2019}, who exclude REPT data below 2 MeV from the combined ECT product. It is retained, outside the training set, as a test of the cross-calibration (Section~\ref{sec:5.1}).

MagEIS \citep{blake2013}, Level 3 release 04, provides 11 pitch-angle bins of half-width 8.2\ensuremath{^\circ}; we use the channels M75/2 to M75/8 (0.24 to 1.08 MeV) and HIGH/0 to HIGH/4 (1.06 to 2.6 MeV), and exclude the channels above 3 MeV \citep{boyd2019}. We take the background-corrected flux (FEDU\_CORR) when valid, only measurements with an estimated error below 75 \%, and the per-minute mean of \(\log_{10} j\) over the spin samples that fall within each minute of the grid. The comparison between the two MagEIS units at the same energy (M75/8 against HIGH/0 at 1.07 MeV) gives a median ratio of 0.85 for fluxes above \(10^{4}\) cm\(^{-2}\) s\(^{-1}\) sr\(^{-1}\) MeV\(^{-1}\) and degrades below, where M75/8 approaches its background. M75/8 therefore enters with a flux floor of \(10^{4}\) and a weight of 0.5, as does M75/2, the lowest channel of its unit, and the channels below 1 MeV enter only at \(L \geq 3\), to avoid proton contamination in the inner belt. For REPT fluxes above \(10^{3}\) cm\(^{-2}\) s\(^{-1}\) sr\(^{-1}\) MeV\(^{-1}\), the MagEIS channels HIGH/3 and HIGH/4 (2.2 to 2.6 MeV) read 0.24 and 0.10 decades below REPT at the same energy; below that level they approach their background and exceed REPT by up to an order of magnitude. No flux floor is applied to these two channels, and the model, which follows REPT, reproduces them less closely than the other channels (Section~\ref{sec:5.1}). The ratios quoted in this section are medians of simultaneous measurements of the two instruments on the same probe, in the 90\ensuremath{^\circ} local pitch-angle bin at \(L \geq 3\), with REPT interpolated in energy between its channels and MagEIS HIGH/2 carried from 1.73 to 1.8 MeV with the local spectral slope.

\subsection{Solar wind and geomagnetic drivers}\label{sec:2.2}

The external drivers are the 1-min OMNI series \citep{king2005} of the interplanetary magnetic field components \(B_x\), \(B_y\) and \(B_z\) in GSM coordinates, the solar wind speed \(V_p\) and density \(N_p\), and the AU, AL and SYM-H indices, smoothed with a centered 60-min running mean. The smoothing is deliberate: the response of MeV electrons integrates over hours, and the raw 1-min drivers inject variability into the time derivative of the reconstructed flux that has no counterpart in the particle data. The Kp index (OMNI 2, 3-h) and its 24-h maximum do not enter the network; they are used only to evaluate the empirical priors of Section~\ref{sec:3.6}. In the figures the solar wind is categorized following \citet{li2020} into coronal-hole-origin plasma, streamer-belt-origin plasma, sector-reversal-region plasma and ejecta.

\subsection{Coordinates}\label{sec:2.3}

The network receives the equatorial pitch angle \(\alpha_{\mathrm{eq}}\), obtained from the local pitch angle \(\alpha_{\mathrm{loc}}\) of each bin through \(\sin^{2}\alpha_{\mathrm{eq}} = \sin^{2}\alpha_{\mathrm{loc}}\, B_{\mathrm{eq}}/B_{\mathrm{loc}}\), with \(B_{\mathrm{eq}}\) and \(B_{\mathrm{loc}}\) from the Level 3 products. The radial coordinate is the McIlwain \(L\) of the same products rather than the Roederer \(L^{*}\) \citep{roederer1970}: the transport equation of Section~\ref{sec:3} is written in the coordinates of the measurements, \(L\), equatorial pitch angle and energy, and the conversion to invariant coordinates, where it is needed, is made analytically in a dipole (Sections~\ref{sec:3.2} and \ref{sec:3.3}). The loss cone is that of a dipole with the field-line foot at 100 km altitude. Time is normalized by \(\Delta t = 27\) d, \(L\) by \(L_{\max} = 7\), and energy enters as \(\log_{10} E\) normalized over {[}0.235, 4.2{]} MeV, because the domain spans more than a decade. The phase space density is \(f = j/p^{2}\) with \(p\) the relativistic momentum and \(m_{0}c^{2} = 0.511\) MeV.

\subsection{Withheld and independent data sets}\label{sec:2.4}

Four sets of observations do not enter training. The REPT 1.8 MeV channel of both probes is withheld (Section~\ref{sec:2.1}) and tests the reconstruction at an energy where the two instruments disagree (Section~\ref{sec:5.1}). The geosynchronous satellites GOES-13 and GOES-15 provide the EPEAD integral channels above 0.8 and 2 MeV and the MAGED channels at 275 and 475 keV in nine telescopes, at 5-min cadence, with the magnetometer field magnitude and the quality flags of the corrected products, which exclude the intervals contaminated by solar energetic protons (Section~\ref{sec:4.4}). The global MHD simulation of Section~\ref{sec:4.6} is driven by the ACE \citep{stone1998} magnetic field and plasma measurements at L1, with the Wind density \citep{ogilvie1995} where the ACE density is missing, and is compared with the GOES and Van Allen Probes magnetometers (EMFISIS; \citealp{kletzing2013}) and with SYM-H (Supplementary Material, Section S2); the Wind magnetic field \citep{lepping1995} and plasma data are also used to characterize the magnetic cloud of 12 to 14 September 2014 (Section S1). The 10-s ground magnetometer data of the IMAGE network \citep{tanskanen2009} give the ULF wave power on the ground during the event (Section~\ref{sec:4.7}).

\section{Model}\label{sec:3}

\subsection{Transport equation}\label{sec:3.1}

We model the phase space density of outer-belt electrons between 0.24 and 4.2 MeV as a solution of the bounce- and drift-averaged Fokker--Planck equation in \((L, \alpha, E)\), with \(\alpha\) the equatorial pitch angle, in the form of \citet{schulz1974},

\begin{eqnarray}
\left.\frac{\partial f}{\partial t}\right|_{\mu,K} & = & L^{2}\,\mathcal{D}_{L}\!\left(\frac{D_{LL}}{L^{2}}\,\mathcal{D}_{L} f\right) \nonumber \\
 & & + \frac{1}{T\sin\alpha\cos\alpha}\,\frac{\partial}{\partial\alpha}\!\left[T\sin\alpha\cos\alpha\, D_{\alpha\alpha}\,\frac{\partial f}{\partial\alpha}\right] \nonumber \\
 & & + \frac{1}{A(E)}\,\frac{\partial}{\partial E}\!\left[A(E)\, D_{EE}\,\frac{\partial f}{\partial E}\right] + S - \frac{f}{\tau},
\label{eq:1}
\end{eqnarray}

with \(T(\alpha) = 1.3802 - 0.3198\,(\sin\alpha + \sqrt{\sin\alpha})\) the normalized bounce period and \(A(E) = (E + m_{0}c^{2})\sqrt{E(E + 2m_{0}c^{2})}\) the energy Jacobian. The unknowns are six fields defined over \((t, L, \mathrm{MLT}, \alpha, E)\) and conditioned on the solar wind: the differential flux \(\log_{10} j\), the radial, pitch-angle and energy diffusion coefficients \(D_{LL}\), \(D_{\alpha\alpha}\) and \(D_{EE}\), a source rate \(S\) and a lifetime \(\tau\) for the losses that are not represented by pitch-angle diffusion into the loss cone, in particular magnetopause shadowing and EMIC-driven loss. The diffusion tensor is diagonal; mixed pitch-angle--energy diffusion is neglected. Equation~(\ref{eq:1}) is averaged over the azimuthal drift and contains no term in MLT. We nevertheless let the six fields depend on MLT and impose the equation at each local time: the drift periods of the electrons considered, from about 3 min at 4.2 MeV and \(L = 6\) to about 70 min at 0.24 MeV and \(L = 3\), are short compared with the time scales of the transport, so that the dependence of the fields on MLT is constrained by the data alone and is not a solution of a drift-resolved equation. Equation~(\ref{eq:1}) is imposed at the measurement points themselves, so that the residual is evaluated where the flux is constrained, and each term is divided by \(f\) and expressed in day\(^{-1}\), so that the equation measures relative rates and the high-flux points do not dominate the physics.

\subsection{Radial diffusion at constant first and second invariants}\label{sec:3.2}

Radial diffusion is diffusion in \(L\) at constant \(\mu\) and \(K\). Since the network takes \((L, \alpha, E)\) as independent variables, the radial derivative in Equation~(\ref{eq:1}) is the directional derivative along lines of constant \(\mu\) and \(K\),

\begin{equation}
\mathcal{D}_{L} = \left.\frac{\partial}{\partial L}\right|_{\alpha,E} + \left(\frac{\partial\alpha}{\partial L}\right)_{\mu,K}\frac{\partial}{\partial\alpha} + \left(\frac{\partial E}{\partial L}\right)_{\mu,K}\frac{\partial}{\partial E},
\label{eq:2}
\end{equation}

with the two coefficients obtained analytically in a dipole from the \citet{schulz1974} expression \(Y(y) = 2\,T(0)\,(1 - y) + [T(0) - T(1)]\,(y\ln y + 2y - 2\sqrt{y})\), with \(y = \sin\alpha\) and with \(T(0) = 1.3802\) and \(T(1) = 0.7405\) the values of the normalized bounce period at \(\alpha = 0\ensuremath{^\circ}\) and 90\ensuremath{^\circ}, and from the conservation of \(\mu \propto p^{2}\sin^{2}\alpha\, L^{3}\). The radial term therefore contains the adiabatic energization of inward transport: a 1 MeV electron at \(\alpha = 90\ensuremath{^\circ}\) transported from \(L = 5\) to \(L = 4\) arrives at 1.54 MeV (relativistic, with \(p^{2} \propto L^{-3}\)). For a function of \((\mu, K)\) only, \(\mathcal{D}_{L} f\) vanishes to machine precision. Without this correction the energization associated with radial transport is absorbed by the energy diffusion term or by the source, and the partition of the budget among the terms is wrong by construction.

\subsection{Adiabatic correction of the time derivative}\label{sec:3.3}

The observations are made at fixed \((\alpha, E)\), but Equation~(\ref{eq:1}) refers to the time derivative at fixed \((\mu, K)\). During the storm main phase the reduction of the equatorial field displaces particles in \(\alpha\) and \(E\) without real transport, the Dst effect \citep{kim1997}. We correct the time derivative analytically in a dipole perturbed by \(\Delta B\) proportional to SYM-H, with the rates \(\dot{\alpha}\) and \(\dot{E}\) derived from the same Schulz \& Lanzerotti expressions used in Equation~(\ref{eq:2}), the same geometry for a field variation at fixed \(L\) instead of a displacement in \(L\) at fixed field, and \(d(\mathrm{SYM\text{-}H})/dt\) obtained as the gradient of the series smoothed over 61 min:

\begin{equation}
\left.\frac{\partial f}{\partial t}\right|_{\mu,K} = \left.\frac{\partial f}{\partial t}\right|_{\alpha,E} + \frac{\partial f}{\partial\alpha}\,\dot{\alpha} + \frac{\partial f}{\partial E}\,\dot{E}.
\label{eq:3}
\end{equation}

\subsection{Network architecture}\label{sec:3.4}

\begin{figure*}[t]
\centering
\includegraphics[width=0.8\textwidth]{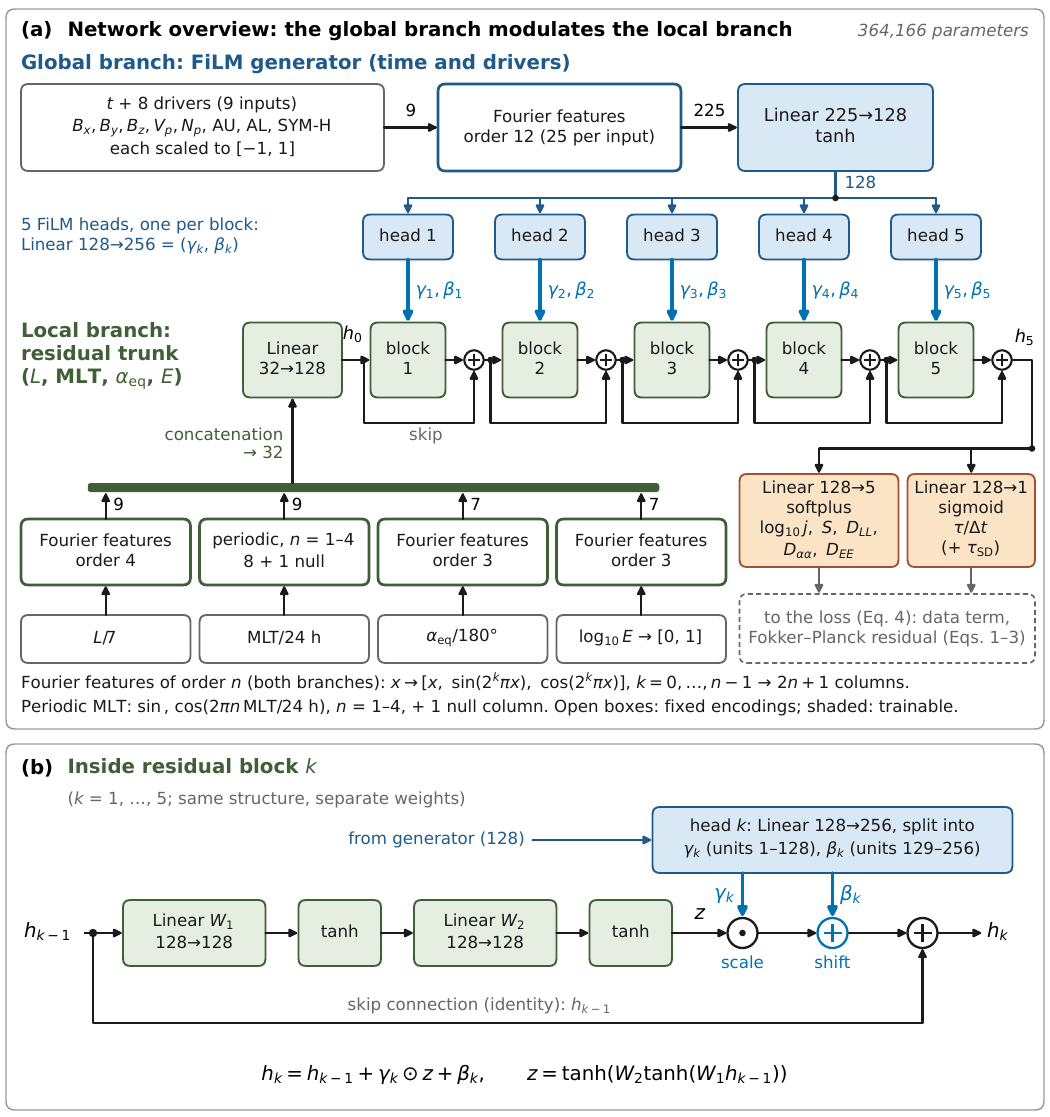}
\caption{Architecture of FIRE. (a) The global branch (FiLM generator, top) encodes the time \(t\) and the eight drivers with Fourier features of order 12 and produces the scale and shift vectors \((\gamma_k, \beta_k)\) of each residual block. The local branch (residual trunk) encodes \(L\), MLT, \(\alpha_{\mathrm{eq}}\) and \(\log_{10} E\), projects them to the hidden state \(h_0\) of width 128 and passes it through five residual blocks. The output layers give \(\log_{10} j\), \(S\), \(D_{LL}\), \(D_{\alpha\alpha}\), \(D_{EE}\) and \(\tau/\Delta t\), which enter the loss of Equation~(\ref{eq:4}). Open boxes are fixed encodings and shaded boxes are trainable layers. (b) Structure of residual block \(k\): \(h_k = h_{k-1} + \gamma_k \odot z + \beta_k\), with \(z = \tanh(W_2 \tanh(W_1 h_{k-1}))\). Details are given in Section~\ref{sec:3.4}.}
\label{fig:1}
\end{figure*}

The network follows the feature-wise linear modulation (FiLM) architecture of \citet{perez2018}, with two branches (Figure~\ref{fig:1}). The generator receives the time \(t\) and the eight drivers of Section~\ref{sec:2.2}, each with a Fourier feature encoding \citep{tancik2020} of order 12, 225 inputs in total, and produces for each residual block the scale and shift vectors \(\gamma\) and \(\beta\). The trunk receives \(L\) with a Fourier encoding of order 4, deliberately low so that second derivatives in \(L\) remain regular, MLT with a periodic encoding (\(\sin\) and \(\cos\) of \(2\pi n\,\mathrm{MLT}/24\), \(n = 1\) to 4), which guarantees MLT = 0 h \ensuremath{\equiv} 24 h by construction, and \(\alpha\) and \(\log_{10} E\) with order 3. The trunk inputs are projected to 128 units and processed by five residual blocks \(h \leftarrow h + \gamma \odot \tanh(W_{2}\tanh(W_{1}h)) + \beta\). The first five outputs pass through a softplus, so that \(\log_{10} j\), \(S\), \(D_{LL}\), \(D_{\alpha\alpha}\) and \(D_{EE}\) are non-negative, and the sixth through a sigmoid that gives \(\tau/\Delta t\), to which the strong-diffusion lifetime \(\tau_{\mathrm{SD}} = \tau_{b}/(2\alpha_{\mathrm{LC}}^{2})\) is added as a physical floor, with \(\tau_{b}\) the bounce period and \(\alpha_{\mathrm{LC}}\) the loss-cone angle. For the flux the softplus is a floor at \(j = 1\) cm\(^{-2}\) s\(^{-1}\) sr\(^{-1}\) MeV\(^{-1}\), which the model reaches where it empties the distribution; it appears as the line at \(\log_{10} j = 0\) in Figure~\ref{fig:2}. The coefficients are output in units of \(L_{n}^{2}/\Delta t\), rad\(^{2}/\Delta t\), MeV\(^{2}/\Delta t\) and \(\Delta t\), with \(L_{n} = L/L_{\max}\), and are converted to physical units for the figures. The network has 364,166 parameters. All partial derivatives in Equations~(\ref{eq:1}) to~(\ref{eq:3}), including the directional derivative, are obtained by automatic differentiation; there is no discretization.

The time \(t\) enters the generator as a coordinate so that the time derivative can be formed. It also allows the network to associate a flux level with a calendar date, independently of the drivers. This is a property of the design that must be kept in mind when the model is applied outside its training interval (Section~\ref{sec:6.2}).

\subsection{Loss function}\label{sec:3.5}

The total loss combines the data term, the residual of Equation~(\ref{eq:1}), boundary conditions imposed at collocation points, the empirical priors of Section~\ref{sec:3.6} and a prior on the source:

\begin{eqnarray}
\mathcal{L} & = & \mathcal{L}_{\mathrm{flux}} + \lambda_{\mathrm{PDE}}(e)\,\mathcal{L}_{\mathrm{PDE}} + 0.1\,\mathcal{L}_{\mathrm{KP}} \nonumber \\
 & & + 1.0\,\mathcal{L}_{\mathrm{mono}} + 1.0\,\mathcal{L}_{\mathrm{symD}} + 0.1\,(\mathcal{L}_{\mathrm{OB}} + \mathcal{L}_{\tau}) \nonumber \\
 & & + \lambda_{\mathrm{prior}}(e)\,\mathcal{L}_{\mathrm{prior}} + \lambda_{S}(e)\,\mathcal{L}_{S},
\label{eq:4}
\end{eqnarray}

where \(e\) is the epoch. The data term \(\mathcal{L}_{\mathrm{flux}}\) is the weighted mean squared error of \(\log_{10} j\) at the observation points with the weights of Section~\ref{sec:3.7}. The physics term \(\mathcal{L}_{\mathrm{PDE}}\) is the mean squared residual of Equation~(\ref{eq:1}), divided by \(f\) and by \(\Delta t\) at the same points, so that it measures a relative rate in day\(^{-2}\) independent of the amplitude of \(f\), which varies over more than five orders of magnitude.

The loss cone is imposed through the \citet{kennel1966} limit. At 4096 collocation points per epoch, sampled inside the equatorial loss cone and mirrored at \(180\ensuremath{^\circ} - \alpha\), the flux inside the cone is bounded by the flux at a reference angle \(\alpha_{\mathrm{ref}} = 25\ensuremath{^\circ}\) reduced by the filling factor \(Z/(1 + Z)\), with \(Z = D_{\alpha\alpha}(\alpha_{\mathrm{LC}})\,\tau_{b}/\alpha_{\mathrm{LC}}^{2}\), where \(D_{\alpha\alpha}(\alpha_{\mathrm{LC}})\) is the network's own coefficient at the edge of the cone. The depletion is limited to four decades by a soft cap that preserves the gradient with respect to \(D_{\alpha\alpha}\), and the reference angle is kept far from the edge so that the network cannot satisfy the condition by raising the flux next to the cone. This boundary ties the flux in the cone to the pitch-angle diffusion coefficient. A quadratic penalty \(\mathcal{L}_{\mathrm{mono}}\) on \(\partial\log_{10} j/\partial\alpha < 0\) between \(\alpha_{\mathrm{LC}}\) and 30\ensuremath{^\circ} prevents a ridge of flux next to the cone. No symmetry is imposed on the flux: the network represents \(\alpha\) and \(180\ensuremath{^\circ} - \alpha\) independently, linked only through the data and the equation. In the REPT and MagEIS data the median of \(\log j(\alpha) - \log j(180\ensuremath{^\circ} - \alpha)\) is 0.000 for every pair of bins, and the model flux comes out symmetric to within 0.01 dex outside the cone. Regularity at 90\ensuremath{^\circ} follows from the pitch-angle operator itself, whose Jacobian \(T(\alpha)\sin\alpha\cos\alpha\) vanishes there.

The pitch-angle diffusion coefficient, by contrast, requires a symmetry term. Between about 40\ensuremath{^\circ} and 140\ensuremath{^\circ} the pitch-angle distribution is nearly flat, and since \(D_{\alpha\alpha}\) enters Equation~(\ref{eq:1}) only multiplied by \(\partial f/\partial\alpha\), the difference between the two halves of \(D_{\alpha\alpha}\) barely affects the residual and is not determined by the data; without the term the model had \(D_{\alpha\alpha}(65\ensuremath{^\circ})\) 0.25 dex above \(D_{\alpha\alpha}(115\ensuremath{^\circ})\) in all events, an imprint of the initialization. Because bounce averaging makes \(D_{\alpha\alpha}(\alpha) = D_{\alpha\alpha}(180\ensuremath{^\circ} - \alpha)\) exact, \(\mathcal{L}_{\mathrm{symD}}\) penalizes \([\log_{10} D_{\alpha\alpha}(\alpha) - \log_{10} D_{\alpha\alpha}(180\ensuremath{^\circ} - \alpha)]^{2}\) above a tolerance of 0.05 dex at collocation points between \(\alpha_{\mathrm{LC}}\) and 90\ensuremath{^\circ}. Only \(D_{\alpha\alpha}\) is constrained; \(D_{LL}\), \(D_{EE}\), \(\tau\) and the flux come out symmetric without constraint.

The outer boundary is placed at \(L_{\mathrm{out}}(t) = 0.85\, r_{0}\), with \(r_{0}\) the subsolar magnetopause distance of \citet{shue1998} computed from the instantaneous drivers; for \(L\) between \(L_{\mathrm{out}}\) and \(L_{\mathrm{out}} + 1.5\) a hinge \(\mathcal{L}_{\mathrm{OB}}\) requires \(\log_{10} j\) to lie at least one decade below its value at \(L_{\mathrm{out}} - 0.3\). The term is inert when \(r_{0} > 8.2\, R_{E}\). A soft box \(\mathcal{L}_{\tau}\) on \(\log_{10}\tau\) {[}d{]} between \ensuremath{-}1 and 2 prevents drifts of the lifetime to unphysical values. Finally, above about 0.85 MeV the direct source is penalized through \(\mathcal{L}_{S} = \langle w_{E}\,[S/(f\,\Delta t\,s_{0})]^{2}\rangle\), the mean over the data points of the squared source rate \(S/(f\Delta t)\) relative to \(s_{0} = 0.1\) day\(^{-1}\), with \(w_{E}\) a logistic weight that rises from 0 to 1 across 0.85 MeV with a width of 0.08 in \(\log_{10} E\), so that the relativistic population can be fed only by transport from the seed population or by energy diffusion; below 0.85 MeV \(S\) is free.

\subsection{Empirical priors and the regularization of the inverse problem}\label{sec:3.6}

The inverse problem is underdetermined: the same flux history can be explained by arbitrarily weak diffusion compensated by the source and the loss, and \citet{camporeale2022} showed that different realizations fit the data equally well. We anchor the order of magnitude of two fields with log-Gaussian priors, weighted by the same ramp as \(\lambda_{\mathrm{PDE}}\) so that they do not dominate the start of training. For \(D_{LL}\) the prior is the Kp-dependent coefficient of \citet{brautigam2000}, \(10^{0.506\,\mathrm{Kp} - 9.325}\, L^{10}\) day\(^{-1}\), with Kp limited to the range 1 to 6 for which the parameterization was derived, multiplied by the angular factor of \citet{schulz1974} for magnetic radial diffusion, \([Q(y)/D(y)]^{2}\), normalized to unity at \(\alpha = 90\ensuremath{^\circ}\), with a width of 0.5 decade. In that factor \(D(y) = T(y)/2 - Y(y)/12\) and \(Q(y) = -27.127 - 45.399\,y^{4} + 5.883\,y^{8}\), with \(y = \sin\alpha\) and \(Y(y)\) the function given after Equation~(\ref{eq:2}). The factor falls to 0.54 at 60\ensuremath{^\circ}, 0.29 at 46\ensuremath{^\circ} and 0.13 at 20\ensuremath{^\circ}, so that the \citet{brautigam2000} expression is the coefficient of equatorially mirroring electrons; the values of \(D_{LL}\) quoted in Section~\ref{sec:5} are at \(\alpha = 90\ensuremath{^\circ}\). For \(\tau\) the prior is the lifetime model of the VERB code \citep{subbotin2009}: \(1.5/\mathrm{Kp}\) d for chorus outside the plasmapause and 10 d for hiss inside it, with the plasmapause at \(L_{pp} = 5.6 - 0.46\,\mathrm{Kp}_{24}\) \citep{carpenter1992}, in parallel with Coulomb collisions \citep{lyons1973}; the width is 1 decade above 1 MeV and 1.5 decades below, where the prior is less reliable.

For \(D_{\alpha\alpha}\) and \(D_{EE}\) the model imposes floors only (\(10^{-2}\) rad\(^{2}/\Delta t\) and \(10^{-2}\) MeV\(^{2}/\Delta t\)), which prevent the collapse of the coefficients to zero without imposing a wave model. No prior constrains the magnitude of these two coefficients or the partition of the local transport between them; Section~\ref{sec:5.5} examines what the data determine of each field.

\subsection{Training}\label{sec:3.7}

Each training epoch samples 256 blocks of 4 min \ensuremath{\times} 3 pitch angles \ensuremath{\times} 2 energies, half from REPT and half from MagEIS, along the trajectories of both probes, that is, 12,288 data points per epoch, drawn from the full three years. Each point carries a weight \(w = (\text{validity}) \times \sigma(L) \times \phi_{\mathrm{LC}} \times w_{q}\), where \(\sigma(L) = 1/\{1 + \exp[-3(L - 0.14)]\}\) is a sigmoidal function of \(L\) that is 0.93 at \(L = 1\) and exceeds 0.99 at \(L \geq 2\), so that the inner zone is not excluded from the fit, except for the MagEIS channels below 1 MeV (Section~\ref{sec:2.1}), \(\phi_{\mathrm{LC}}\) is the fraction of the bin that lies outside the loss cone in \(\alpha_{\mathrm{eq}}\), and \(w_{q} = 1/[1 + (\epsilon/30\,\%)^{2}]\) for the MagEIS relative error \(\epsilon\), reduced by a factor 0.7 when no background correction is available. Bins that intersect the loss cone are compared with the model averaged over the whole bin, at five angles, because that is what the instrument measures.

The network is optimized with Adam, with gradient clipping at norm 1 and seed 42, in five stages of 240,000 epochs in total, with exact resumption of the optimizer and random-generator states between stages and without changes to the architecture (Table~\ref{tab:1}). In stage 1 (epochs 1 to 120,000) the learning rate decays exponentially from \(10^{-3}\) to \(10^{-5}\) with a time constant of 2000 epochs while the physics weight \(\lambda_{\mathrm{PDE}}\) follows a schedule of sigmoidal steps between epochs 5000 and 95,000 up to its maximum of \(10^{-2}\); the priors and the source prior follow the same ramp. The gradual introduction of the physics is necessary: with full weight from the start the network collapses to \(\log_{10} j \to 0\). Because the learning rate of stage 1 reaches its minimum near epoch 12,000, long before the physics weight reaches its maximum, stages 2 to 5 are warm restarts \citep{loshchilov2017} of 30,000 epochs each, with \(\lambda_{\mathrm{PDE}}\) fixed and the learning rate rising linearly from \(10^{-5}\) to \(10^{-4}\) over 500 epochs and decaying with a cosine schedule to \(10^{-6}\). Training ran in segments of 20,000 to 30,000 epochs on a 256-core CPU node with 128 threads, at 1.2 to 1.5 s per epoch, about 87 h in total.

Each stage after the first changes one element of the formulation, except stage 4, which changes two; a term added to the loss is ramped up over 3000 epochs. Stage 2 is a warm restart with nothing else changed and reduces \(\mathcal{L}_{\mathrm{PDE}}\) by 19 to 30 \% without changing the fit to the data. Stage 3 replaces the simple one-decade hinge on the loss cone used in stages 1 and 2 by the Kennel--Petschek boundary, the monotonicity term and the whole-bin average for bins that intersect the cone; the cone goes from 1.7 to 3.7 decades below \(j(25\ensuremath{^\circ})\) at no cost in fit or closure. Stage 4 replaces three non-periodic terms of the original MLT encoding, which made MLT = 0 h and 24 h distinct inputs with a median jump of 0.02 dex at midnight (0.11 to 0.17 dex at the 90th percentile), by the periodic encoding of Section~\ref{sec:3.4}, with the corresponding weights zeroed on resumption, and removes the penalty on the asymmetry of the flux about 90\ensuremath{^\circ} used in stages 1 to 3. Stage 5 introduces \(\mathcal{L}_{\mathrm{symD}}\), and the median difference between the two halves of \(D_{\alpha\alpha}\) drops from 0.105 to 0.013 dex. Each warm restart reduced \(\mathcal{L}_{\mathrm{PDE}}\) (2.79, 2.39 and 2.26 after stages 3, 4 and 5) and the residual of the recovery-phase energy budget without degrading the fit to the data; the closure along the orbit in the 4.2 MeV channel, by contrast, degraded progressively (Section~\ref{sec:5.2}). The reference model is the result of stage 5.

\begin{table*}[t]
\centering
\caption{Hyperparameters of the reference configuration\label{tab:1}}
\small
\begin{nolinenumbers}
\begin{minipage}{6.2in}\setlength{\parskip}{0pt}
\newcommand{\hprow}[2]{\noindent\makebox[1.3in][l]{#1}\parbox[t]{4.9in}{\strut #2\strut}\par\vspace{1pt}}
\hrule\vspace{1.5pt}\hrule\vspace{3pt}
\hprow{Element}{Value}
\vspace{2pt}\hrule\vspace{3pt}
\hprow{Network}{5 residual blocks, width 128; Fourier order 12 ($t$, drivers), 4 ($L$), 3 ($\alpha$, $\log_{10}E$); periodic MLT, $n=1$--4}
\hprow{Data}{REPT 2.1--4.2 MeV (17 $\alpha$); MagEIS M75/2--8, HIGH/0--4 (0.24--2.6 MeV, 11 $\alpha$); 2014--2016, probes A and B}
\hprow{Points per epoch}{256 blocks (half REPT, half MagEIS) $\times$ 2 probes $=$ 12,288 data points; 4096 collocation points}
\hprow{Driver smoothing}{60 min centered running mean; $d(\mathrm{SYM\text{-}H})/dt$ over 61 min}
\hprow{Weights}{Equation~(\ref{eq:4}); $\lambda_{\rm PDE}$ ramp from epoch 5000 to 95,000 up to $10^{-2}$; $\lambda_{\rm prior} = 1\times$ ramp; $\lambda_S = 0.3\times$ ramp}
\hprow{Priors}{$D_{LL}$: \citet{brautigam2000}, $\sigma = 0.5$ dec; $\tau$: VERB, $\sigma = 1$ dec (1.5 dec below 1 MeV); $D_{\alpha\alpha}$, $D_{EE}$: floors $10^{-2}$}
\hprow{Loss cone}{dipole, 100 km; Kennel--Petschek, cap 4 decades; monotonicity $\alpha_{\rm LC}$--30$^\circ$}
\hprow{Outer boundary}{$L_{\rm out} = 0.85\,r_0$ \citep{shue1998}; one-decade hinge}
\hprow{Radial diffusion}{at constant $\mu$, $K$ (directional derivative, Equation~\ref{eq:2}), dipole}
\hprow{Optimization}{Adam, clip 1.0, seed 42; stage 1: lr $10^{-3}\to10^{-5}$, 120,000 epochs; stages 2--5: warm restarts of 30,000 epochs; 240,000 in total}
\hprow{Normalization}{$\Delta t = 27$ d, $L_{\max} = 7$; $f = j/p^2$; $\log_{10}E$ over [0.235, 4.2] MeV}
\vspace{2pt}\hrule
\end{minipage}
\end{nolinenumbers}
\end{table*}

\subsection{What the model cannot represent}\label{sec:3.8}

Four limits follow from the construction. The diffusion tensor is diagonal, so that intervals dominated by mixed pitch-angle--energy diffusion are described, at best, by the sum of the two diagonal terms. The radial coordinate is the McIlwain \(L\) of a static field model, not the Roederer \(L^{*}\) in which radial diffusion is defined, the conversion to invariants is that of a dipole, and the adiabatic correction of Section~\ref{sec:3.3} treats the storm-time field as a dipole reduced by SYM-H; during the main phase of intense storms the real field is stretched and asymmetric, and the error in the coordinate assignment enters the inferred fields. The equation contains no term in MLT, so that the local-time structure of the fields is whatever the data of two probes, which sample one local time each at a given instant, can constrain. And the generator conditions the fields on the drivers at the instant \(t\), smoothed over 60 min, so that two magnetospheric states that share the same present drivers are indistinguishable to it, except through SYM-H, which is itself the solution of a first-order equation driven by the solar wind \citep{burton1975,obrien2000} and therefore carries a memory of the preceding hours of driving on the ring-current time scale. The state of the belt, which integrates the transport of the preceding days, and that of the plasma sheet \citep{kozyra1998} are not carried by any input. Section~\ref{sec:6} returns to these limits with the evidence of the results.

\section{Evaluation}\label{sec:4}

\subsection{Fidelity per instrument}\label{sec:4.1}

The fidelity of the reconstruction is measured by the bias, root-mean-square error and prediction efficiency (PE) of \(\log_{10} j\) at the coordinates of each measurement, that is, per channel and native pitch-angle bin, over the three years and for the September 2014 event, for REPT and MagEIS separately, at \(L \geq 3\). The model is averaged over each pitch-angle bin, at eight angles with a \(\sin\alpha\) weighting; in training the average is taken, at five angles, for the bins that intersect the loss cone (Section~\ref{sec:3.7}). Each point is weighted by the fraction of its pitch-angle bin that lies outside the loss cone, \(w\), so that \(\mathrm{PE} = 1 - \sum w (\log_{10} j_{m} - \log_{10} j_{o})^{2} / \sum w (\log_{10} j_{o} - \overline{\log_{10} j_{o}})^{2}\), with the weighted mean in the denominator; PE measures the departure from the 1:1 relation, not from a fitted line. Where statistics are given for the bins that lie entirely outside the loss cone, the same expressions are used with \(w = 1\) on that subset. The bias is the weighted mean of \(\log_{10} j_{m} - \log_{10} j_{o}\), model minus observation, and the root-mean-square error is the square root of the weighted mean of its square. These are reconstruction statistics, not forecasts: the points were assimilated. They establish that the model represents the data before its coefficients are read.

\subsection{Closure of the transport equation}\label{sec:4.2}

Each term of Equation~(\ref{eq:1}) is evaluated along the orbits of the probes, divided by \(f\) and expressed in day\(^{-1}\). We report the \(R^{2}\) and the correlation between the right-hand side and the corrected time derivative, and the relative residual. The budget is also integrated over energy bands (0.3 to 1 MeV, which contains most of the seed population; 1 to 2 MeV; 2 to 4.2 MeV) and over storm phases (pre-storm, dropout, recovery), with the energy flux \(\Gamma_{E} = -A\,D_{EE}\,\partial f/\partial E\) evaluated at the band edges and \(S\) and \(f/\tau\) separated. This is the diagnostic required by the test proposed by \citet{jaynes2015} for the role of the seed population: whether the relativistic population is fed from below, through energy diffusion across the band edge, or from outside, through radial transport.

\subsection{Reconstruction cubes and time series}\label{sec:4.3}

The network is evaluated on regular grids in \((L, \alpha, E, t)\) at fixed MLT, which give the maps of flux and coefficients shown in Section~\ref{sec:5.3}, and along the orbits of the probes, which give the time series compared with the measurements. The cubes of the September 2014 event are evaluated at MLT = 5 h, the local time of the apogee of the probes during the event (MLT \ensuremath{\approx} 4.8 h, with geocentric apogee at 5.8 \(R_{E}\) and maximum \(L\) of 6.8 to 6.9). During the event the probes sampled local times from 0 to 9 h only, and at \(L\) from 6 to 7, 97 \% of the samples lie between 3 and 6 h MLT, so that the cubes are evaluated where the reconstruction is constrained by the data of the event at the largest \(L\); at \(L\) below 5, where the probes cross on the inbound and outbound legs at 0 to 3 h and 6 to 9 h MLT, the cubes interpolate in local time. The along-track comparisons and the fidelity statistics are evaluated at the position of the spacecraft and do not depend on the choice of MLT for the cubes.

\subsection{Geosynchronous orbit}\label{sec:4.4}

The model is evaluated at the coordinates of each GOES-13 and GOES-15 measurement, with \(L\) from the OP77Q model through the International Radiation Belt Environment Modeling (IRBEM)~\citep{IRBEM2026} library (\(L \approx 6.4\) to 7.3), outside the coverage of the probes. For MAGED the model is integrated over the \ensuremath{\pm}15\ensuremath{^\circ} aperture of each telescope; for EPEAD it is integrated in energy, up to 4.2 MeV, and over pitch angle with a \(\sin\alpha\) weighting from \(\alpha_{\mathrm{LC}}\) to 90\ensuremath{^\circ}, which approximates the mean unidirectional flux. Intervals of solar energetic particles and of flux at the background of a channel are excluded with the quality flags of the corrected EPEAD and MAGED products; no criterion of our own on the proton channels is applied. No cross-calibration between the GOES instruments and REPT and MagEIS is applied: the ratio of the model to the observation therefore contains the intercalibration of the instruments as well as the error of the model, and the correlation in time is the part of the test that does not depend on it. The statistics are computed over the three years on one sample every 10 min, for all samples, by sector of magnetic local time and separately for \(L < 7\), the ceiling of the model domain. At \(L > 7\), which is the case for 39 \% of the GOES-13 samples, the network is evaluated beyond the range of \(L\) of its training data, without clamping, and no magnetopause criterion is applied.

\subsection{Identifiability}\label{sec:4.5}

Identifiability is assessed in the reference model in two ways. The first is the distance of each inferred field from its prior: a field that remains at its prior where the data are fitted and the equation is closed has not been moved by the observations. The second is the response of a field to a constraint that the data do not impose: the symmetry term of Section~\ref{sec:3.5} changes \(D_{\alpha\alpha}\) between two training stages, and if the fit and the closure do not change with it, the part of the field that changed is not determined by the data. No model with a different set of priors is compared here, so that the partition of the local transport between pitch-angle and energy diffusion is examined through the structure of the equation and not through a numerical experiment.

\subsection{Independent estimate of the radial diffusion coefficient from global MHD simulations}\label{sec:4.6}

The radial diffusion coefficient has an independent, physics-based proxy that does not depend on particle data: the ULF wave power in the equatorial plane of a global magnetohydrodynamic (MHD) simulation driven by the measured solar wind, converted to electric and magnetic radial diffusion coefficients with the expressions of \citet{fei2006}. We apply this test to the two interplanetary shocks of the event, S1 on 11 September and S2 on 12 September 2014 (Figure~\ref{fig:3}). 

The simulation uses \texttt{MHD3D}, an in-house three-dimensional magnetohydrodynamic solver developed from scratch and parallelized for GPU architectures (CUDA/OpenACC) by P.~R.~Jauer at INPE (solving the semi-conservative MHD equations with fourth-order spatial finite differences and third-order Runge--Kutta time integration; see Section~S2 of the Supplementary Material), configured here with a rotating IGRF internal field and inner-boundary corotation on a uniform Cartesian grid of 0.5 \(R_{E}\) with 301 \ensuremath{\times} 141 \ensuremath{\times} 141 cells, from \(x = -30\) \(R_{E}\) upstream to \(x = +120\) \(R_{E}\) downstream and \(\pm 35\) \(R_{E}\) in \(y\) and \(z\), with the inner boundary at \(r = 2\) \(R_{E}\).

The run is driven by ACE magnetic field and plasma data at L1, with the gaps of the SWEPAM density filled with Wind, advected to the upstream boundary with a delay of 28 to 60 min. It starts at 17:50 UT on 11 September with 2 h of steady solar wind and a 10-min ramp to the measured values, and covers 20:00 UT on 11 September to 03:00 UT on 13 September: the quiet interval before S1, the interval between the two shocks, the sheath behind S2 and the first 4.5 h of the magnetic cloud. The equatorial plane is written every 5 s and the three-dimensional magnetic field every 60 s, from which the perturbation at ground magnetometer stations is computed by Biot--Savart integration, and virtual probes follow the trajectories of the two Van Allen Probes and of GOES-13 and GOES-15 at 1 s. The model equations, numerics, boundary conditions and outputs, and the comparison of the run with the GOES and EMFISIS magnetometers, the empirical magnetopause and SYM-H, are given in Section S2 of the Supplementary Material.

The equatorial fields are resampled on rings of \(L\) (step 0.25) and MLT (step 0.5 h). In each ring and in sliding windows of 60 min stepped by 10 min, the compressional component \(\delta B_{\parallel}\) and the azimuthal electric field \(\delta E_{\phi}\), with \(\mathbf{E} = -\mathbf{V}\times\mathbf{B}\), are detrended, Hann-windowed and Fourier-transformed, and the MLT-averaged power spectral densities \(P_{E}\) and \(P_{B}\) are evaluated at the drift frequency \(f_{d}\) of 1.8 MeV equatorial electrons (1.25 mHz at \(L = 3\) to 2.49 mHz at \(L = 6\), inside the Pc5 band), averaged over \(f_{d} \pm 0.5\) mHz. The coefficients follow \citet{fei2006} with all the power assigned to the azimuthal mode \(m = 1\),

\begin{eqnarray}
D_{LL}^{E} & = & \frac{L^{6}}{8 B_{E}^{2} R_{E}^{2}}\, P_{E}(f_{d}), \nonumber \\
D_{LL}^{B} & = & \frac{M^{2} L^{4}}{8 q^{2}\gamma^{2} B_{E}^{2} R_{E}^{4}}\, P_{B}(f_{d}),
\label{eq:5}
\end{eqnarray}

with \(M\) the first invariant, \(B_{E} = 3.11\times10^{-5}\) T and the result in day\(^{-1}\). The electric term dominates, with a median ratio \(D_{LL}^{E}/D_{LL}^{B}\) of 70 at \(L = 3\), 37 at \(L = 4\), 15 at \(L = 5\) and 12 at \(L = 6\), and the sum is compared with the network's \(D_{LL}\) at 1.8 MeV and \(\alpha = 90\ensuremath{^\circ}\) from the reconstruction cube of the September 2014 event, averaged over the same 60-min windows and interpolated to the \(L\) grid of the simulation. The comparison covers \(L = 3\) to 6.3, where the reconstruction is constrained by both probes and the simulated plane lies inside the magnetopause throughout, and window centres from 20:30 UT on 11 September to 02:20 UT on 13 September (180 windows). The event phases are separated at the times of S1 (23:48 UT), S2 (15:58 UT) and the start of the magnetic cloud (22:33 UT) at the bow shock nose, from OMNI: before S1 (17 windows), between the two shocks (97), the sheath of S2 (43) and the cloud (23). A window that contains a shock, that is, one whose centre lies within 30 min before it, is assigned to the phase that follows the shock. Correlations are computed on \(\log_{10} D_{LL}\) separately at each \(L\), because the common steep dependence on \(L\) inflates any pooled correlation, and the lagged cross-correlation is computed at fixed \(L\) for lags of \ensuremath{-}120 to +120 min in steps of 10 min. The network never sees the wave field. Since the inferred coefficient remains close to its Kp-based prior (Section~\ref{sec:5.5}), the comparison tests whether the coefficient that the network derives from the drivers under that prior follows the simulated wave activity; it does not by itself show that the fluxes constrain it.

A second set of runs covers 24 h of the trailing part of the high-speed stream, from 12:00 UT on 23 September to 12:00 UT on 24 September 2014, with the same grid and numerical parameters. The input is the Wind magnetic field and plasma at 3 s, propagated to the upstream boundary, with 2 h of steady solar wind from 05:50 UT and a ramp to the measured values. In the control run the solar wind enters as plane fronts, as in the run of the shocks, which requires a uniform \(B_{x}\); it is set to its mean of 2.6 nT. Since the fluctuations of this interval are Alfv\'enic (Supplementary Material, Section S3), a second run, branched from the control at 11:50 UT on 23 September, replaces the measured fluctuations of period below 20 min by a three-dimensional, divergence-free field of Alfv\'enic fluctuations of the magnetic field and velocity in the same band, with the magnetic perturbation perpendicular to the local mean field. Three further runs repeat it with independent realizations of the fluctuations, drawn from the same spectrum with different random phases. The radial diffusion coefficients are computed as above, for window centres from 13:00 UT on 23 September to 11:20 UT on 24 September, during which Kp lies between 2.3 and 4.

\subsection{Ground ULF wave power}\label{sec:4.7}

The ULF wave power on the ground is computed from the 10-s data of the IMAGE magnetometer network \citep{tanskanen2009}, at the 26 stations with \(L\) between 2.9 and 7.3, which lie at geographic longitudes of 5\ensuremath{^\circ} to 31\ensuremath{^\circ} E, with the procedure of \citet{dasilva2019}. The geographic north and east components are band-pass filtered with a zero-phase Butterworth filter of order 4 in the Pc5 (1.7 to 6.7 mHz) and Pc4 (7 to 22 mHz) bands, and the power spectral density is computed in Hamming windows of 180 min stepped by 5 min, for windows with at least 90 \% of valid samples; the power is the mean spectral density in the band, summed over the two components. The \(L\) of each station is the apex distance of the IGRF field line traced from it, without an external field. For the comparison with the inferred coefficient, \(D_{LL}\) at 2.1 MeV, \(\alpha = 90\ensuremath{^\circ}\) and MLT = 5 h is averaged over the same windows, and the stations within 0.25 of each value of \(L\), three or four in each case, are combined through the median of \(\log_{10}\) of the power. The power is converted to a radial diffusion coefficient with the proportionality between the electric diffusion coefficient and the power on the ground of \citet{ozeke2014}: at each \(L\), the electric coefficient of their Equation~(23) at \(\mathrm{Kp}_{0} = 1.7\), the median Kp of the reference windows, is multiplied by the ratio of the power of each window to the median power of the windows of the three weeks with Kp between 1 and 2.3. The scaling assumes that the power of the network in those windows corresponds to the median power on which the expression of \citet{ozeke2014} is based, and it uses the sum of the two horizontal components where those authors use the east component. Because the network covers a single sector of longitude, its power carries a daily modulation with local time, which is removed, where stated, by a 24-h running mean of both series.

\section{Results}\label{sec:5}

Unless stated otherwise, the numbers in this section refer to the reference model of Section~\ref{sec:3.7}.

\subsection{Fidelity of the reconstruction}\label{sec:5.1}

\begin{figure*}[t]
\centering
\includegraphics[width=1.0\textwidth]{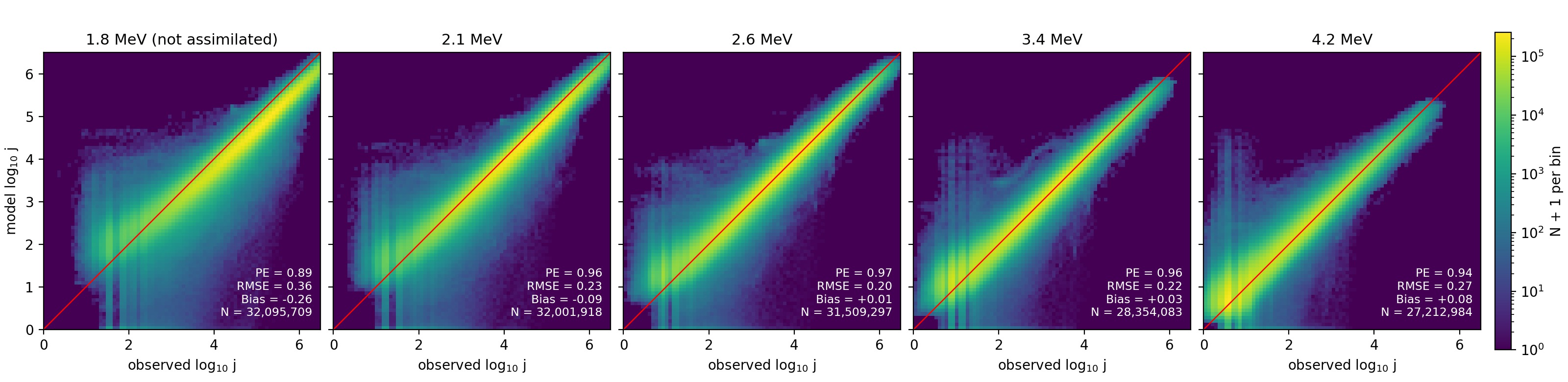}
\caption{Model against observed \(\log_{10}\) j for the REPT channels (1.8 to 4.2 MeV; 1.8 MeV not assimilated), probes A and B, at \(L \geq 3\), January 2014 to December 2016. Each panel is a two-dimensional histogram over all times and pitch angles; the color scale, common to all panels, gives the density as N + 1 per bin, and the red line is the 1:1 relation. The model is averaged over each pitch-angle bin, and points are weighted by the fraction of the bin outside the loss cone. PE, RMSE and bias are computed in \(\log_{10}\) j.}
\label{fig:2}
\end{figure*}

Figure~\ref{fig:2} compares the reconstruction with the REPT observations of both probes at \(L \geq 3\) over the whole training interval, January 2014 to December 2016, for \(1.51 \times 10^{8}\) points weighted by the fraction of each pitch-angle bin outside the loss cone. In \(\log_{10} j\) the prediction efficiency (PE) is 0.96 at 2.1 MeV, 0.97 at 2.6 MeV, 0.96 at 3.4 MeV and 0.94 at 4.2 MeV, the root-mean-square error lies between 0.20 and 0.27 and the bias between \ensuremath{-}0.09 and +0.08; for the assimilated and withheld channels together, PE = 0.97, RMSE = 0.27 and the bias is \ensuremath{-}0.05. These numbers measure the quality of the fit, not predictive skill: the network was trained on these channels, over these three years and along these orbits. The 1.8 MeV channel, withheld from training, is the nearest the data set comes to an independent check, but it samples the same interval and the same orbits and differs from the assimilated channels only in energy. Its PE of 0.89, RMSE of 0.36 and bias of \ensuremath{-}0.26 therefore test the interpolation of the model in energy, at an energy where REPT and MagEIS disagree (Section~\ref{sec:2.1}), and not its ability to predict.

The prediction efficiency over three years is not directly comparable with that of a single storm. The longer interval covers a wider range of flux, which increases the variance of the observations and with it the PE for the same error, so that the prediction efficiency of 0.96 obtained at 2.1 MeV over the three years (Figure~\ref{fig:2}) and that of 0.94 obtained at the same energy, with the same weighting, for 8 to 28 September 2014 are consistent. The vertical streaks at low observed flux in Figure~\ref{fig:2}, along which the model spans more than a decade at a nearly fixed observed value, are a counting effect. Where REPT registers one or two counts in a minute, the 1-min flux takes discrete values, one count divided by the five or six records of the minute, while the model varies continuously. Such points are 2 \% of the positive measurements at 2.1 MeV and 21 \% at 4.2 MeV. Minutes with no counts, 1.5 \% and 16 \% of the valid measurements at the same energies, do not enter the fit, so that at these levels the observed flux is biased high.

\begin{figure*}[t]
\centering
\includegraphics[width=0.95\textwidth]{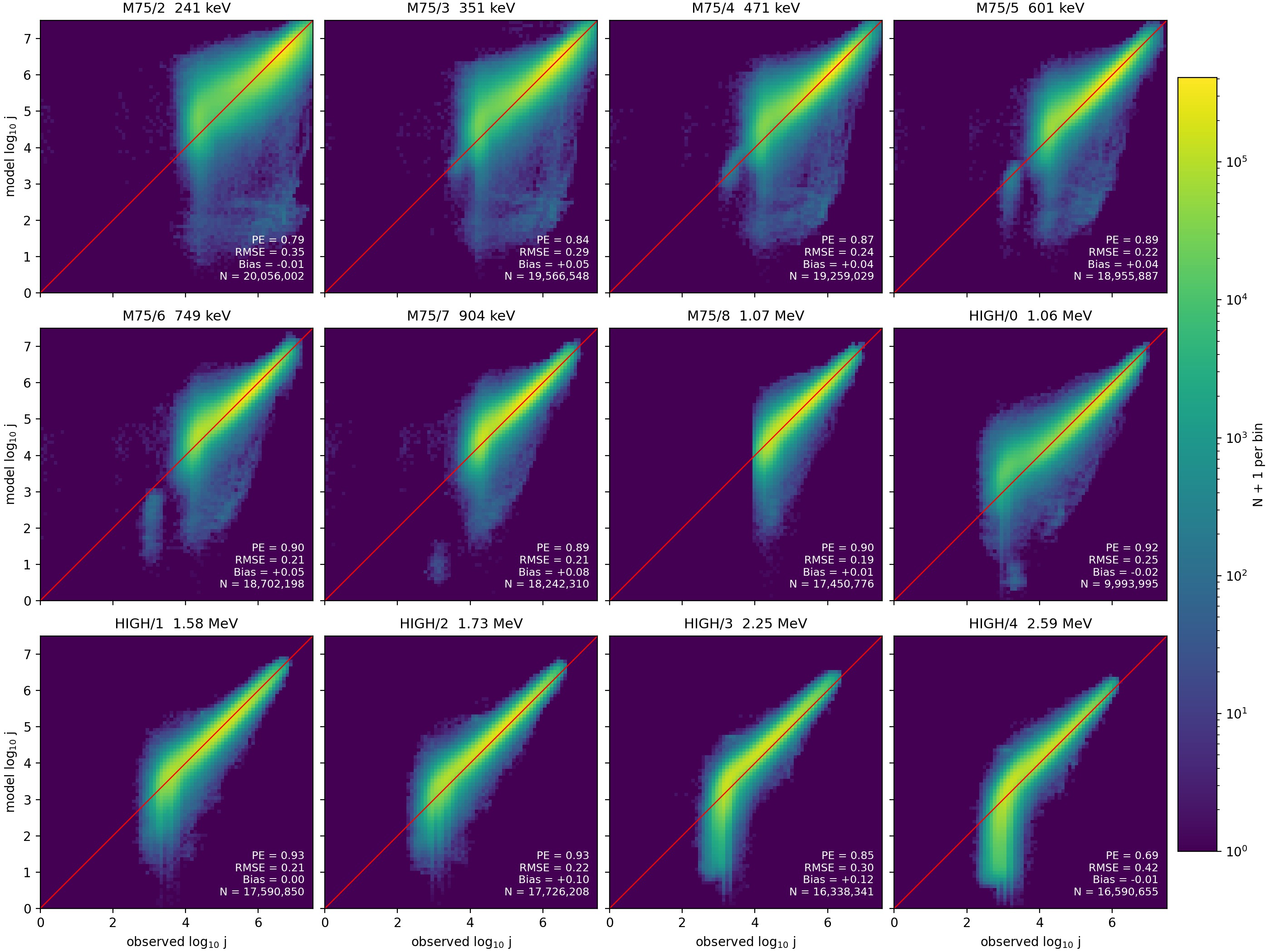}
\caption{Model against observed \(\log_{10}\) j for the twelve MagEIS channels used in training (M75/2 to M75/8 and HIGH/0 to HIGH/4, 0.24 to 2.6 MeV), probes A and B, at \(L \geq 3\), January 2014 to December 2016, as in Figure~\ref{fig:2}. The channels HIGH/3 and HIGH/4 approach their background below a REPT flux of \(10^{3}\) cm\(^{-2}\) s\(^{-1}\) sr\(^{-1}\) MeV\(^{-1}\), where the model follows REPT, and are reproduced less closely than the other channels (Sections~\ref{sec:2.1} and \ref{sec:5.1}).}
\label{fig:mageis}
\end{figure*}

For the pitch-angle bins that lie entirely outside the loss cone, 96 \% of the REPT points and 93 \% of the MagEIS points, the comparison over the three years is as follows, with the bias expressed as the ratio of the model to the observation (Figure~\ref{fig:mageis} shows the scatter plots of the twelve MagEIS channels). The reconstruction reproduces the MagEIS seed channels (0.24 to 0.9 MeV) with ratios between 0.96 and 1.19 and PE from 0.79 to 0.90, the MagEIS channels from 1.07 to 1.73 MeV with ratios between 0.96 and 1.26 and PE from 0.91 to 0.94, and the REPT channels from 2.1 to 4.2 MeV with ratios between 0.82 and 1.21 and PE from 0.94 to 0.97. With the weighting of Figure~\ref{fig:2}, which includes the bins partly inside the loss cone, the prediction efficiencies are the same within 0.01. The two MagEIS channels above 2 MeV (2.25 and 2.59 MeV) are reproduced less closely, with ratios of 1.32 and 0.99 and PE of 0.85 and 0.71: where the REPT flux is below \(10^{3}\) cm\(^{-2}\) s\(^{-1}\) sr\(^{-1}\) MeV\(^{-1}\) these channels approach their background and exceed REPT by up to an order of magnitude (Section~\ref{sec:2.1}), and the model follows REPT. The measurements at \(L < 3\) were assimilated with nearly full weight (Section~\ref{sec:3.7}) and are left out of these statistics because there the two instruments disagree: the two channels read near \(10^{4}\) cm\(^{-2}\) s\(^{-1}\) sr\(^{-1}\) MeV\(^{-1}\) where the model, following REPT, gives \(10^{2.3}\) to \(10^{2.5}\). With those measurements included their PE falls to 0.18 and \ensuremath{-}0.21. In the withheld REPT 1.8 MeV channel the model lies at 0.56 of the observation, with PE of 0.90, and at 1.26 of the MagEIS HIGH/2 channel at 1.73 MeV: at this energy, where REPT reads a factor of 2.8 above MagEIS (Section~\ref{sec:2.1}), the reconstruction lies between the two instruments. For the September 2014 event alone, with the weighting of Figure~\ref{fig:2}, the prediction efficiency of the REPT channels is 0.89 at 1.8 MeV, 0.94, 0.94 and 0.91 at 2.1, 2.6 and 3.4 MeV, and 0.74 at 4.2 MeV, where the low fluxes of 13 to 22 September, from the depletion until the recovery begins, place the channel near its counting floor.

\begin{figure*}[t]
\centering
\includegraphics[width=0.6\textwidth]{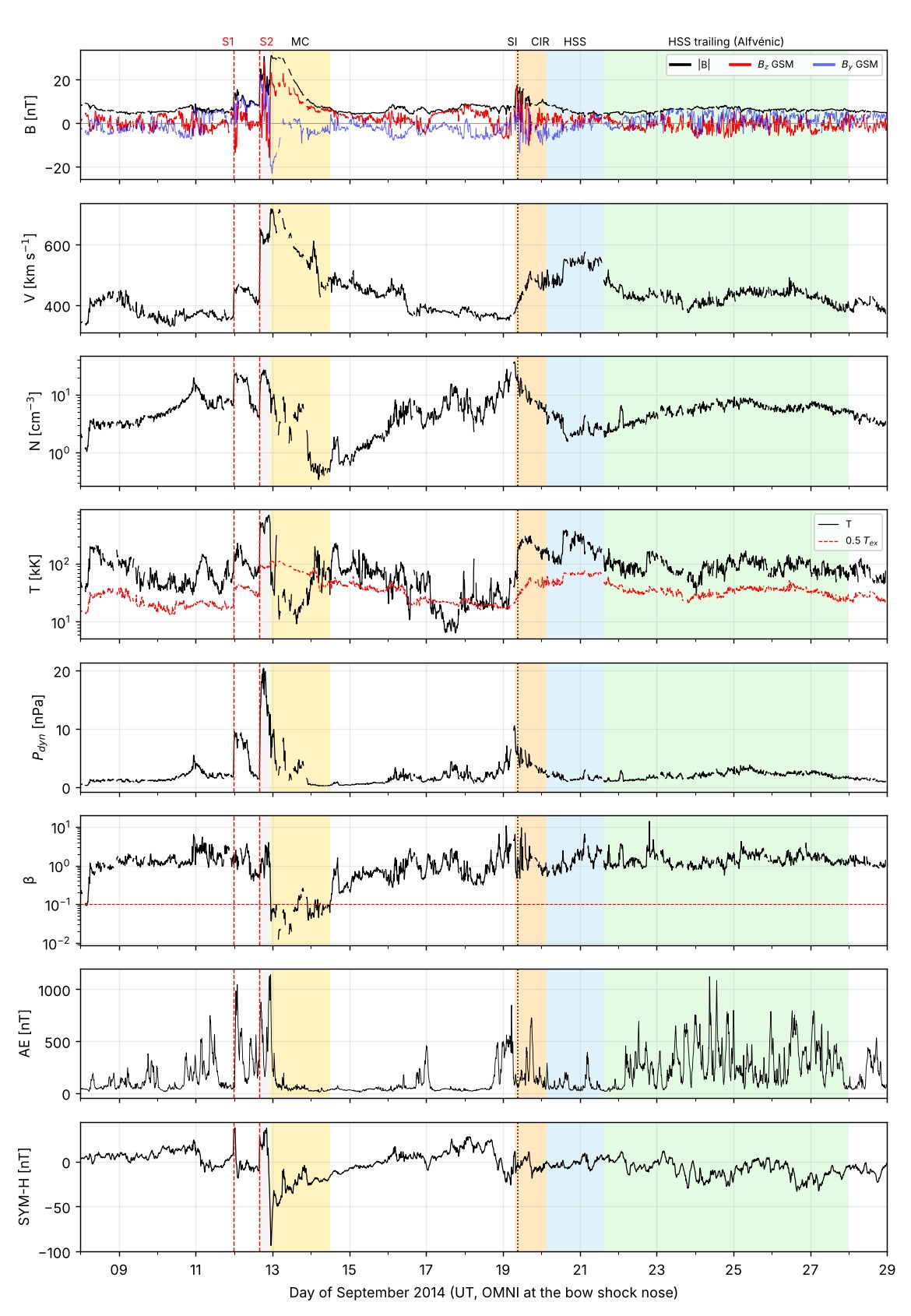}
\caption{Solar wind and geomagnetic activity, 8 to 28 September 2014 (OMNI, 1 min averaged to 10 min, at the bow shock nose). From top to bottom: \textbar B\textbar{} and the GSM components Bz (red) and By (blue); proton speed; density; temperature, with half the temperature expected for the measured speed (red dashed, \citealt{lopez1987}); dynamic pressure; plasma \(\beta\), with \(\beta\) = 0.1 (red dashed); AE; SYM-H. Red dashed lines: interplanetary shocks S1 (23:48 UT on 11 September) and S2 (15:58 UT on 12 September); grey: sheath behind S2; yellow: magnetic cloud (MC, 22:33 UT on 12 September to 12:05 UT on 14 September; Supplementary Material, Section S1); dotted line: stream interface (SI, about 09:00 UT on 19 September); orange: corotating interaction region (CIR); blue: plateau of the high-speed stream (HSS); green: trailing region of the stream, with Alfv\'enic fluctuations (Supplementary Material, Section S3).}
\label{fig:3}
\end{figure*}

Figure~\ref{fig:3} shows the solar wind and geomagnetic conditions of the September 2014 event, with the interplanetary structures that are described in Section~\ref{sec:5.3.1}.

\begin{figure*}[t]
\centering
\includegraphics[width=0.95\textwidth]{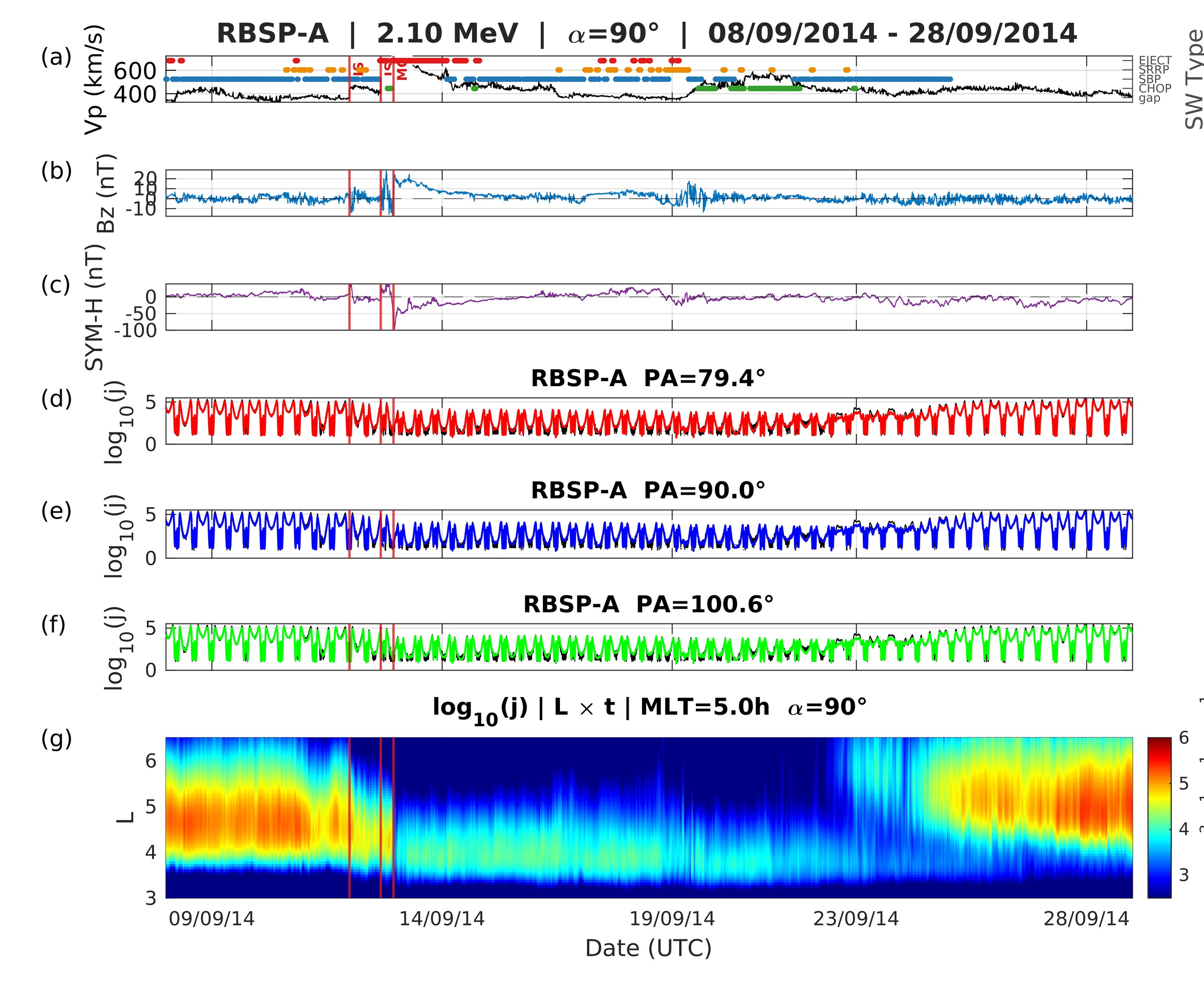}
\caption{Observed and reconstructed flux along the orbit of probe A, 8 to 28 September 2014, 2.1 MeV: (a to c) Vp with the \citet{li2020} categories, Bz and SYM-H; (d to f) \(\log_{10}\) j at local pitch angles of 79.4\ensuremath{^\circ}, 90.0\ensuremath{^\circ} and 100.6\ensuremath{^\circ}, REPT in black and model in color; (g) reconstructed \(\log_{10}\) j(L, t) at \ensuremath{\alpha} = 90\ensuremath{^\circ} and MLT = 5 h. The flux j is in cm\(^{-2}\) s\(^{-1}\) sr\(^{-1}\) MeV\(^{-1}\). Vertical lines mark the interplanetary shocks.}
\label{fig:4}
\end{figure*}

Figure~\ref{fig:4} shows the along-track comparison for the September 2014 event at 2.1 MeV and at three pitch angles near 90\ensuremath{^\circ}, with the solar wind speed, the interplanetary magnetic field and SYM-H. The model follows the electron flux depletion after the shocks of 11 and 12 September and the electron flux recovery from 22 September at every orbit, including the orbit-to-orbit variation of the outer edge of the belt.

\subsection{Closure of the transport equation}\label{sec:5.2}

Along the orbits of the two probes during the September 2014 event, at a local pitch angle of 90\ensuremath{^\circ} (a median equatorial pitch angle of 72\ensuremath{^\circ}), the right-hand side of Equation~(\ref{eq:1}) explains the corrected time derivative with \(R^{2}\) of 0.58 (probe A) and 0.59 (probe B) at 2.1 MeV and of 0.45 and 0.57 at 2.6 MeV, with correlations of 0.73 to 0.80. At 3.4 MeV \(R^{2}\) is \ensuremath{-}9.0 for probe A and 0.43 for probe B, and at 4.2 MeV \ensuremath{-}91 and \ensuremath{-}0.26, with correlations of 0.38 and 0.68 and of 0.23 and 0.44. The large negative values of probe A come from two samples between 20:20 and 22:35 UT on 12 September, in the sheath of S2 and at the arrival of the magnetic cloud, where the right-hand side exceeds the time derivative by two orders of magnitude; the largest residuals of both probes at all four energies fall in that interval. \(R^{2}\) is not robust to such samples. Without the 1 \% of the samples with the largest right-hand side it is 0.35 and 0.37 at 2.1 MeV, 0.29 and 0.38 at 2.6 MeV, 0.28 and 0.33 at 3.4 MeV and 0.09 and \ensuremath{-}0.11 at 4.2 MeV, so that part of the \(R^{2}\) at 2.1 MeV also comes from the large excursions of the sheath, which the model reproduces at that energy. The median absolute residual is 0.92 to 1.09 times the median absolute time derivative at all four energies: for a typical sample the equation leaves unexplained a rate comparable to the rate of change itself. In the highest channel the equation does not explain the variation of \(f\). This limitation worsened with the successive warm restarts while the global physics loss decreased: after stage 3, \(R^{2}\) at 4.2 MeV was 0.01 and 0.06 for the two probes, against 0.55 and 0.52 at 2.1 MeV. It may reflect the dominant weight of the lower-energy channels in the training batch, half of which is MagEIS, and the counting noise of the 4.2 MeV channel during depleted intervals; neither explanation has been tested. The closure must be read together with the fidelity: a model can fit the flux closely and still leave part of its time derivative unexplained by the five fields, and that part is the measure of what the diagonal, dipole, memoryless formulation of Section~\ref{sec:3} cannot represent.

At the MagEIS energies the closure is similar: from 0.35 to 1.8 MeV \(R^{2}\) is 0.57 to 0.68 for probe A and 0.37 to 0.57 for probe B, increasing with energy, and at an equatorial pitch angle of 45\ensuremath{^\circ} it is 0.36 to 0.72 for probe A and 0.14 to 0.58 for probe B over the nine energies from 0.35 to 4.2 MeV, without the outliers of probe A. The budget is dominated by the net local term, whose median is 0.84 to 0.92 day\(^{-1}\) at all nine energies and both pitch angles. At 2.1 MeV the medians of the absolute terms, divided by \(f\), are 0.9 day\(^{-1}\) for \(S - f/\tau\), 0.4 for energy diffusion, 0.14 for radial diffusion and 0.003 for pitch-angle diffusion, against 1.0 day\(^{-1}\) for the time derivative. Pitch-angle diffusion does not contribute, at this pitch angle or at an equatorial pitch angle of 45\ensuremath{^\circ} (Section~\ref{sec:5.3.2}), and the lifetime, which sets the largest term, remains at its prior (Section~\ref{sec:5.5}). During the recovery of 22 to 28 September the medians at 2.1 MeV, the same for the two probes to within 0.05 day\(^{-1}\), are +1.6 day\(^{-1}\) for energy diffusion, +0.13 for radial diffusion and \ensuremath{-}1.5 for the net local term, against a time derivative of +0.5 day\(^{-1}\): the inflow through \(D_{EE}\) is nearly balanced by the loss, which corresponds to \(\tau \approx 0.7\) d, the source being negligible at all energies (Section~\ref{sec:5.3.2}). The budget integrated over energy bands, which gives the test proposed by \citet{jaynes2015}, is presented in Section~\ref{sec:5.3.3}.

\subsection{The inferred fields during the September 2014 storm}\label{sec:5.3}

\subsubsection{The event}\label{sec:5.3.1}

We examine one event in detail \citep{alves2016,medeiros2019,dasilva2019,dasilva2020}. The interval of 8 to 28 September 2014 contains two interplanetary shocks, on 11 and 12 September, the arrival of a magnetic cloud on 12 September and a high-speed stream from about 20 September, so that it combines the two classes of driver of Section~\ref{sec:1} within three weeks; the flux beyond \(L \approx 4.5\) falls by more than two orders of magnitude after the cloud \citep{alves2016} and recovers from 22 September, first beyond \(L \approx 5\) and then inward to \(L \approx 4\) \citep{dasilva2019}. The interplanetary structures are marked in Figure~\ref{fig:3}. The magnetic cloud, observed by Wind from 21:35 UT on 12 September to 11:20 UT on 14 September with a median plasma \(\beta\) of 0.01, is described by a self-similarly expanding, left-handed Lundquist flux rope whose axis lies close to the ecliptic (\(\theta \approx -6\ensuremath{^\circ}\), \(\varphi \approx 31\ensuremath{^\circ}\) in GSE) and which Wind crossed near its boundary (\(|p| \approx 0.9\) to 1); the field at 1 AU was dominated by the northward azimuthal component, which accounts for the more than 30 h of northward \(B_{z}\) that followed the sheath (Supplementary Material, Section S1, Figures S1 and S2 and Table S1). The corotating interaction region, with the stream interface at about 09:00 UT on 19 September, and the fast stream that follows carry outward-propagating Alfv\'enic fluctuations, weak in the interaction region and strongest in the trailing part of the stream, from 15:00 UT on 21 September to 28 September, where the normalized cross helicity has a median of 0.77 and 92 \% of the 3-h windows are Alfv\'enic; this is the interval in which AE remains at a few hundred nT and the belt recovers (Supplementary Material, Section S3, Figures S8 and S9 and Table S4). The apogee of the probes was in the dawn sector, at MLT \ensuremath{\approx} 4.8 h, with good coverage of \(L \approx 6\) to 6.5. The same event is the subject of the global MHD simulation of Section~\ref{sec:5.6}. The inferred fields for other storms of the training interval, with apogees in the post-noon and afternoon sectors, are examined in a companion paper (L. A. Da Silva et al. 2026, in preparation).

In addition to magnetopause shadowing and outward radial transport, wave-particle interactions may have contributed to the pitch-angle-dependent evolution of relativistic electrons during the 12 September 2014 dropout. \citet{medeiros2019} investigated electromagnetic ion cyclotron (EMIC) wave activity observed by Van Allen Probe B and its association with the reconfiguration of relativistic electron pitch-angle distributions during this event. The observations provide evidence for an additional, potentially energy and pitch-angle-dependent loss process that may operate alongside the large-scale transport mechanisms.
The present FIRE implementation does not explicitly incorporate the observed EMIC wave spectra or wave-derived diffusion coefficients. Consequently, although the reconstructed flux reproduces much of the observed depletion, the inferred transport fields cannot independently establish the relative contributions of EMIC-driven scattering, magnetopause shadowing, and other wave-particle interactions.

\subsubsection{September 2014}\label{sec:5.3.2}

\begin{figure*}[t]
\centering
\includegraphics[width=0.95\textwidth]{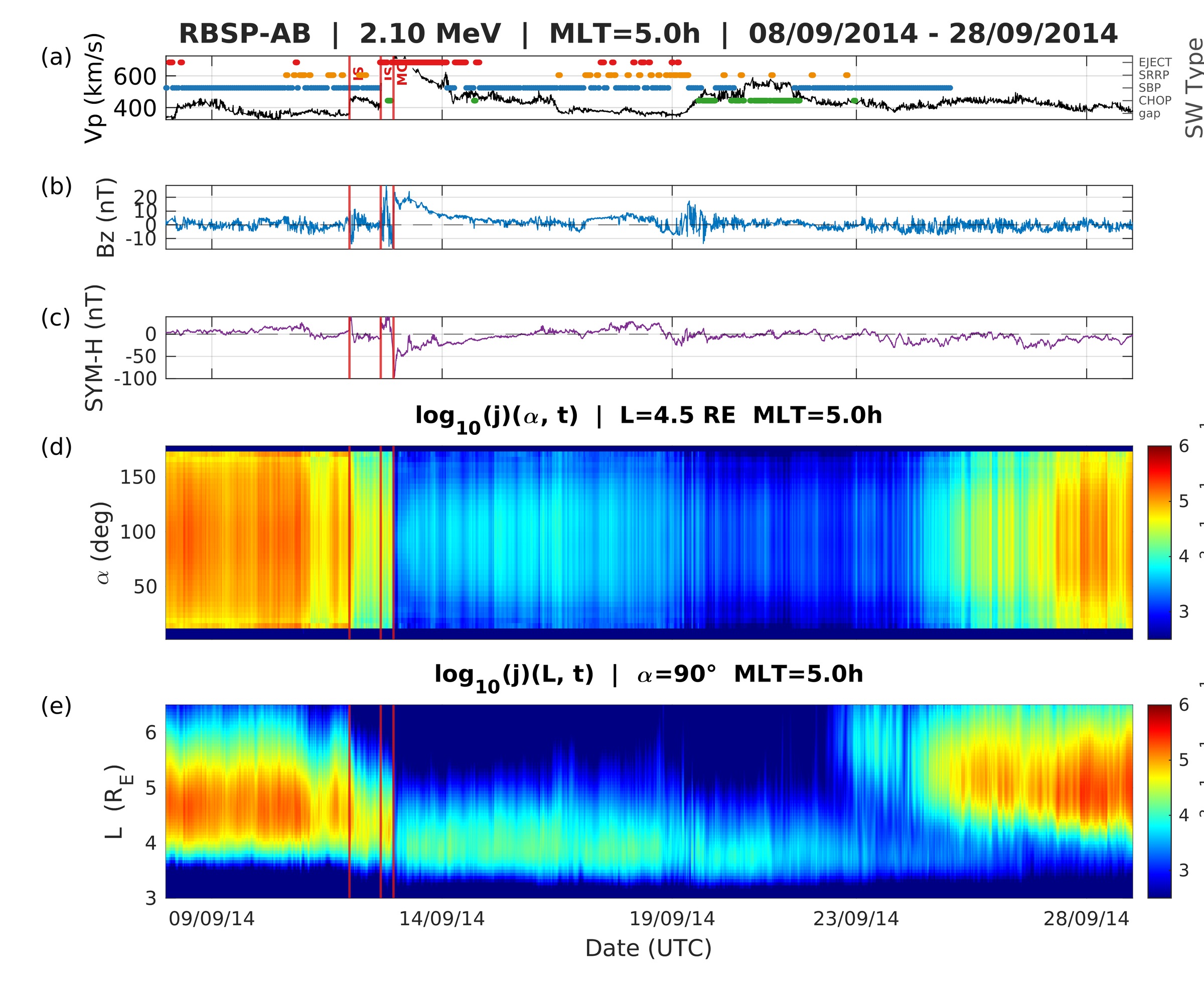}
\caption{Reconstructed flux, 8 to 28 September 2014, 2.1 MeV, MLT = 5 h: (a to c) Vp with the \citet{li2020} categories, Bz and SYM-H; (d) \(\log_{10}\) j(\ensuremath{\alpha}, t) at L = 4.5; (e) \(\log_{10}\) j(L, t) at \ensuremath{\alpha} = 90\ensuremath{^\circ}. Vertical lines mark the shocks and the cloud arrival.}
\label{fig:5}
\end{figure*}

\begin{figure*}[t]
\centering
\includegraphics[width=0.85\textwidth]{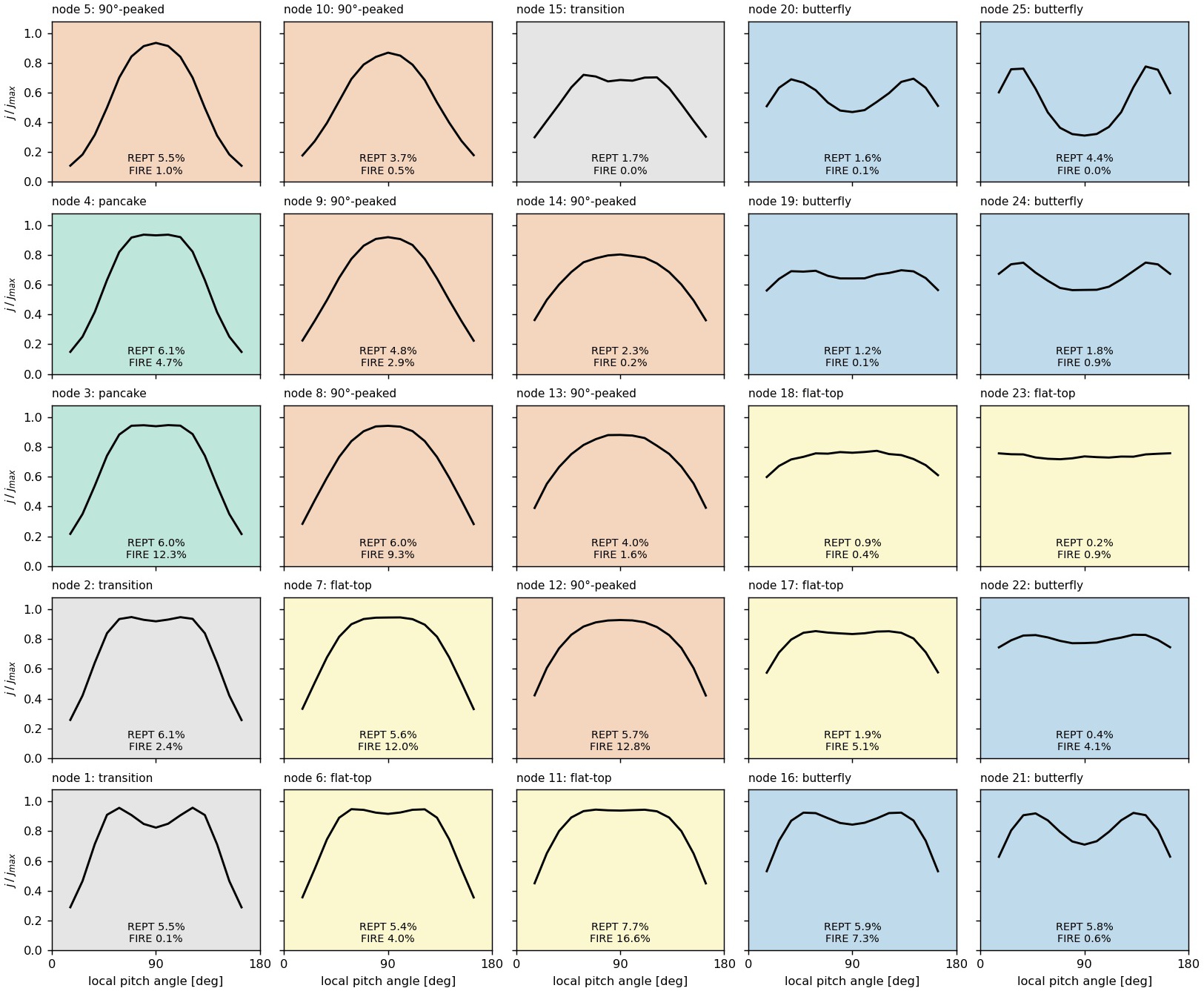}
\caption{Self-organizing map of the pitch-angle distributions measured by REPT at 2.1 MeV, 8 to 28 September 2014 (Van Allen Probes A and B near the magnetic equator). Each panel shows the reference vector of a node, the flux in the 15 local pitch-angle bins from 16\ensuremath{^\circ} to 164\ensuremath{^\circ} divided by its maximum, with the fraction of the observed distributions (REPT) and of the model distributions evaluated along the orbits (FIRE) assigned to it, for the 12,960 minutes at \(L \geq 3\). The background color gives the class assigned to the node: peaked at 90\ensuremath{^\circ}, pancake, flat-top, butterfly, or transition.}
\label{fig:somnodes}
\end{figure*}

\begin{figure*}[t]
\centering
\includegraphics[width=0.76\textwidth]{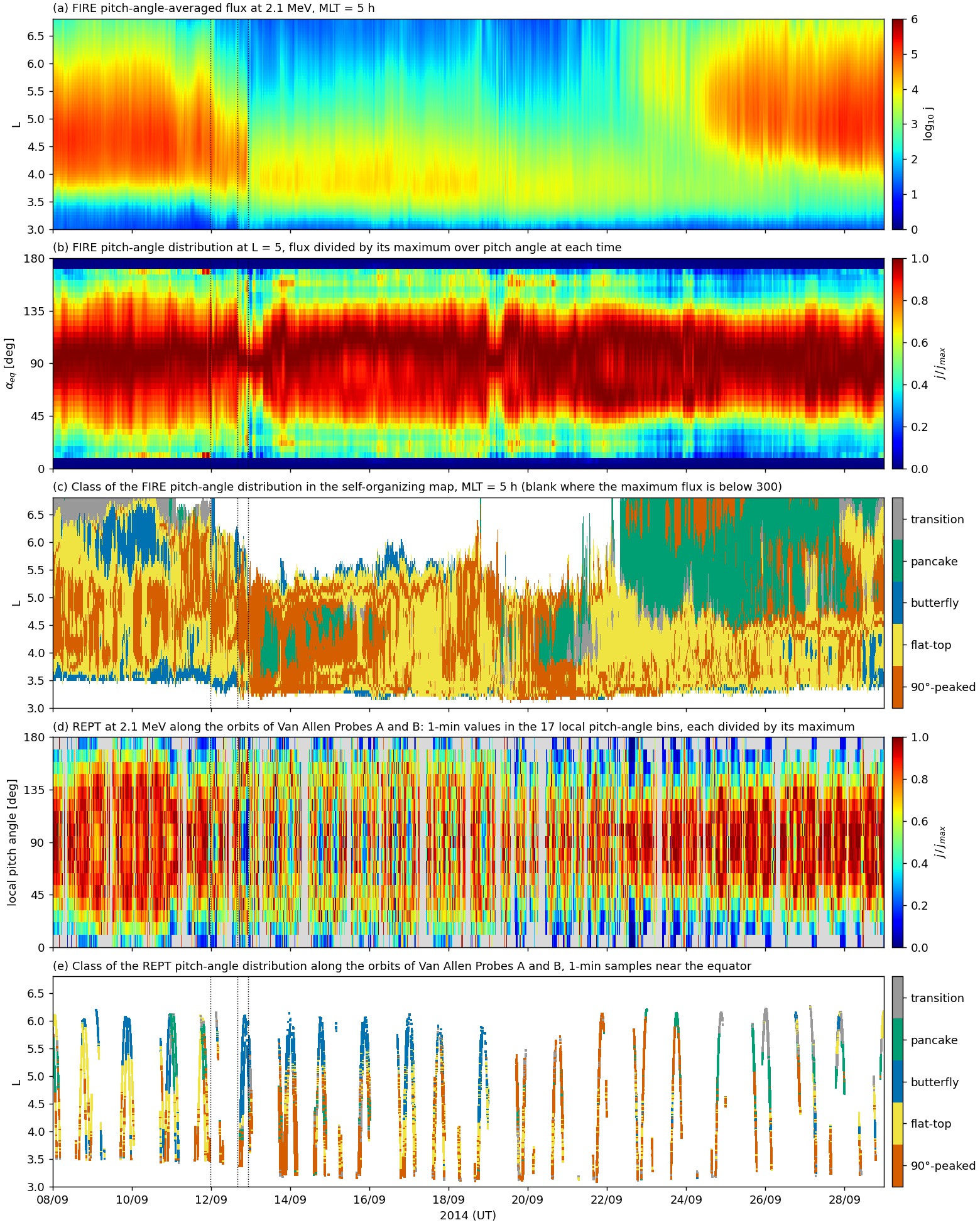}
\caption{Pitch-angle distributions at 2.1 MeV, 8 to 28 September 2014, in the reconstruction and in the observations. (a) Pitch-angle-averaged flux of the reconstruction, \(\log_{10} j(L, t)\), at MLT = 5 h. (b) Pitch-angle distribution of the reconstruction at \(L = 5\), the flux divided by its maximum over pitch angle at each time. (c) Class of the distribution of the reconstruction in the self-organizing map of Figure~\ref{fig:somnodes}, at MLT = 5 h; no class is assigned where the maximum flux is below 300 cm\(^{-2}\) s\(^{-1}\) sr\(^{-1}\) MeV\(^{-1}\). (d) REPT fluxes of Van Allen Probes A and B along their orbits, 1-min values in the 17 local pitch-angle bins, each divided by its maximum; where both probes have data the panel shows the geometric mean of the two ratios. (e) Class of the REPT distributions, one point per minute at the \(L\) of the probe, for the minutes used in the map. Vertical lines mark the shocks and the cloud arrival.}
\label{fig:padclass}
\end{figure*}

\begin{figure*}[t]
\centering
\includegraphics[width=0.95\textwidth]{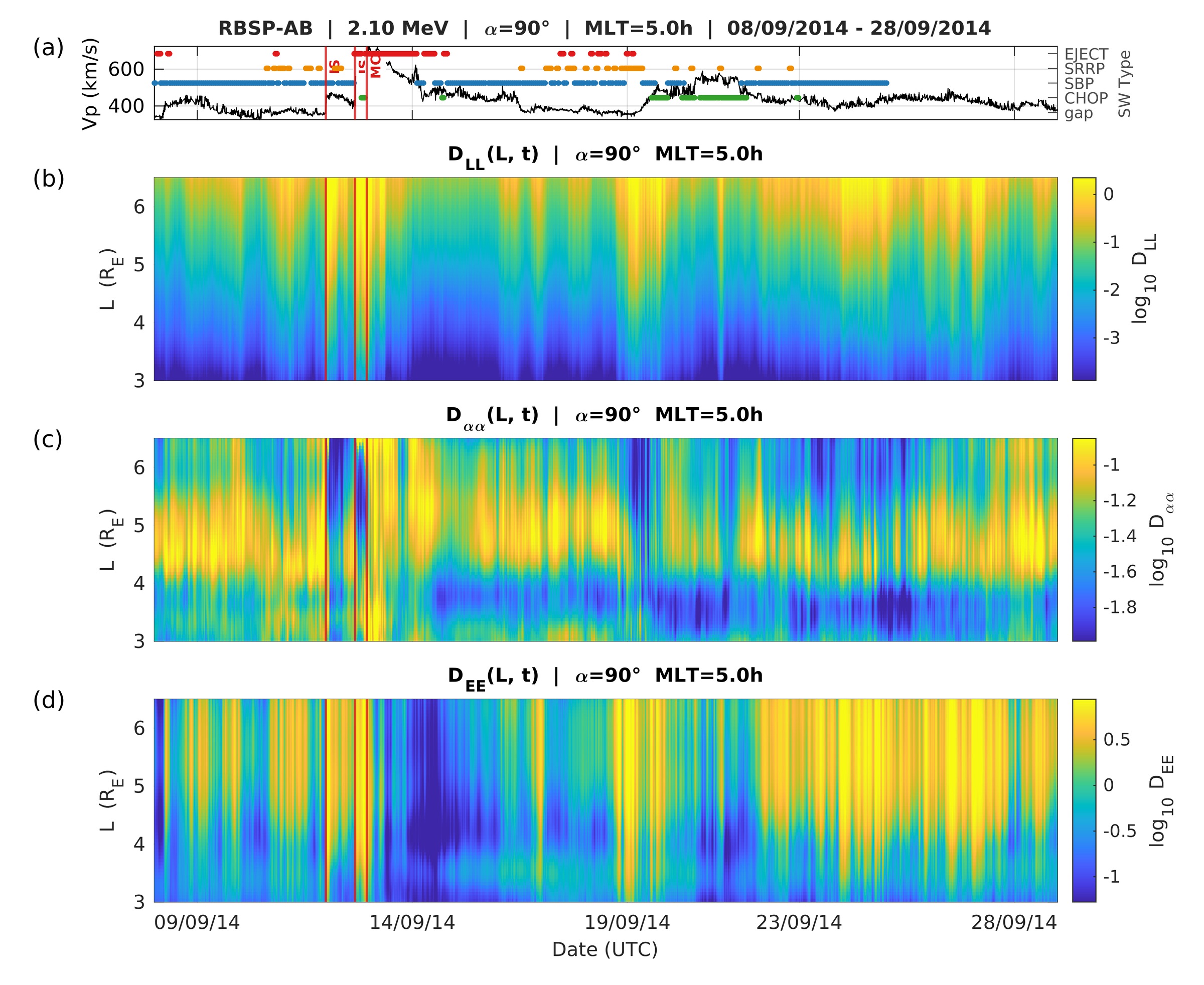}
\caption{Diffusion coefficients, 8 to 28 September 2014, 2.1 MeV, \ensuremath{\alpha} = 90\ensuremath{^\circ}, MLT = 5 h: (a) Vp with the \citet{li2020} categories; (b) \(\log_{10}\) \(D_{LL}\)(L, t); (c) \(\log_{10}\) \(D_{\alpha\alpha}\)(L, t); (d) \(\log_{10}\) \(D_{EE}\)(L, t). The color scales are in the units of the model, with time in units of \(\Delta t = 27\) d and \(L\) in units of 7: add 0.26 to \(\log_{10} D_{LL}\) to obtain day\(^{-1}\), and subtract 6.37 from \(\log_{10} D_{\alpha\alpha}\) and from \(\log_{10} D_{EE}\) to obtain s\(^{-1}\) and MeV\(^{2}\) s\(^{-1}\)..}
\label{fig:6}
\end{figure*}

Figure~\ref{fig:5} shows the reconstructed flux at 2.1 MeV and MLT = 5 h, as a function of \(L\) and time at \(\alpha = 90\ensuremath{^\circ}\) and as a function of \(\alpha\) and time at \(L = 4.5\), and Figures~\ref{fig:6} and \ref{fig:7} show the five inferred fields in the same coordinates. Figure~\ref{fig:8} is one frame of an animation, available as an ancillary file of this preprint, that shows the flux and the class of the pitch-angle distribution, defined below (Figure~\ref{fig:somnodes}), over the whole interval and at all local times. It shows in a single view the depletion of the belt beyond \(L \approx 4.5\) and its recovery, and the dependence of the reconstructed distributions on local time, which Figures~\ref{fig:5} and \ref{fig:padclass} show at MLT = 5 h only: before the storm, at \(L \geq 5\), the distributions are butterflies at 74 \% of the points on the night side (21 to 3 h MLT) and at none on the day side (9 to 15 h), where 62 \% are peaked at 90\ensuremath{^\circ}; in the depleted interval the butterflies remain at 40 \% of the night-side points with flux above the threshold, and during the recovery they are absent at all local times (1 \% or less).

At 2.1 MeV and \(\alpha = 90\ensuremath{^\circ}\) the median of \(\log_{10} j\) (Figure~\ref{fig:5}) is 5.1 at \(L = 4.5\) and 3.9 at \(L = 6\) before the first shock, 3.7 and 2.0 in the depleted interval from 06:00 UT on 13 September to 08:00 UT on 19 September, and 4.2 and 4.3 during the trailing part of the high-speed stream, from 22 to 28 September. The depletion is of 1.4 decades at \(L = 4.5\) and 1.9 decades at \(L = 6\); the recovery exceeds the pre-storm level at \(L = 6\) and remains below it at \(L \leq 4.5\), where the flux continues to decrease (\(\log_{10} j\) of 4.5, 4.1 and 3.5 at \(L = 4\) in the three intervals).

The pitch-angle distributions test the reconstruction in a way that the statistics of Section~\ref{sec:5.1} do not resolve. We fit \(j \propto \sin^{n}\alpha_{\mathrm{eq}}\) to the REPT bins with \(\alpha_{\mathrm{eq}} \geq 40\ensuremath{^\circ}\) at each minute along the orbits of both probes, and to the model at the same bins, and compare the medians of the index \(n\). At \(L = 4.75\) to 5.25 and 2.1 MeV the index rises from 0.47 before the storm to 1.36 during the recovery in the observations and from 0.58 to 1.10 in the model, and during the recovery it increases with energy, to 2.45 at 3.4 MeV and 3.10 at 4.2 MeV in the observations against 2.44 and 2.80 in the model. At \(L = 5.25\) to 5.75 the model is more peaked at 90\ensuremath{^\circ} than the observations, by 0.3 to 0.5 in the index. Near the apogee the two differ in kind: at \(L = 5.75\) to 6.25 the observed distributions are flat or butterfly-shaped, with a median index at 2.1 MeV of \ensuremath{-}0.53 before the storm and 0.01 during the recovery (0.42 at 3.4 MeV), whereas the model gives 0.07 and 1.08 (1.43). The reconstruction therefore reproduces the concentration of the distributions toward 90\ensuremath{^\circ} during the recovery, and its increase with energy, at \(L \approx 5\), but it underestimates the butterfly distributions observed near the apogee, in the dawn sector: for the samples taken near the equator at 2.1 MeV, the observed flux before the storm peaks at 1.3 times its value at 90\ensuremath{^\circ} near \(\alpha_{\mathrm{eq}} = 50\ensuremath{^\circ}\), against 1.1 times in the model, and during the recovery the model has no minimum at 90\ensuremath{^\circ}. Such distributions are usually attributed to drift-shell splitting and magnetopause shadowing \citep{sibeck1987}, which neither the dipole geometry nor an equation without a term in MLT represents (Section~\ref{sec:6.1}).
A classification of the distributions complements the index, since a single power law does not describe a distribution with a minimum at 90\ensuremath{^\circ}. Following \citet{souza2016}, we trained a self-organizing map of \(5 \times 5\) nodes on the REPT distributions of the three weeks: the 1-min fluxes at 2.1 MeV in the 15 local pitch-angle bins from 16\ensuremath{^\circ} to 164\ensuremath{^\circ}, each divided by its maximum, for the 15,622 minutes of the two probes in which the equatorial pitch angles sampled reach at least 75\ensuremath{^\circ}, the 15 bins are valid and the maximum flux exceeds 300 cm\(^{-2}\) s\(^{-1}\) sr\(^{-1}\) MeV\(^{-1}\). The comparison with the model uses the 12,960 of these minutes at \(L \geq 3\), the range in which the fidelity of the model is evaluated (Section~\ref{sec:4.1}). We assigned each node, by inspection of its reference vector, to one of five classes (Figure~\ref{fig:somnodes}): peaked at 90\ensuremath{^\circ}, pancake (steep flanks and a flat maximum between about 60\ensuremath{^\circ} and 120\ensuremath{^\circ}), flat-top, butterfly, and a transition class of three nodes with a shallow minimum at 90\ensuremath{^\circ}. The distributions of the model, evaluated at the positions and in the bins of the measurements, were then assigned to the nodes of the same map. Over the three weeks the observations are butterflies in 21 \% of the minutes and the model in 13 \%, and the model falls in the class of the observation in 37 \% of the minutes and in its node in 13 \%. Figure~\ref{fig:padclass} shows where the two differ. From the second shock to 18 September the observations are butterflies in 96 \% of the minutes at \(L \geq 5.5\) and in 44 \% at \(L = 4.5\) to 5.5, against 67 \% and 11 \% in the model: the model has the butterflies near the apogee but not their extension down to \(L \approx 4.7\), and in the cube at MLT = 5 h its flux at \(L > 5.5\) is below the threshold through most of the depleted interval. During the recovery, at \(L = 4.5\) to 5.5, the two give pancake distributions in similar fractions (34 \% in the observations, 41 \% in the model). At \(L \geq 5.5\) the model gives pancake distributions in 70 \% of the minutes, whereas the observations fall in the transition class in 45 \%, in the pancake class in 22 \% and in the butterfly class in 7 \%: the observed distributions have the steep flanks of the model and, in addition, a shallow minimum at 90\ensuremath{^\circ} that the model lacks.

The radial diffusion coefficient at \(\alpha = 90\ensuremath{^\circ}\) (Figure~\ref{fig:6}b) spans from \(5\times10^{-5}\) day\(^{-1}\) at \(L = 3\) to about 10 day\(^{-1}\) at \(L = 6.5\), and it is the \citet{brautigam2000} prior at the Kp of the moment: over \(L = 3\) to 6.5 and the three weeks the median of \(\log_{10}\) of its ratio to the prior is 0.01, 86 \% of the points lie within 0.3 decade of the prior and 45 \% within 0.1 decade, for a prior width of 0.5 decade. Relative to the \citet{ozeke2014} expression at the same Kp it is 0.6 to 0.7 times at \(L = 3\), equal to within 20 \% at \(L = 4\) and 1.3 to 2.2 times larger at \(L \geq 5\). During the trailing part of the high-speed stream the medians are 0.010, 0.069 and 0.51 day\(^{-1}\) at \(L = 4\), 5 and 6, a factor of 2.1 to 2.8 above the pre-storm interval. This is the rise of the median Kp from 1.7 to 2.3 through the prior, not a response to the wave power: the ratio to the prior is the same in the two intervals (0.87 to 1.24).

\begin{figure*}[t]
\centering
\includegraphics[width=0.8\textwidth]{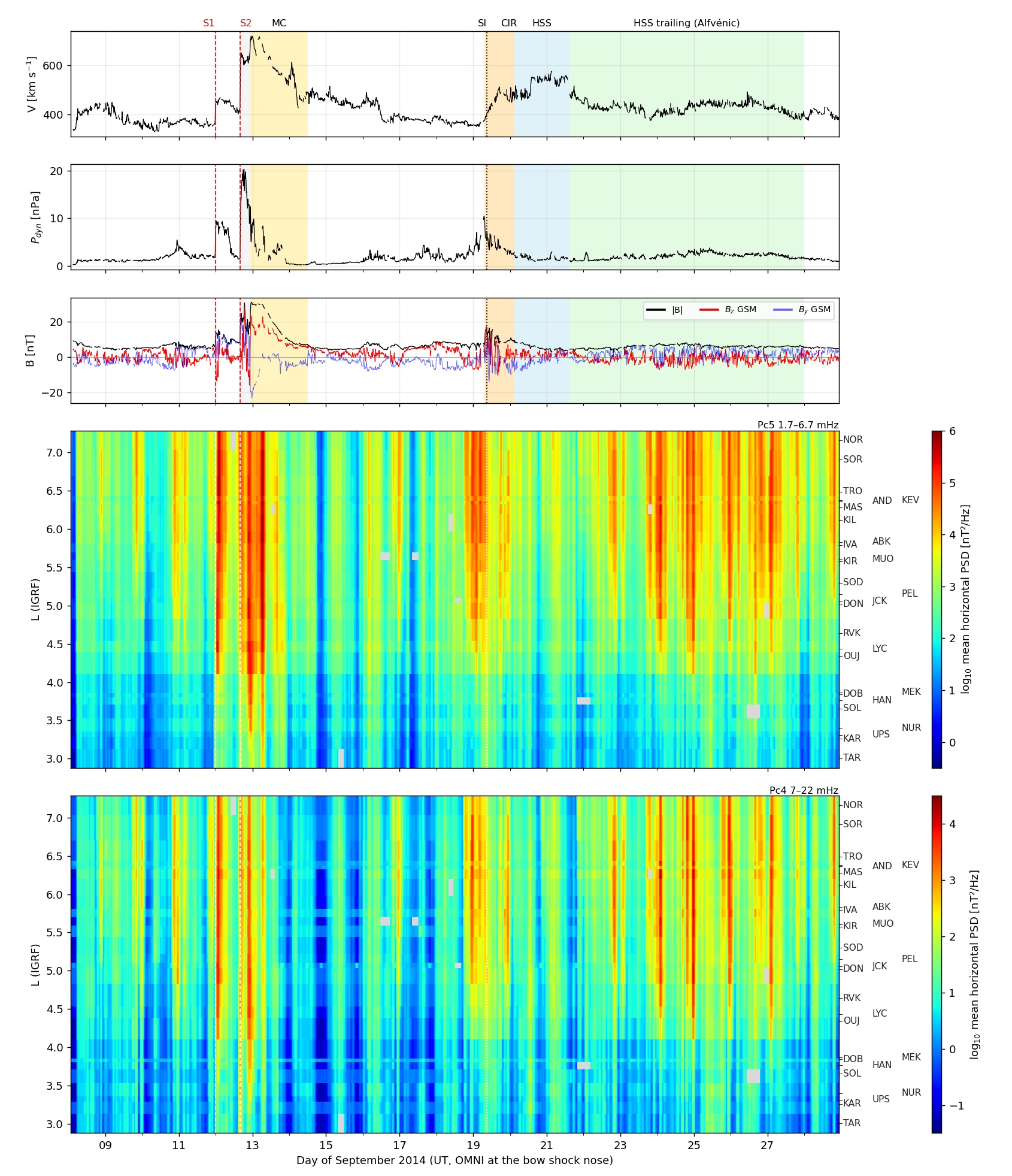}
\caption{Ground ULF wave power at the IMAGE magnetometer network, 8 to 28 September 2014. From top to bottom: solar wind speed, dynamic pressure and magnetic field (\textbar B\textbar, Bz and By in GSM) from OMNI at the bow shock nose; power spectral density of the horizontal field in the Pc5 band (1.7 to 6.7 mHz) as a function of the \(L\) of each station and of time; the same in the Pc4 band (7 to 22 mHz). Power in 180-min Hamming windows stepped by 5 min, sum of the geographic north and east components; station codes on the right. Lines and shading mark the interplanetary structures as in Figure~\ref{fig:3}.}
\label{fig:image}
\end{figure*}

\begin{figure*}[t]
\centering
\includegraphics[width=0.95\textwidth]{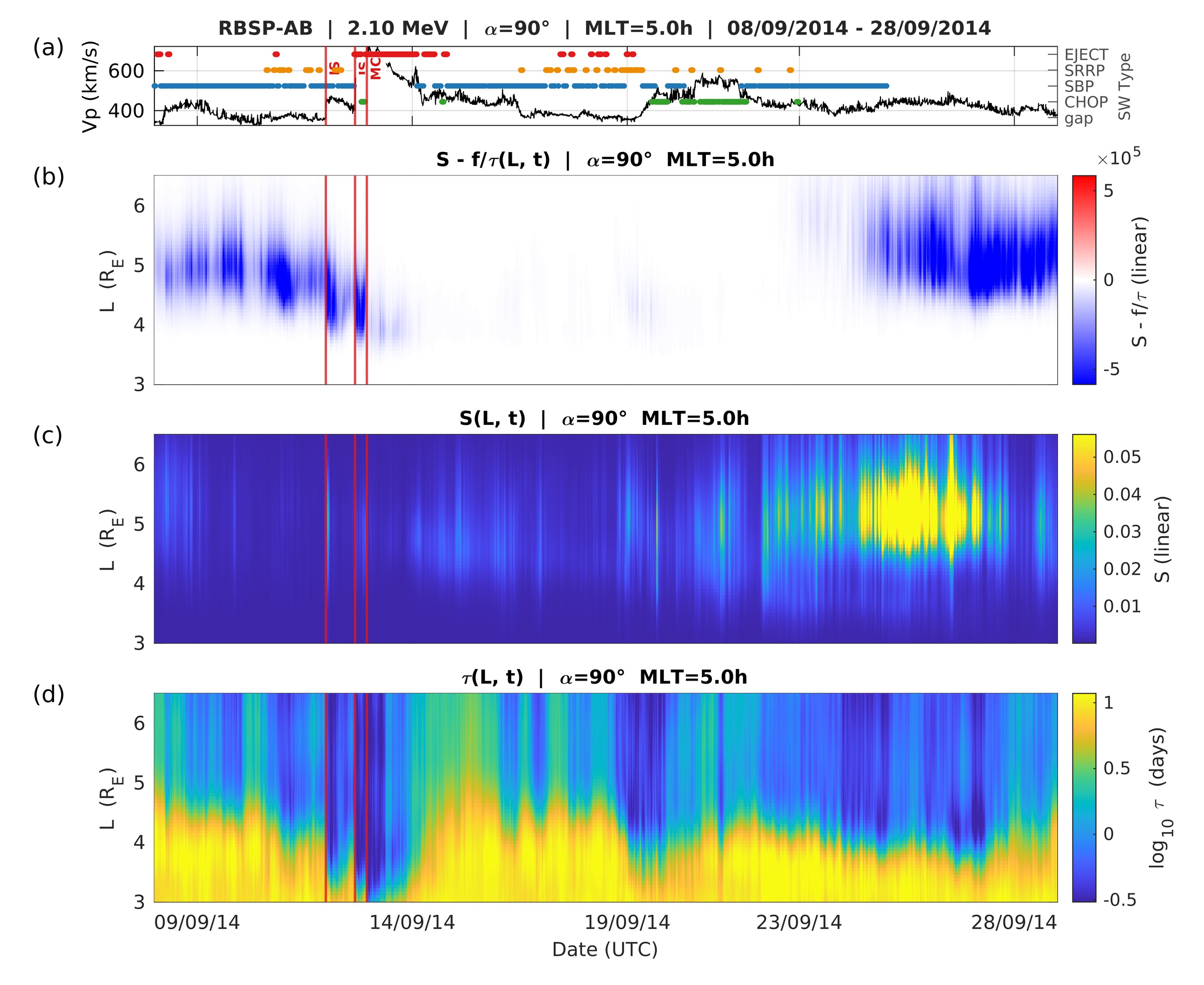}
\caption{Source and loss, same coordinates as Figure~\ref{fig:6}: (a) Vp with the \citet{li2020} categories; (b) the net local term S \ensuremath{-} \(f/\tau\) (linear scale); (c) the source S (linear scale); (d) \(\log_{10}\) \ensuremath{\tau} in days. Panels (b) and (c) are in units of \(f\) per \(\Delta t = 27\) d, with \(f = j/(pc)^{2}\), \(j\) in cm\(^{-2}\) s\(^{-1}\) sr\(^{-1}\) MeV\(^{-1}\) and \(pc\) in MeV..}
\label{fig:7}
\end{figure*}

\begin{figure*}[t]
\centering
\includegraphics[width=0.95\textwidth]{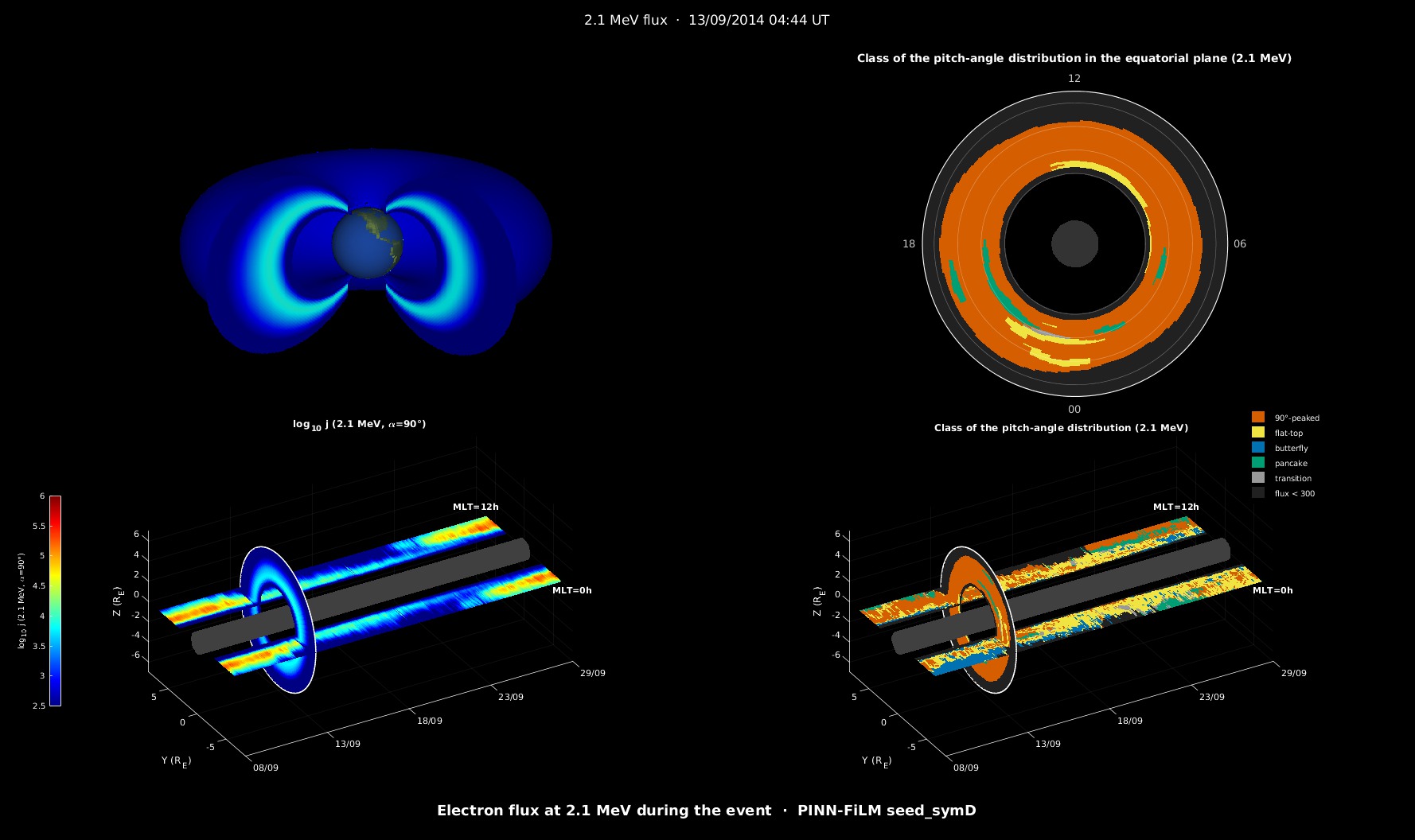}
\caption{Reconstructed flux of 2.1 MeV electrons and class of their pitch-angle distribution, 13 September 2014, 04:44 UT (frame of the animation, in the depleted interval that follows the arrival of the magnetic cloud). (Top left) \(\log_{10}\) j at \ensuremath{\alpha} = 90\ensuremath{^\circ} in the meridian planes, on the color scale of the bottom left panel; (top right) class of the reconstructed pitch-angle distribution in the self-organizing map of Figure~\ref{fig:somnodes}, in the equatorial plane, with noon at the top and dawn to the right; (bottom) \(\log_{10}\) j (left) and the class (right) as a function of position in the noon (MLT = 12 h) and midnight (MLT = 0 h) meridians and of time, 8 to 29 September 2014, with the ring at the time of the frame. No class is assigned where the maximum flux is below 300 cm\(^{-2}\) s\(^{-1}\) sr\(^{-1}\) MeV\(^{-1}\) (dark grey). An animation of this figure is available as an ancillary file of this preprint. The animation runs from 8 to 29 September 2014, one frame every 1.7 h; the shells show the depletion of the belt after the arrival of the magnetic cloud on 12 September and its recovery during the trailing part of the high-speed stream from 22 September, and the equatorial map shows the butterfly distributions on the night side before the storm and their absence during the recovery. The flux and the class are evaluated at each MLT, so that the equatorial map carries the MLT dependence inferred by the network; off the equator, the equatorial flux at \ensuremath{\alpha} = 90\ensuremath{^\circ} is assigned to the dipole field line of the same \(L\). The animation has 300 frames and lasts 15 s at 20 frames per second.}
\label{fig:8}
\end{figure*}

The ground magnetometers give a direct measure of the wave power that a radial diffusion coefficient should follow. Figure~\ref{fig:image} shows the Pc5 and Pc4 power of the horizontal field at the stations of the IMAGE network, at \(L = 3\) to 7.2, for the three weeks (Section~\ref{sec:4.7}). The Pc5 power rises at each shock, falls in the magnetic cloud, rises again at the stream interface on 19 September and remains enhanced through the trailing part of the stream, in bursts of a few hours that extend over the whole range of \(L\). In time the inferred coefficient follows it: the correlation between \(\log_{10} D_{LL}\) and \(\log_{10}\) of the Pc5 power of the stations at the same \(L\), in the same 180-min windows, increases from 0.66 at \(L = 4\) to 0.78 at \(L = 6.5\) (0.62 to 0.74 for Pc4), and from 0.77 to 0.94 after a 24-h running mean, which removes the daily passage of the network through local time. Since the inferred coefficient is its prior, this is the correlation between Kp and the Pc5 power on the ground, but the two differ in amplitude. From the pre-storm interval to the recovery the median Pc5 power increases by a factor of 2.6 at \(L = 4\), 4.1 at \(L = 4.5\), 5.8 at \(L = 5\) and about 8 at \(L = 5.5\) to 6.5, whereas the inferred coefficient increases by a factor of 2.0 to 2.6 at every \(L\); and in the depleted interval the power is 1.1 to 2.3 times its pre-storm value, while the coefficient is 0.6 times. A coefficient proportional to the wave power \citep{fei2006} would therefore rise two to four times more than the inferred one during the stream beyond \(L = 4.5\), and would not fall after the magnetic cloud. To compare magnitudes, the ground power is converted to a diffusion coefficient with the scaling of \citet{ozeke2014}, for whom the electric diffusion coefficient is proportional to the power on the ground: \(D_{LL}^{\mathrm{gr}}(L, t) = D_{LL}^{E}(\mathrm{Kp}_{0}, L)\, P(L, t)/P_{0}(L)\), with \(D_{LL}^{E}\) their expression, \(\mathrm{Kp}_{0} = 1.7\) and \(P_{0}\) the median power of the windows of the three weeks with Kp between 1 and 2.3 (Section~\ref{sec:4.7}). The dependence of the measured power on Kp supports the scaling: over the event the slope of \(\log_{10} P\) against Kp is 0.34 at \(L = 4\) and 0.46 to 0.56 at \(L = 4.5\) to 6.5, against 0.46 in the expression of \citet{ozeke2014} and 0.51 in that of \citet{brautigam2000}. During the recovery the inferred coefficient and the one derived from the ground power agree within a factor of 1.6 at every \(L\) and within 15 \% at \(L = 5\) to 6 (medians of 0.070 day\(^{-1}\) for both at \(L = 5\), and of 0.51 and 0.50 day\(^{-1}\) at \(L = 6\)). Before the storm the inferred coefficient is the larger of the two, by a factor of 1.6 at \(L = 4\) increasing to 3.7 at \(L = 6.5\), and in the depleted interval it is smaller by a factor of up to 2 at \(L \leq 5\) and larger by 1.2 to 1.8 at \(L \geq 6\). These factors depend on the anchoring of the scaling at \(\mathrm{Kp}_{0}\), and the power on the ground is not the power at the equator: the mapping between the two depends on the wave mode and on the ionosphere \citep{ozeke2014}. They show nonetheless that the Kp prior, and with it the inferred coefficient, has the level of the measured wave power during the trailing part of the stream and departs from it by factors of 2 to 4 in the quieter intervals, and that the observations of the event contain information on the radial transport that the prior does not carry and that the network does not recover from the flux.

The pitch-angle diffusion coefficient at 90\ensuremath{^\circ} (Figure~\ref{fig:6}c) varies by less than a decade, between \(6\times10^{-9}\) and \(6\times10^{-8}\) s\(^{-1}\) (5th to 95th percentiles), with medians of \(1.4\times10^{-8}\) s\(^{-1}\) at \(L < 4.2\) and \(3\times10^{-8}\) s\(^{-1}\) at \(L = 4.2\) to 5.5, three to seven times its floor of \(4.3\times10^{-9}\) s\(^{-1}\). At 90\ensuremath{^\circ}, where \(\partial f/\partial\alpha\) vanishes, it is not determined by the data (Section~\ref{sec:5.5}). At an equatorial pitch angle of 46\ensuremath{^\circ} the coefficient is 1.4 times larger in the median (\(2.9\times10^{-8}\) s\(^{-1}\)), symmetric with its value at 134\ensuremath{^\circ} to within 0.01 dex, and it rises by no more than a factor of 2 in the sheath of S2 and during the dropout. The pitch-angle term of the budget along the orbits, evaluated at nine energies from 0.35 to 4.2 MeV and at equatorial pitch angles of 45\ensuremath{^\circ} and 72\ensuremath{^\circ} (local pitch angles of 48\ensuremath{^\circ} and 90\ensuremath{^\circ}), has a median of 0.02 day\(^{-1}\) or less and a 90th percentile of 0.1 day\(^{-1}\) or less in every case, against medians of 0.5 to 1.1 day\(^{-1}\) for the time derivative: outside the edge of the loss cone the network does not use pitch-angle diffusion to explain the evolution of the flux at any energy. The energy diffusion coefficient (Figure~\ref{fig:6}d) varies over two decades, between \(3\times10^{-8}\) and \(3\times10^{-6}\) MeV\(^{2}\) s\(^{-1}\), and follows the flux: its median at \(L = 4.5\) is \(3.0\times10^{-7}\) MeV\(^{2}\) s\(^{-1}\) before the storm, \(7.9\times10^{-8}\) in the depleted interval, and \(1.1\times10^{-6}\) during the trailing part of the high-speed stream, and at \(L = 6\), \(6.0\times10^{-7}\), \(2.5\times10^{-7}\) and \(1.9\times10^{-6}\). It is the field through which the network produces the recovery (Section~\ref{sec:5.2}).

The lifetime (Figure~\ref{fig:7}d) has a median of 0.33 to 0.39 d at \(L = 4\) to 6 from 16:00 UT on 12 September to 12:00 UT on 13 September, with a minimum of 0.12 d, about 3 h. Before the storm its median is 9 d at \(L = 4\) and 1 d at \(L \geq 5\), and during the trailing part of the high-speed stream 2.9 d at \(L = 4\) and 0.7 to 0.8 d at \(L \geq 4.5\). These are the values of the prior, the lifetime model of the VERB code (Section~\ref{sec:3.6}), at the Kp of each interval: the median of \(\log_{10}\) of the ratio of the lifetime to its prior is 0.01, with 86 \% of the points within 0.3 decade and 54 \% within 0.1 decade. The short lifetime of the dropout is the chorus lifetime of the prior at the Kp of that interval, not an inferred response to magnetopause shadowing. The source is not used: \(S/(f\Delta t)\) is below \(10^{-3}\) day\(^{-1}\) at all energies from 0.35 to 4.2 MeV and all times, including the band below 0.85 MeV, where it is not penalized and where it remains below \(10^{-5}\) day\(^{-1}\).

Of the five fields, therefore, \(D_{LL}\) and \(\tau\) reproduce their priors, \(S\) vanishes, \(D_{\alpha\alpha}\) stays near its floor at 46\ensuremath{^\circ} and at 90\ensuremath{^\circ}, and \(D_{EE}\) carries the information of the flux.

\subsubsection{Energy dependence and the seed population}\label{sec:5.3.3}

\begin{figure*}[t]
\centering
\includegraphics[width=0.8\textwidth]{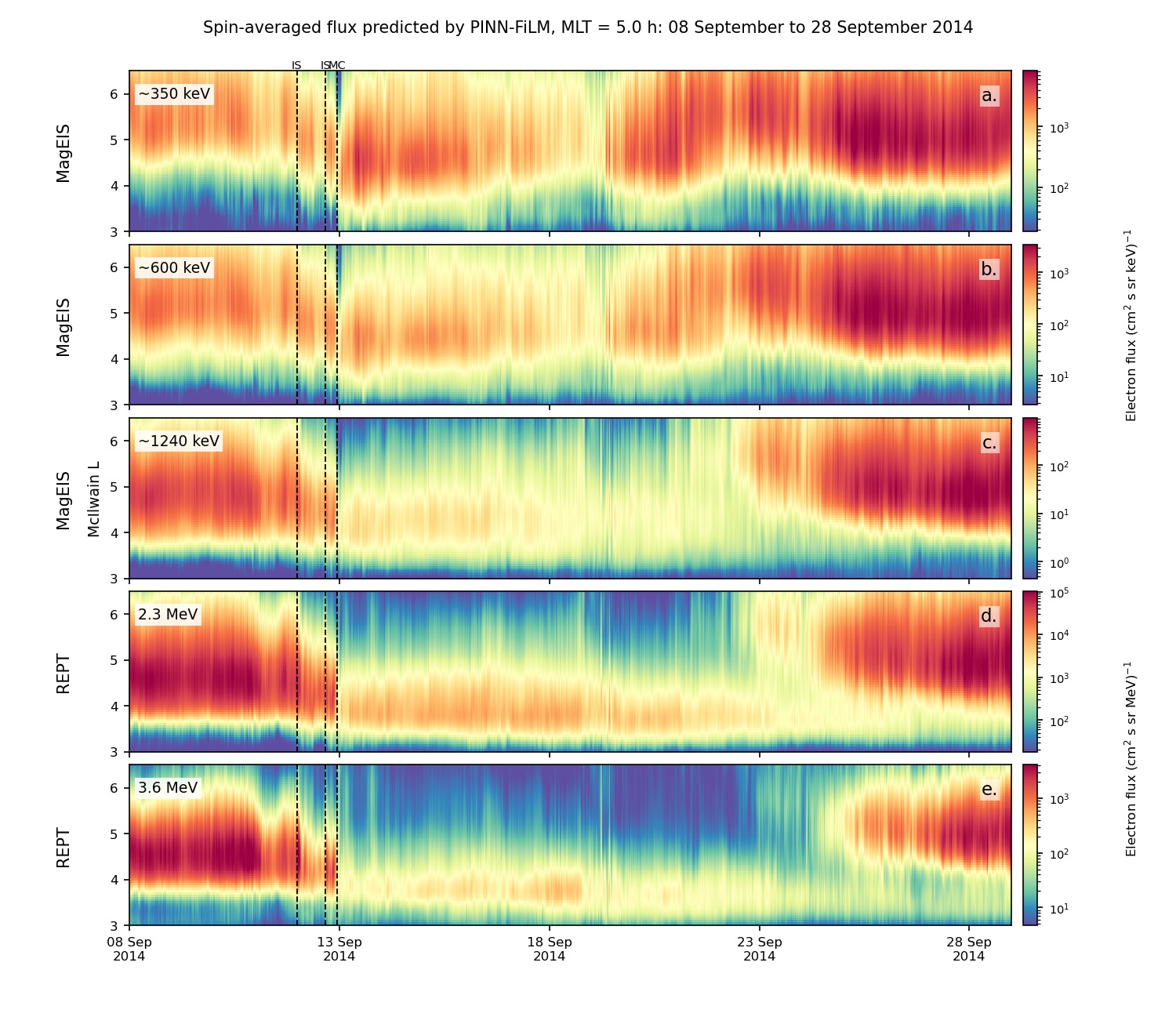}
\caption{Spin-averaged flux reconstructed at MLT = 5 h, 8 to 28 September 2014, as a function of McIlwain L and time, at (a) 350 keV, (b) 600 keV and (c) 1.24 MeV, in the energy range of MagEIS, and (d) 2.3 MeV and (e) 3.6 MeV, in that of REPT. Dashed lines mark the shocks.}
\label{fig:9}
\end{figure*}

Figure~\ref{fig:9} shows the reconstructed spin-averaged flux at MLT = 5 h from 350 keV to 3.6 MeV. The response to the storm is ordered in energy and in \(L\). Relative to the interval before the first shock, the median flux in the depleted interval of 13 to 19 September falls by 1.0 to 1.4 decades at 1.24 MeV and by 1.5 to 2.0 decades at 2.3 MeV for \(L = 4.5\) to 6, whereas at 350 keV it rises by 0.6 to 0.9 decade at \(L = 4\) to 4.5 and falls by only 0.3 to 0.4 decade at \(L = 5.5\) to 6. The recovery proceeds from low to high energy and from large to small \(L\): at \(L = 6\) the flux returns to its pre-storm level on 20 September at 350 and 600 keV, on 22 September at 1.24 MeV, on 23 September at 2.3 MeV and on 25 September at 3.6 MeV, and at \(L = 5\) on 19 September at 350 and 600 keV, on 24 September at 1.24 MeV and on 26 September at 2.3 and 3.6 MeV. During the trailing part of the high-speed stream, from 22 to 28 September, the flux at 350 and 600 keV exceeds the pre-storm level by 0.4 to 0.9 decade for \(L \geq 4.5\), while at 2.3 and 3.6 MeV it exceeds that level only at \(L \geq 5.5\) and remains 1.0 to 1.5 decades below it at \(L \leq 4.5\).

\begin{figure*}[t]
\centering
\includegraphics[width=0.78\textwidth]{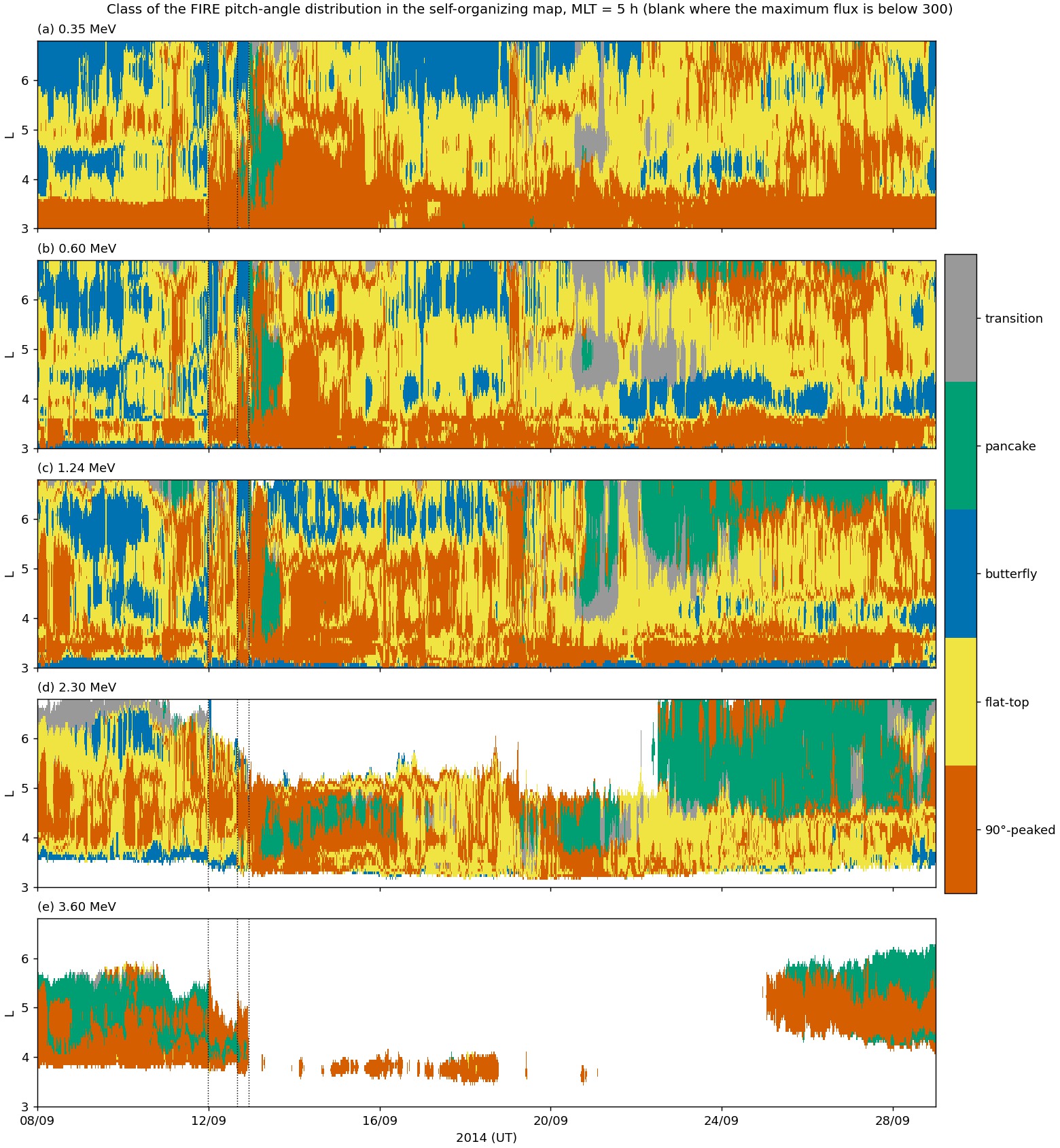}
\caption{Class of the pitch-angle distribution of the reconstruction in the self-organizing map of Figure~\ref{fig:somnodes}, as a function of \(L\) and time at MLT = 5 h, 8 to 28 September 2014, at the energies of Figure~\ref{fig:9}: (a) 0.35 MeV, (b) 0.60 MeV, (c) 1.24 MeV, (d) 2.3 MeV and (e) 3.6 MeV. No class is assigned where the maximum flux is below 300 cm\(^{-2}\) s\(^{-1}\) sr\(^{-1}\) MeV\(^{-1}\). Vertical lines mark the shocks and the cloud arrival.}
\label{fig:somenergies}
\end{figure*}

\begin{figure*}[t]
\centering
\includegraphics[width=0.78\textwidth]{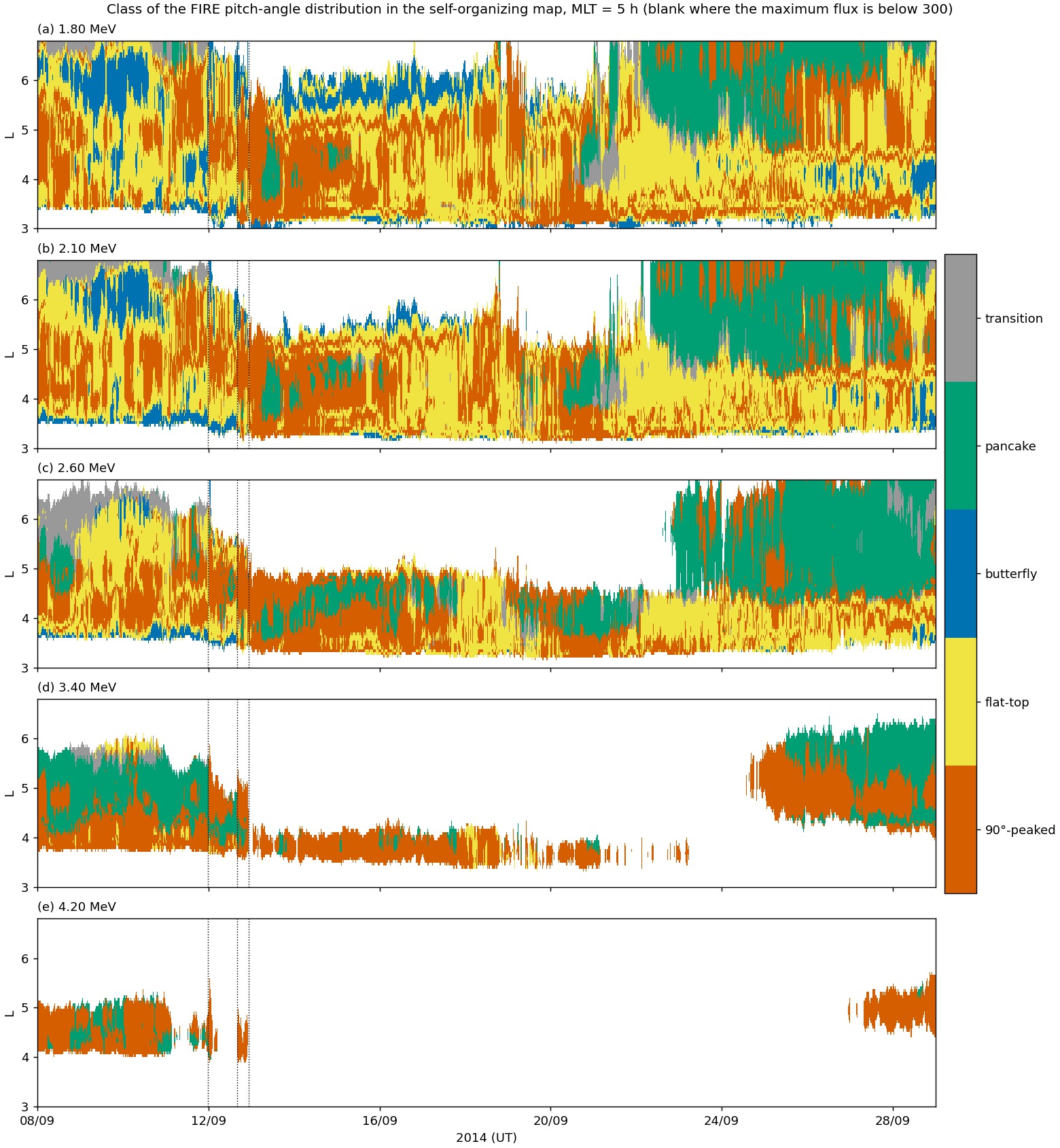}
\caption{As Figure~\ref{fig:somenergies}, at the REPT energies: (a) 1.8 MeV, (b) 2.1 MeV, (c) 2.6 MeV, (d) 3.4 MeV and (e) 4.2 MeV. Panel (b) is panel (c) of Figure~\ref{fig:padclass}.}
\label{fig:somrept}
\end{figure*}

The shape of the pitch-angle distributions is ordered in energy as well. Figures~\ref{fig:somenergies} and \ref{fig:somrept} show the class of the reconstructed distribution in the self-organizing map of Figure~\ref{fig:somnodes}, at MLT = 5 h, at the energies of Figure~\ref{fig:9} and at the five REPT energies; the map was trained at 2.1 MeV only, and the distributions at the other energies are assigned to its nodes. Of the points of the reconstruction with a maximum flux above 300 cm\(^{-2}\) s\(^{-1}\) sr\(^{-1}\) MeV\(^{-1}\), butterfly distributions occupy 17 \% at 0.35 and 0.60 MeV, 13 \% at 1.24 MeV, 11 \% at 1.8 MeV, 6 \% at 2.1 MeV, 2 \% at 2.6 MeV and none at 3.4 MeV and above, whereas the pancake class grows from 1 \% at 0.35 MeV to 32 \% at 2.6 MeV and 39 \% at 3.4 MeV, where together with the class peaked at 90\ensuremath{^\circ} it accounts for 95 \% of the points. Up to 1.24 MeV the butterflies appear at \(L > 5.5\), before the storm and in the depleted interval, and in a second band at \(L \approx 4\) to 4.5; at 1.8 and 2.1 MeV they remain only near the apogee. The observations show the same ordering, with more butterflies than the model at every energy. Along the orbits, at \(L \geq 3\), the REPT distributions are butterflies in 28, 21, 11 and 3 \% of the minutes at 1.8, 2.1, 2.6 and 3.4 MeV, against 21, 13, 4 and 0.4 \% in the model evaluated at the same positions. In the twelve MagEIS channels from 0.24 to 2.6 MeV, with the distributions interpolated from the 11 pitch-angle bins of the instrument to the angles of the map, the observed fraction is 12 to 22 \% and that of the model 3 to 11 \%, and the model gives the flat-top class more often than the observations in every channel (31 to 63 \% against 20 to 45 \%).

\begin{figure*}[t]
\centering
\includegraphics[width=0.95\textwidth]{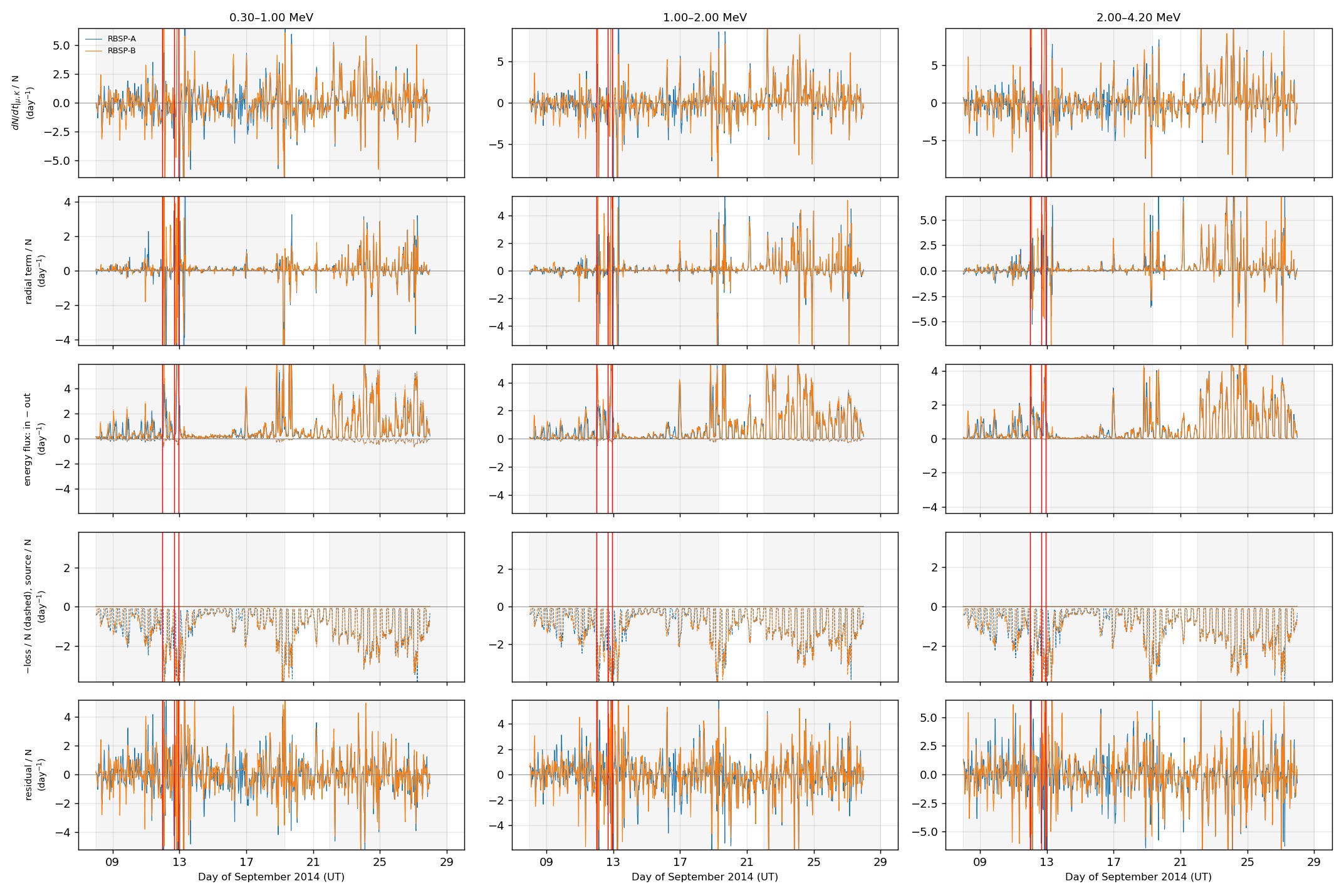}
\caption{Budget of Equation~(\ref{eq:1}) integrated over three energy bands (columns) along the orbits of probes A (blue) and B (orange), 8 to 28 September 2014, at a local pitch angle of 90\ensuremath{^\circ}, in day\(^{-1}\) and divided by the content \(N\) of each band. From top to bottom: rate of change of the content at constant \(\mu\) and \(K\); radial term; flux of particles in energy into the band minus the flux out (solid), with the inflow across the lower edge (dotted) and minus the outflow across the upper edge (dash-dotted); minus the loss (dashed) and the source; residual. Red lines mark the shocks and the arrival of the magnetic cloud, and the shading the three intervals of Section~\ref{sec:5.3.2}.}
\label{fig:band}
\end{figure*}

The budget integrated over energy bands (Section~\ref{sec:4.2}) gives the test proposed by \citet{jaynes2015} for the role of the seed population (Figure~\ref{fig:band}). It is evaluated along the orbits of both probes at a local pitch angle of 90\ensuremath{^\circ}, with the rates divided by the content of each band, for the three intervals of Section~\ref{sec:5.3.2}. During the recovery of 22 to 28 September the content of the 2 to 4.2 MeV band grows at a median rate of +0.52 day\(^{-1}\). The flux of particles in energy across the 2 MeV edge supplies +1.53 day\(^{-1}\) and the flux out of the band at 4.2 MeV is 0.001 day\(^{-1}\); the radial term supplies +0.15 day\(^{-1}\), the pitch-angle term \ensuremath{-}0.002 day\(^{-1}\) and the source nothing, and the loss removes 1.45 day\(^{-1}\) (\(\tau = 0.69\) d), with a residual of \ensuremath{-}0.04 day\(^{-1}\). In the network, therefore, the relativistic population is fed from below, by energy diffusion across 2 MeV, at ten times the rate of radial transport. The same holds in the two lower bands: the inflow across 1 MeV into the 1 to 2 MeV band is +1.58 day\(^{-1}\) and that across 0.3 MeV into the 0.3 to 1 MeV band is +1.49 day\(^{-1}\), against +0.05 and +0.03 day\(^{-1}\) from the radial term, with outflows at their upper edges of 0.06 and 0.13 day\(^{-1}\). Before the storm and in the depleted interval the inflow in energy is 0.09 to 0.27 day\(^{-1}\) in the three bands and the radial term lies between \ensuremath{-}0.02 and +0.04 day\(^{-1}\); the loss, 0.71 to 0.74 day\(^{-1}\) before the storm and 0.43 to 0.46 day\(^{-1}\) in the depleted interval, exceeds them, and the content of each band decreases.

\begin{figure*}[t]
\centering
\includegraphics[width=0.8\textwidth]{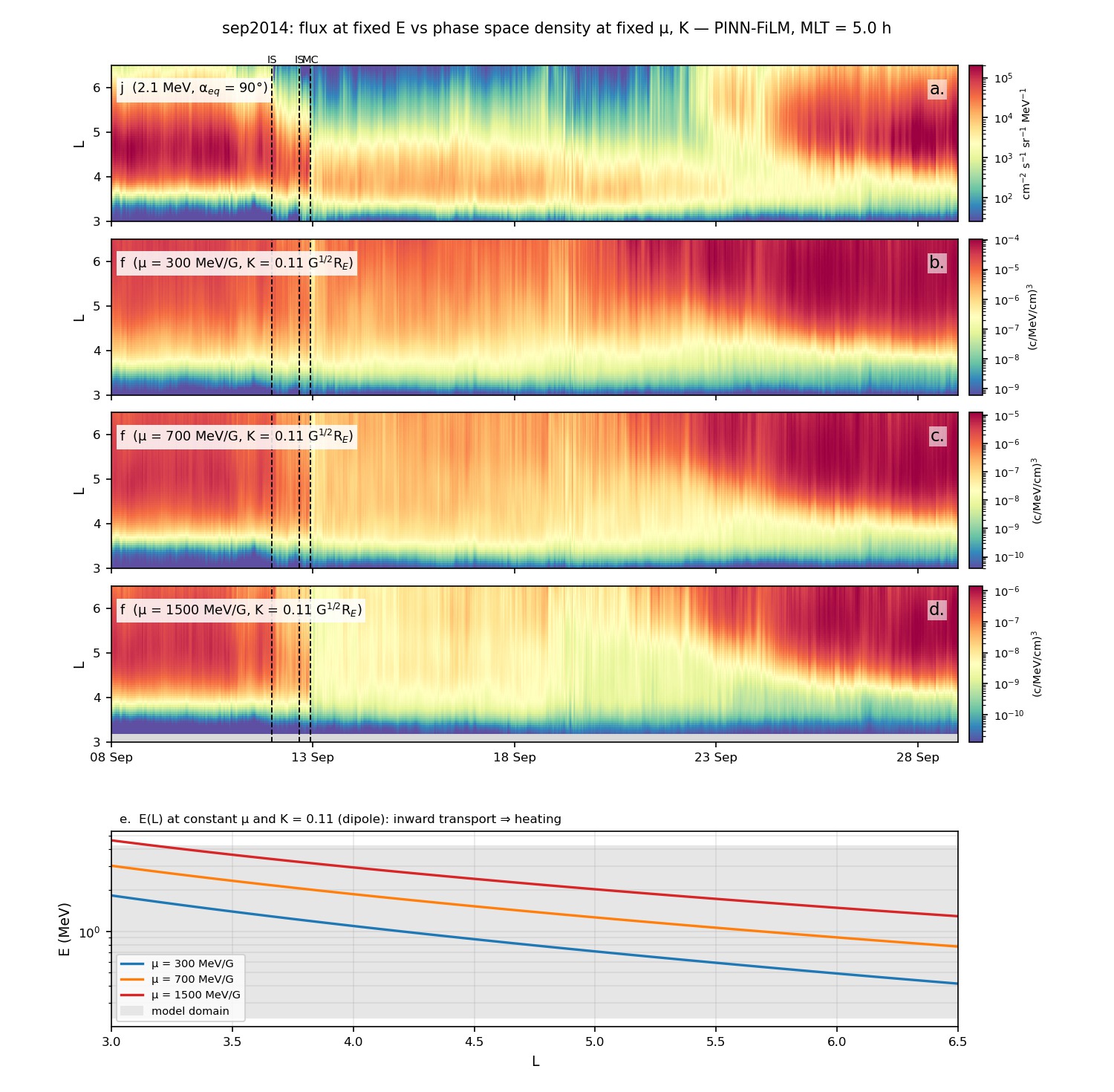}
\caption{Reconstructed flux at fixed energy and phase space density at fixed invariants, MLT = 5 h, 8 to 28 September 2014. (a) Flux at 2.1 MeV and \(\alpha = 90\ensuremath{^\circ}\); (b to d) phase space density at \(K = 0.11\) G\(^{1/2}\) \(R_{E}\) and \(\mu = 300\), 700 and 1500 MeV/G, with the invariants computed in a dipole; (e) energy at constant \(\mu\) and \(K\) as a function of \(L\), with the energy domain of the model shaded. Dashed lines mark the shocks and the arrival of the magnetic cloud.}
\label{fig:psd}
\end{figure*}

The phase space density at fixed first and second invariants (Figure~\ref{fig:psd}) gives a second view of the same recovery. At \(K = 0.11\) G\(^{1/2}\) \(R_{E}\) (equatorial pitch angles of 50\ensuremath{^\circ} to 53\ensuremath{^\circ}) and \(\mu = 300\), 700 and 1500 MeV/G, which correspond to 0.5 to 1.1 MeV, 0.9 to 1.9 MeV and 1.5 to 2.9 MeV between \(L = 6\) and \(L = 4\), the density in the depleted interval is 0.5 to 0.6, 1.0 to 1.4 and 1.5 to 1.9 decades below its pre-storm value at \(L = 5\) to 6, and during the trailing part of the high-speed stream it exceeds that value by 0.4 to 0.6 decade at \(L \geq 5.5\) at the three values of \(\mu\). The radial profile of the recovery increases monotonically outward: relative to \(L = 6\), the median density is lower by 0.0 at \(L = 5.5\), by 0.1 to 0.4 decade at \(L = 5\), by 0.8 to 1.6 decades at \(L = 4.5\) and by 2.4 to 2.9 decades at \(L = 4\). Before the storm the profiles at 700 and 1500 MeV/G had a maximum at \(L = 5\), 0.15 to 0.20 decade above \(L = 6\); in the medians of the recovery the profiles are flat between \(L = 5.5\) and 6. A profile that rises toward the outer boundary is the signature usually associated with inward radial transport from a source beyond the domain, and a growing internal peak that of local acceleration \citep{reeves2013}.

\begin{figure*}[t]
\centering
\includegraphics[width=0.6\textwidth]{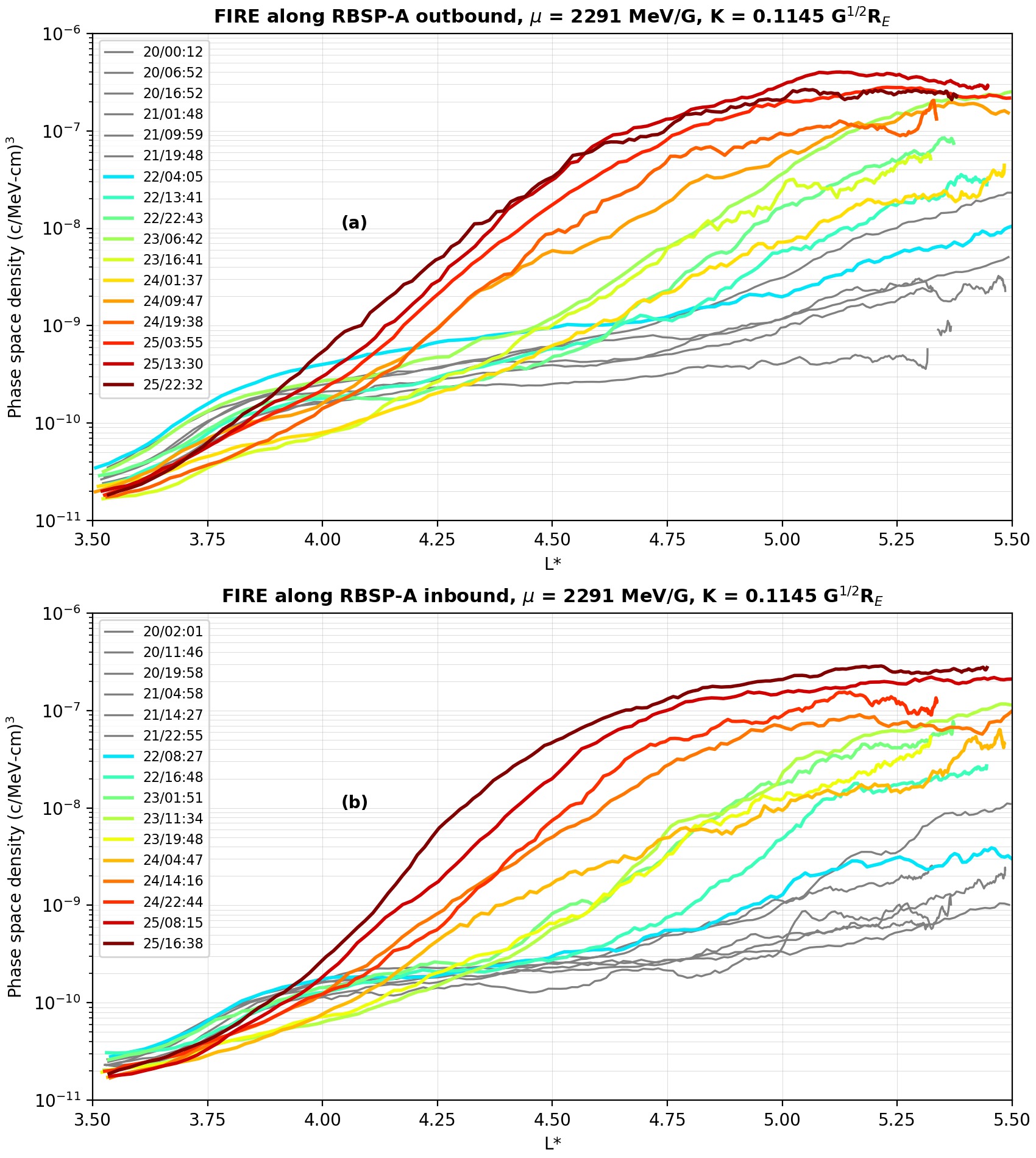}
\caption{Radial profiles of the reconstructed phase space density at \(\mu = 2291\) MeV/G and \(K = 0.1145\) G\(^{1/2}\) \(R_{E}\) along the (a) outbound and (b) inbound passes of probe A, 20 to 25 September 2014, as a function of \(L^{*}\), in the format of Figure 11 of \citet{dasilva2019}. The network is evaluated at the McIlwain \(L\) and MLT of the probe, with the pitch angle of \(K\) computed in a dipole and the energy of \(\mu\) with the equatorial field of the field model. Labels give the day and the central time of each pass; passes before 22 September are in grey.}
\label{fig:psdpass}
\end{figure*}

The profiles of the individual passes can be compared with the observations. \citet{dasilva2019} computed the phase space density of this recovery from the measurements of probe A at \(\mu = 2291\) MeV/G and \(K = 0.1145\) G\(^{1/2}\) \(R_{E}\) as a function of \(L^{*}\) (their Figure 11), and Figure~\ref{fig:psdpass} shows the reconstruction at the same invariants along the same orbits, from 20 to 25 September, as a function of the \(L^{*}\) of the Level 3 products. The network is evaluated at the McIlwain \(L\) and MLT of the probe; the equatorial pitch angle of \(K\) is that of a dipole (49\ensuremath{^\circ} to 53\ensuremath{^\circ}) and the energy of \(\mu\) is computed with the equatorial field of the field model. During these six days \(L\) exceeds \(L^{*}\) by a median of 0.53 (0.18 to 0.76 between the 5th and 95th percentiles) at the points used, so that the two coordinates are not interchangeable. The reconstruction reproduces the observed sequence in level, in timing and in shape. Until 22 September the profiles are low and nearly flat, with \(1\times10^{-10}\) to \(5\times10^{-10}\) (c/MeV/cm)\(^{3}\) at \(L^{*} = 4\) against about \(2.5\times10^{-10}\) in the observations. The increase begins on the outbound pass centred at 13:41 UT on 22 September, as observed, and proceeds from large to small \(L^{*}\): at \(L^{*} = 5\) the density is \(6\times10^{-9}\) on that pass, \(2\times10^{-8}\) to \(4\times10^{-8}\) on 23 September, \(6\times10^{-8}\) to \(9\times10^{-8}\) on 24 September and \(1.5\times10^{-7}\) to \(3\times10^{-7}\) on 25 September, and at \(L^{*} = 4.5\) it reaches \(2\times10^{-8}\) to \(5\times10^{-8}\) on 25 September, against \(10^{-8}\) to \(3\times10^{-8}\) observed, while inside \(L^{*} = 4\) it does not change. From the end of 24 September the profiles have a maximum inside the apogee, at \(L^{*} = 5.1\) to 5.3, beyond which the density decreases by a factor of 1.2 to 1.6 (for example from \(4.0\times10^{-7}\) at \(L^{*} = 5.1\) to \(2.9\times10^{-7}\) at \(L^{*} = 5.45\) on the outbound pass centred at 13:30 UT on 25 September). With \(L\) exceeding \(L^{*}\) by about 0.5, this maximum lies at \(L \approx 5.6\) to 5.8, which is consistent with the medians of the recovery given above, flat between \(L = 5.5\) and 6. In the observations the inbound profiles develop a maximum at \(L^{*} \approx 4.7\) to 5.2 from 24 September, which \citet{dasilva2019} attribute to local acceleration acting together with inward radial diffusion. The differences are of amplitude: the maximum of the reconstruction, \(2\times10^{-7}\) to \(4\times10^{-7}\), is two to four times the observed one of about \(10^{-7}\), and its profiles before 22 September are higher than the observed ones near the apogee. The reconstruction therefore contains the internal maximum of the phase space density during the recovery, at the place and time at which it is observed.

These results must be read with the identifiability analysis of Section~\ref{sec:5.5}. The budget attributes the recovery to energy diffusion, and the reconstructed phase space density has an internal maximum at \(L^{*} \approx 5.1\) to 5.3 from the end of 24 September. The budget reflects the fields that the network was free to use. The chain of energy diffusion starts at the lower edge of the domain: the inflow into the lowest band enters across 0.3 MeV, from a population that the model does not represent, and it plays the part that the source \(S\) does not play. Of the three fields that could feed a band, the radial diffusion coefficient is held at its prior, the source is suppressed above 0.85 MeV and unused below it, and \(D_{EE}\) is the only one free to respond to the data. That the network attributes the recovery to energy diffusion indicates that, with the radial diffusion coefficient and the lifetime at their priors, radial transport cannot balance the loss at these \(L\). However, this attribution, by itself, does not show that local acceleration produced the recovery. The inferred \(D_{EE}\) varies in time as the whistler-mode chorus does: the amplitude of the lower-band chorus (0.1 to 0.5 of the equatorial electron gyrofrequency) measured by EMFISIS \citep{kletzing2013} on the 152 passes of the two probes through \(L = 4\) to 6, outside the plasmasphere where the electron density is available, correlates with \(D_{EE}/E^{2}\) at \(L = 5\) and 2.1 MeV (\(r = 0.64\) between the logarithms; 0.44 for the upper band, 0.5 to 0.8 of the gyrofrequency), and its median rises from 1.4 pT before the storm to 13 pT during the recovery. This correlation is that of the two quantities with auroral activity, which is among the drivers of the network: the chorus amplitude correlates with the AE index (AU \(-\) AL) of the previous hour with \(r = 0.77\), and with AE accounted for the partial correlation between the chorus amplitude and \(D_{EE}\) is 0.14, not distinguishable from zero. The internal maximum of the phase space density is evidence of the flux, not of the inferred fields, and it is the part of this analysis that does not depend on the priors. A radial diffusion coefficient constrained by the measured or simulated wave power (Section~\ref{sec:6}) is the condition for the test to be decisive.

\subsection{Geosynchronous orbit}\label{sec:5.4}

\begin{figure*}[t]
\centering
\includegraphics[width=0.85\textwidth]{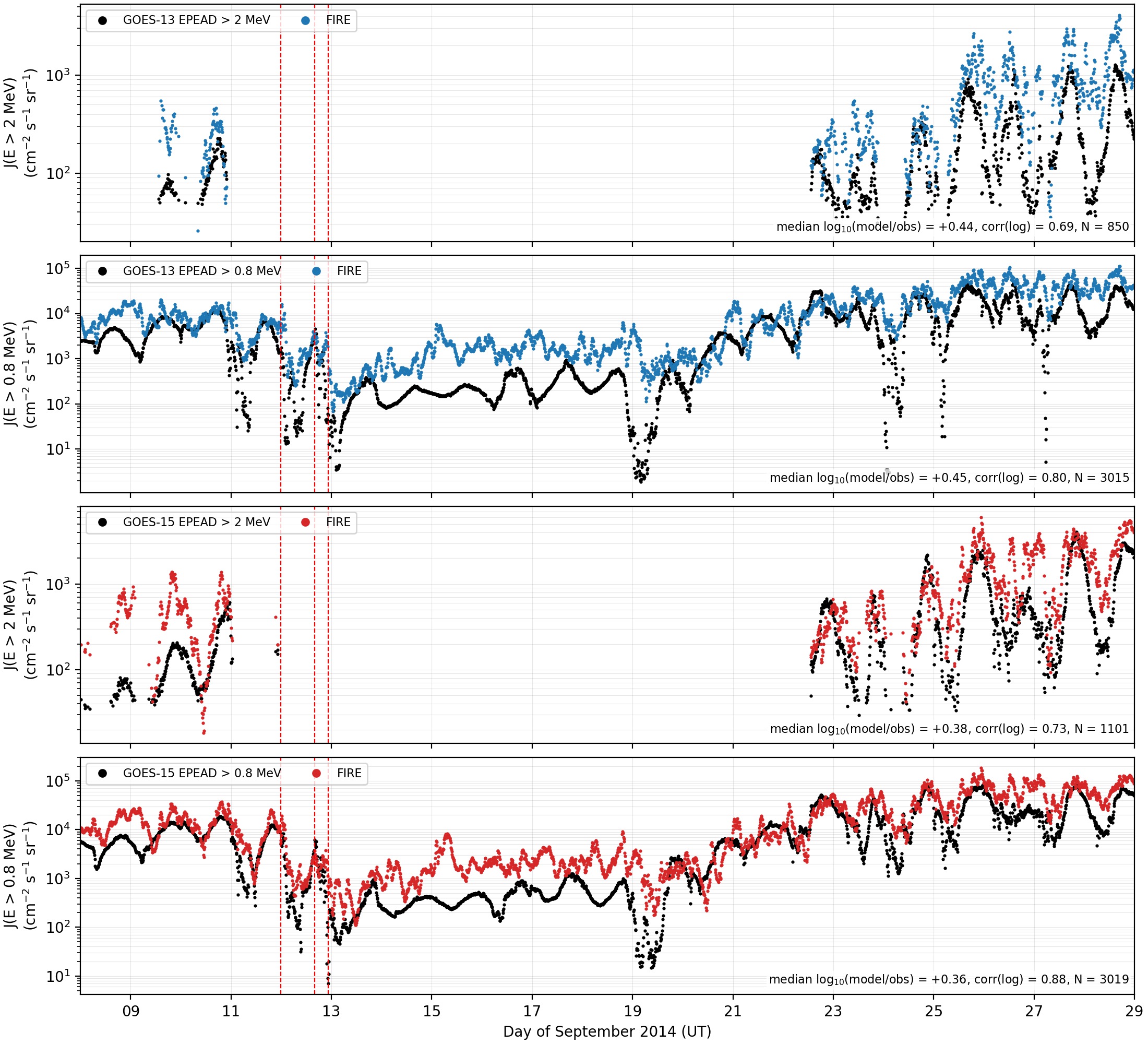}
\caption{GOES-13 (top two panels) and GOES-15 (bottom two panels) EPEAD integral fluxes above 2 MeV and above 0.8 MeV (detector E, black) and the model evaluated at the coordinates of each measurement as described in Section~\ref{sec:4.4} (color), 8 to 28 September 2014, one sample every 10 min, without cross-calibration. Only samples with valid data outside solar energetic particle intervals are shown; the gap in the \textgreater{} 2 MeV channel, from the night of 10 to 11 September to about 13:00 UT on 22 September, is the interval in which its samples are flagged, first for contamination by solar energetic protons (until 13 September) and then because the flux is at the background of the channel. Red dashed lines mark the interplanetary shocks and the arrival of the magnetic cloud. Each panel gives the median \(\log_{10}\)(model/observation), the correlation of \(\log_{10} j\) and the number of samples.}
\label{fig:10}
\end{figure*}

At \(L \approx 6.4\) to 7.3, outside the coverage of the probes and without cross-calibration, the reconstruction follows the GOES-13 and GOES-15 fluxes over the three years with correlations in \(\log_{10} j\) of 0.73 to 0.89 on the dayside (06 to 18 MLT) and 0.54 to 0.82 on the nightside, in all channels, from 275 keV to above 2 MeV. On the dayside the model lies at 0.59 to 0.78 of the MAGED fluxes at 275 and 475 keV and at 1.05 to 1.59 of the EPEAD integral fluxes above 0.8 and 2 MeV, with prediction efficiencies of 0.29 to 0.79; on the nightside the ratios are 0.59 to 0.93 and 1.36 to 2.29, with prediction efficiencies of 0.19 to 0.61. The ratios of the two satellites agree within 25 \% in each channel. They contain the intercalibration of the GOES instruments against REPT and MagEIS, which is not known independently, so that the test of the model is the correlation and the dependence on local time, not the absolute level. On the nightside the \(L\) of the satellites exceeds 7, the ceiling of the model domain, in a large fraction of the samples, and the network is evaluated there beyond its training range, so that the night excess measures the error of the outer boundary and of that extrapolation together. Figure~\ref{fig:10} shows the EPEAD channels during September 2014. The model is evaluated as in the three-year statistics, at the samples for which the data are valid. The timing of the geosynchronous variations is right, with correlations of 0.69 to 0.88 in \(\log_{10} j\) for the two channels of the two satellites, and the recovery of 22 September appears at geosynchronous orbit with the observed delay. In this event the model lies above GOES-13 by 0.44 dex above 2 MeV and 0.45 dex above 0.8 MeV, and above GOES-15 by 0.38 and 0.36 dex, the two satellites agreeing within 0.1 dex. These offsets are about twice those of the three years because the ratio of the model to the observation increases as the observed flux decreases: over the three years it is 1.1 for the highest fluxes above 2 MeV and 2 to 3 for the lowest, and the event spends a large part of its duration at low flux. The channel above 2 MeV has almost no valid samples from the night of 10 to 11 September until about 13:00 UT on 22 September, when the recovery begins. Until 13 September the cause is a solar energetic proton event, during which the flux of 8.7 to 14.5 MeV protons at the two satellites rises by a factor of 20 to 60 and the electron samples are flagged for contamination; from 14 September the proton flux is back within a factor of four of its earlier level, and the samples remain flagged because the electron flux, 0.1 to 3 cm\(^{-2}\) s\(^{-1}\) sr\(^{-1}\) in the 5-min product against 20 to 140 before the storm, is at the background of the channel. This channel therefore does not sample the depleted interval. Above 0.8 MeV, from 13 to 19 September, the model lies a median of 0.72 dex above GOES-13 and 0.57 dex above GOES-15, and more than a decade above them in the deepest minima. The model does not empty geosynchronous orbit as deeply as observed, and the daytime magnetopause-shadowing dropouts of 19 and 24 September occur while the outer-boundary term of Equation~(\ref{eq:4}) is inactive (Section~\ref{sec:6.4}). The outer boundary is too full, and this is the first of the limits that the geosynchronous data expose (Section~\ref{sec:6.4}). A model trained with the GOES fluxes as an additional target changed the flux at \(L > 5.5\) by only 0.1 to 0.2 dex and required per-channel calibration factors derived from the reconstruction itself; we therefore keep GOES as a test and not as a constraint.

\subsection{Identifiability: what the data determine}\label{sec:5.5}

In the reference model, \(D_{LL}\) and \(\tau\) remain at their priors: in the cubes of the September 2014 event the median of \(\log_{10}\) of the ratio of each field to its prior is 0.01, and 86 \% of the points lie within 0.3 decade of the prior (45 \% and 54 \% within 0.1 decade), for prior widths of 0.5 and 1 decade (Section~\ref{sec:5.3.2}). The observations have not moved them. The pitch-angle diffusion coefficient gives a second, direct example. Before the symmetry term of Section~\ref{sec:3.5} was introduced, \(D_{\alpha\alpha}(65\ensuremath{^\circ})\) lay 0.25 dex above \(D_{\alpha\alpha}(115\ensuremath{^\circ})\) in all events, although bounce averaging makes the two equal; the term reduced the median difference between the two halves from 0.105 to 0.013 dex (Section~\ref{sec:3.7}). In the September 2014 event the prediction efficiency of the five REPT channels is 0.005 to 0.023 higher and the RMSE 0.007 to 0.012 dex lower in the reference model than in a model trained to the end of stage 4 without the term; that model, unlike the reference, retains the penalty on the asymmetry of the flux, so that the comparison does not isolate the effect of the symmetry term on \(D_{\alpha\alpha}\). The MagEIS channels from 0.24 to 1.73 MeV change by at most 0.011 in prediction efficiency. Between about 40\ensuremath{^\circ} and 140\ensuremath{^\circ}, where the distribution is nearly flat, the data therefore do not determine \(D_{\alpha\alpha}\) to better than that difference. The flux data of the two probes determine the flux, its gradients and the sum of the local terms along the orbits, but not the radial diffusion coefficient and the lifetime independently of their priors. The partition between pitch-angle and energy diffusion in the range of pitch angles where the distribution is flat is not expected to be determined either, for the reason given in Section~\ref{sec:6.1}, but this has not been tested with a model trained with different priors on \(D_{\alpha\alpha}\) and \(D_{EE}\). What the data determine is the sum of the local terms at each point of the orbit; with \(S\) unused and \(\tau\) at its prior, that sum is adjusted through the energy diffusion term (Section~\ref{sec:5.2}). The regime of the loss cone is set by the Kennel--Petschek boundary of Section~\ref{sec:3.5} through the network's own \(D_{\alpha\alpha}\) at the edge of the cone, and it is not tested here against an independent measurement.

This result is the central caveat of the paper, and it is the reason the priors are reported with the coefficients. The maps of \(D_{LL}\) in Figure~\ref{fig:6} are the \citet{brautigam2000} coefficient at the Kp of the moment, from which the inferred coefficient departs by less than a factor of two in 86 \% of the points, and by more where the drivers, sampled at 1 min and smoothed over 60 min, resolve changes that the 3-h Kp does not, as at the shocks of Section~\ref{sec:5.6}; a reader who wants a radial diffusion coefficient measured from the Van Allen Probes fluxes alone will not find it here, and Section~\ref{sec:6.1} states what would be required to obtain one.

\subsection{The radial diffusion coefficient against global MHD simulations of the shocks and of the trailing part of the high-speed stream}\label{sec:5.6}

Both shocks reach the simulated magnetosphere a few minutes late. Shock S1 reaches the bow shock nose at 23:48 UT in OMNI, and SYM-H rises by 29 nT from 23:46 UT; in the run it reaches the upstream boundary at 23:45 UT and the simulated field rises at 23:52 to 23:53 UT at GOES-13 and GOES-15, about 6 min late. Shock S2 reaches the nose at 15:58 UT, and GOES-13 and GOES-15 record the sudden commencement at 15:54 and 15:55 UT; in the run the field jumps at 16:04 UT at GOES-13 and 16:05 UT at GOES-15, about 10 min late, with the solar wind speed rising from 410 to 620 km s\(^{-1}\) and the dynamic pressure from 1 to 8 nPa. The offsets come from the timing of the propagated input; they are not corrected, and the lags given below are measured against the simulated wave field. S1 raises the dynamic pressure from about 2 to 6 to 8 nPa and moves the subsolar magnetopause of the run, taken as the last closed field line, from a median of 10.0 to 8.3 \(R_{E}\); S2 moves it to 7.0 \(R_{E}\), and in the cloud it relaxes to 8.1 \(R_{E}\). These values lie 0.2 to 0.5 \(R_{E}\) inside the \citet{shue1998} standoff distance computed from OMNI, and the simulated magnetopause is less flared, with a fitted flaring exponent of 0.27 to 0.47 against 0.5 to 0.6, so that the geosynchronous satellites remain inside the magnetosphere throughout. At geosynchronous orbit the run underestimates the field by about 6 nT before S1, by 3 to 14 nT between the shocks and by 11 to 19 nT in the sheath of S2. Along the orbits of the Van Allen Probes it reproduces less than half of the storm-time depression of 60 to 120 nT observed at \(r = 3\) to 6 \(R_{E}\) after S2, and the SYM-H index computed from the simulated currents at the ground stations reproduces the two sudden commencements (+20 and +30 nT, against +29 and +44 nT observed) but not the main phase (a minimum of \ensuremath{-}12 nT, against \ensuremath{-}97 nT), as expected from a single-fluid model without a ring current (Section S2 of the Supplementary Material). Figure~\ref{fig:11} shows the simulated magnetosphere before and after each shock, together with the field at the virtual probes. Figure~\ref{fig:animshocks} is a frame of an animation of the run.

S1 raises the MLT-averaged Pc5 power at \(L = 4\) to 6 by a factor of 6 to 10 for the whole interval between the shocks, from 0.016 to 0.022 to 0.11 to 0.14 nT\(^{2}\) in \(\delta B_{\parallel}\) and from 0.009 to 0.022 to 0.09 to 0.13 (mV m\(^{-1}\))\(^{2}\) in \(\delta E_{\phi}\), with a transient of 50 to 170 times the quiet level at the shock itself. S2 raises it by a further factor of about 4, to 0.52 to 0.63 nT\(^{2}\) and 0.36 to 0.39 (mV m\(^{-1}\))\(^{2}\), with a hundredfold transient at the shock (medians over 20:00 to 23:30 UT on 11 September and 00:30 to 15:30 UT and 16:20 to 22:00 UT on 12 September). The Pc4 band responds more strongly than Pc5, by a factor of 30 to 80 in \(\delta E_{\phi}\) in the sheath of S2 relative to the interval before S1, because the compressional oscillations and the fast-mode waves trapped between the magnetopause and the inner boundary have periods of 1 to 3 min in the compressed magnetosphere (Figure~\ref{fig:13}). The wave power is concentrated in the dayside and flank magnetosheath and along the magnetopause, where Kelvin--Helmholtz-like vortices form on the flanks after the shock; inside geosynchronous orbit it is smoother and decreases with decreasing \(L\) (Figure~\ref{fig:12}). In the cloud the power decays, to 0.27 to 0.33 nT\(^{2}\) in \(\delta B_{\parallel}\) and 0.24 to 0.30 (mV m\(^{-1}\))\(^{2}\) in \(\delta E_{\phi}\) between 23:00 and 02:45 UT, still about twice the level between the shocks.

\begin{figure*}[t]
\centering
\includegraphics[width=0.8\textwidth]{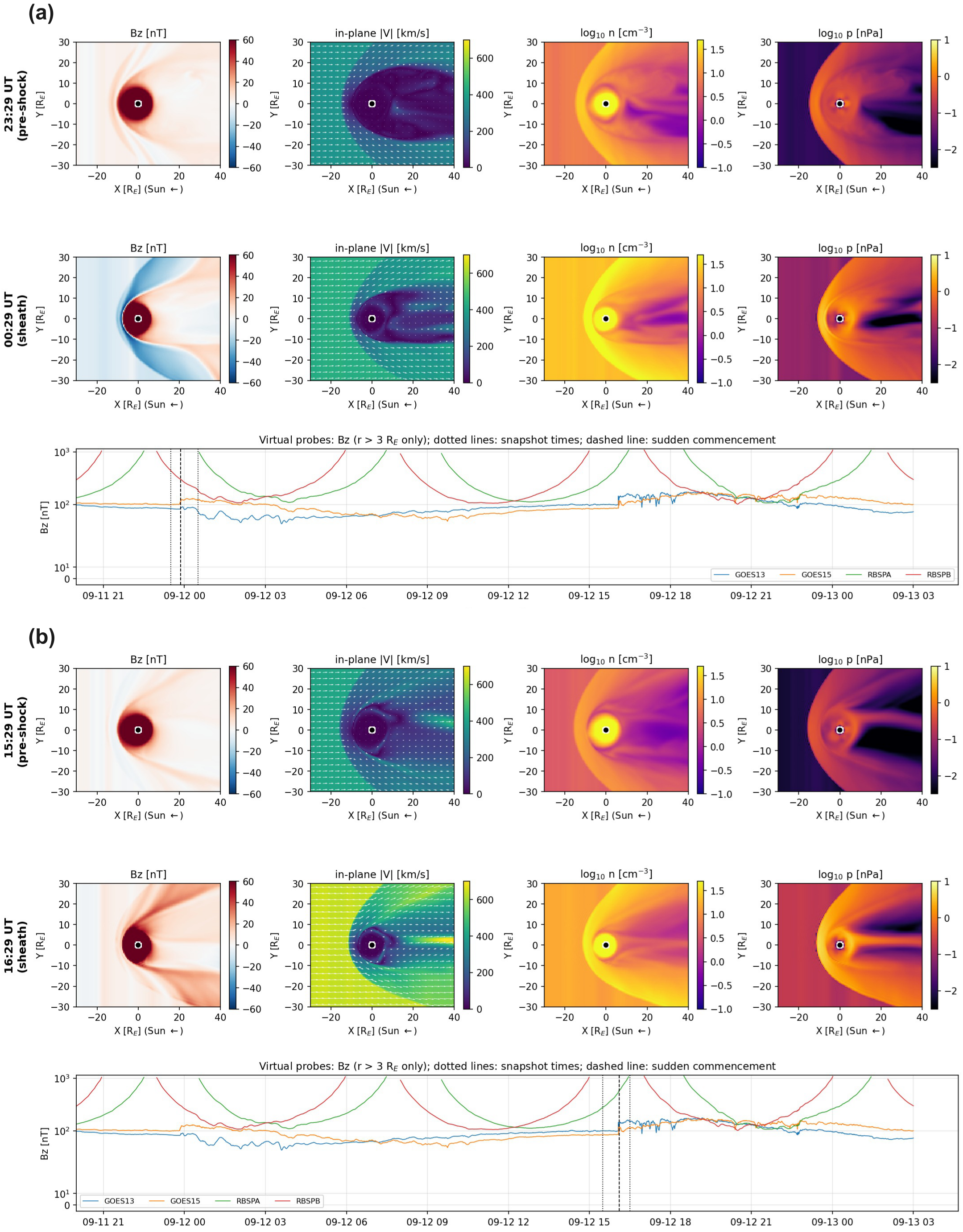}
\caption{Global MHD simulation of 11 and 12 September 2014 before and after each interplanetary shock. (a) Shock S1: equatorial-plane \(B_z\), in-plane flow speed with flow vectors, \(\log_{10} n\) and \(\log_{10} p\) at 23:29 UT on 11 September (before the shock) and 00:29 UT on 12 September (sheath). (b) Shock S2: the same at 15:29 UT (before the shock) and 16:29 UT (sheath). The region \(r < 2\,R_E\) is masked. Bottom of each panel: \(B_z\) at the virtual GOES-13, GOES-15, RBSP-A and RBSP-B probes (\(r > 3\,R_E\) only), from 20:00 UT on 11 September to 03:00 UT on 13 September, with the snapshot times (dotted) and the simulated sudden commencement (dashed).}
\label{fig:11}
\end{figure*}

\begin{figure*}[t]
\centering
\includegraphics[width=0.9\textwidth]{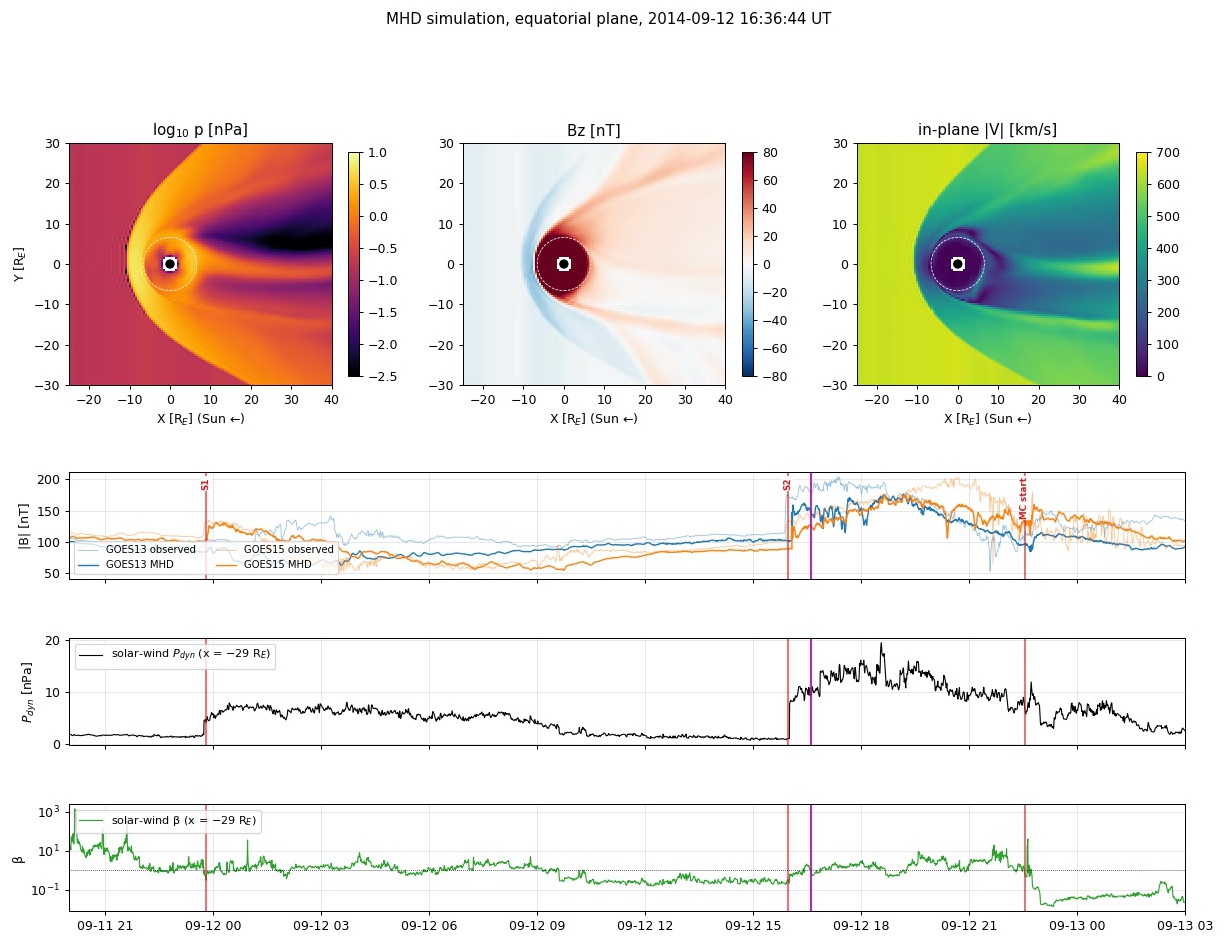}
\caption{Global MHD simulation of the interplanetary shocks of 11 and 12 September 2014 at 16:37 UT on 12 September, in the sheath of shock S2 (frame of the animation). (Top) \(\log_{10}\) of the thermal pressure, \(B_z\) and in-plane flow speed in the equatorial plane, with the Sun to the left; the dashed circle is geosynchronous orbit and the region \(r < 2\,R_E\) is masked. (Bottom) Field magnitude at GOES-13 and GOES-15, observed (thin lines) and simulated (thick lines), and solar wind dynamic pressure and plasma \(\beta\) at the upstream boundary (\(x = -29\) \(R_E\)); red lines mark shocks S1 and S2 and the start of the magnetic cloud, and the purple line the time of the frame. An animation of this figure is available as an ancillary file of this preprint. The animation runs from 20:00 UT on 11 September to 02:58 UT on 13 September 2014, with one frame every 180 s and one every 20 s in the 30 min that contain each shock; it shows the compression of the magnetosphere and the inward displacement of the bow shock and of the magnetopause at each shock, the oscillations that follow in the sheath of S2 and the relaxation in the magnetic cloud. The animation has 780 frames and lasts 39 s at 20 frames per second.}
\label{fig:animshocks}
\end{figure*}

\begin{figure*}[t]
\centering
\includegraphics[width=0.85\textwidth]{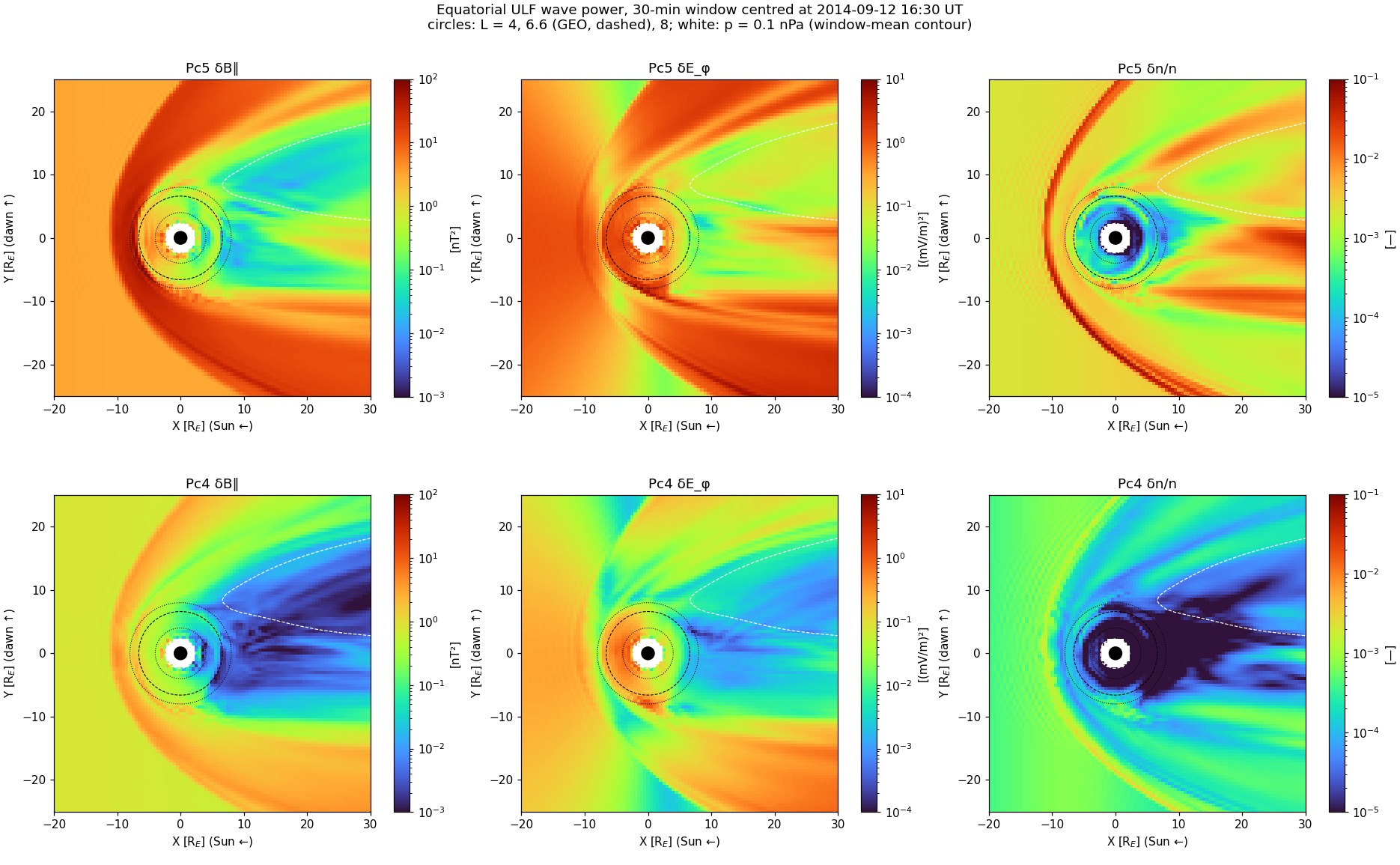}
\caption{Simulated ULF wave power in the equatorial plane in the sheath of shock S2: Pc5 (top row) and Pc4 (bottom row) power in \(\delta B_\parallel\), \(\delta E_\phi\) and \(\delta n/n\) for the 30-min window centred at 16:30 UT on 12 September 2014; circles mark L = 4, 6.6 (dashed) and 8 and the white contour the 0.1 nPa thermal pressure.}
\label{fig:12}
\end{figure*}

\begin{figure*}[t]
\centering
\includegraphics[width=0.85\textwidth]{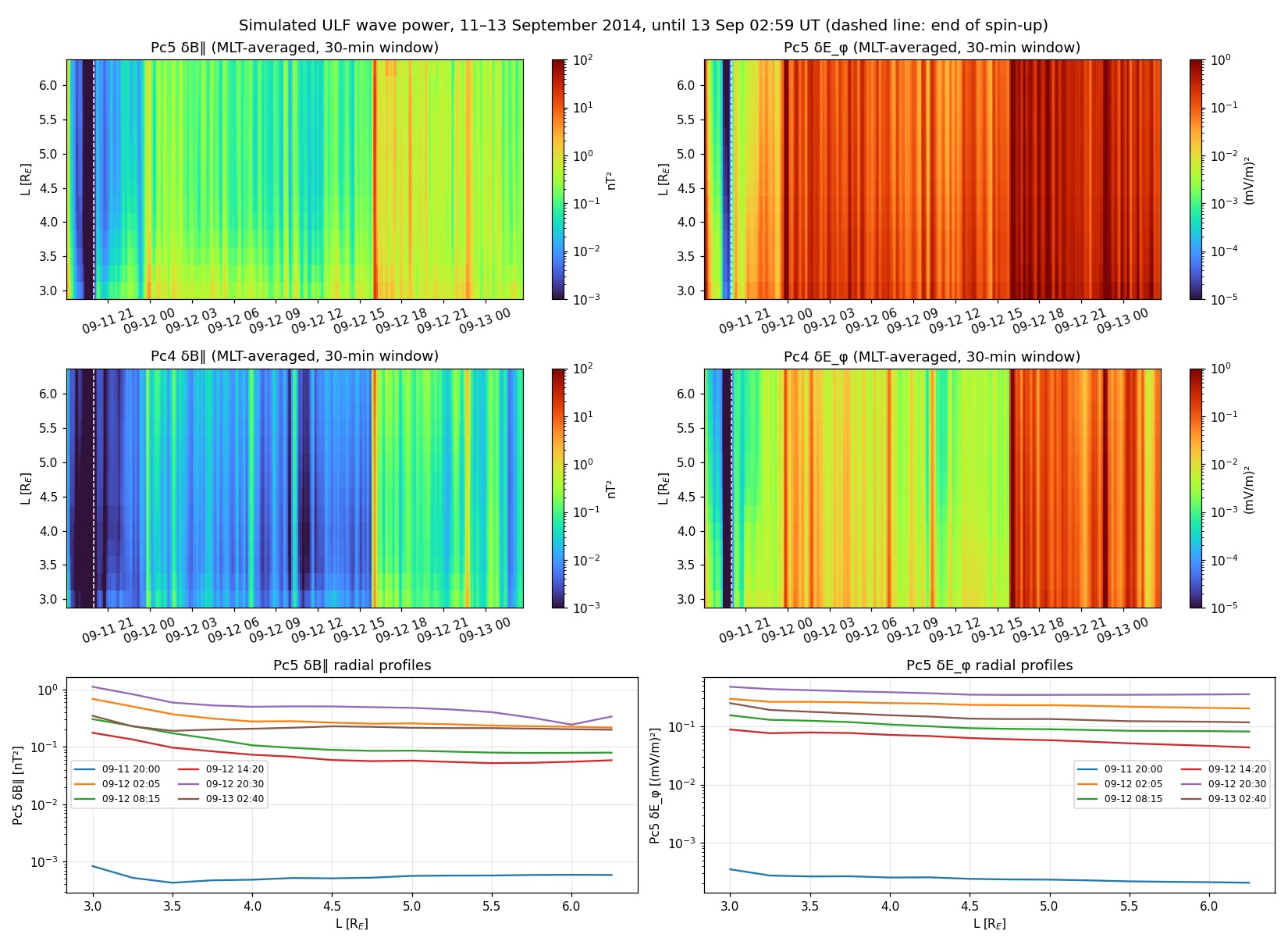}
\caption{MLT-averaged simulated Pc5 and Pc4 power of \(\delta B_\parallel\) and \(\delta E_\phi\) as a function of L (3 to 6.3) and time, in 30-min windows stepped by 5 min, from 17:50 UT on 11 September to 03:00 UT on 13 September 2014, with radial profiles at six times from 20:00 UT on 11 September to 02:40 UT on 13 September; the dashed line marks the end of the spin-up.}
\label{fig:13}
\end{figure*}

\begin{figure*}[t]
\centering
\includegraphics[width=0.55\textwidth]{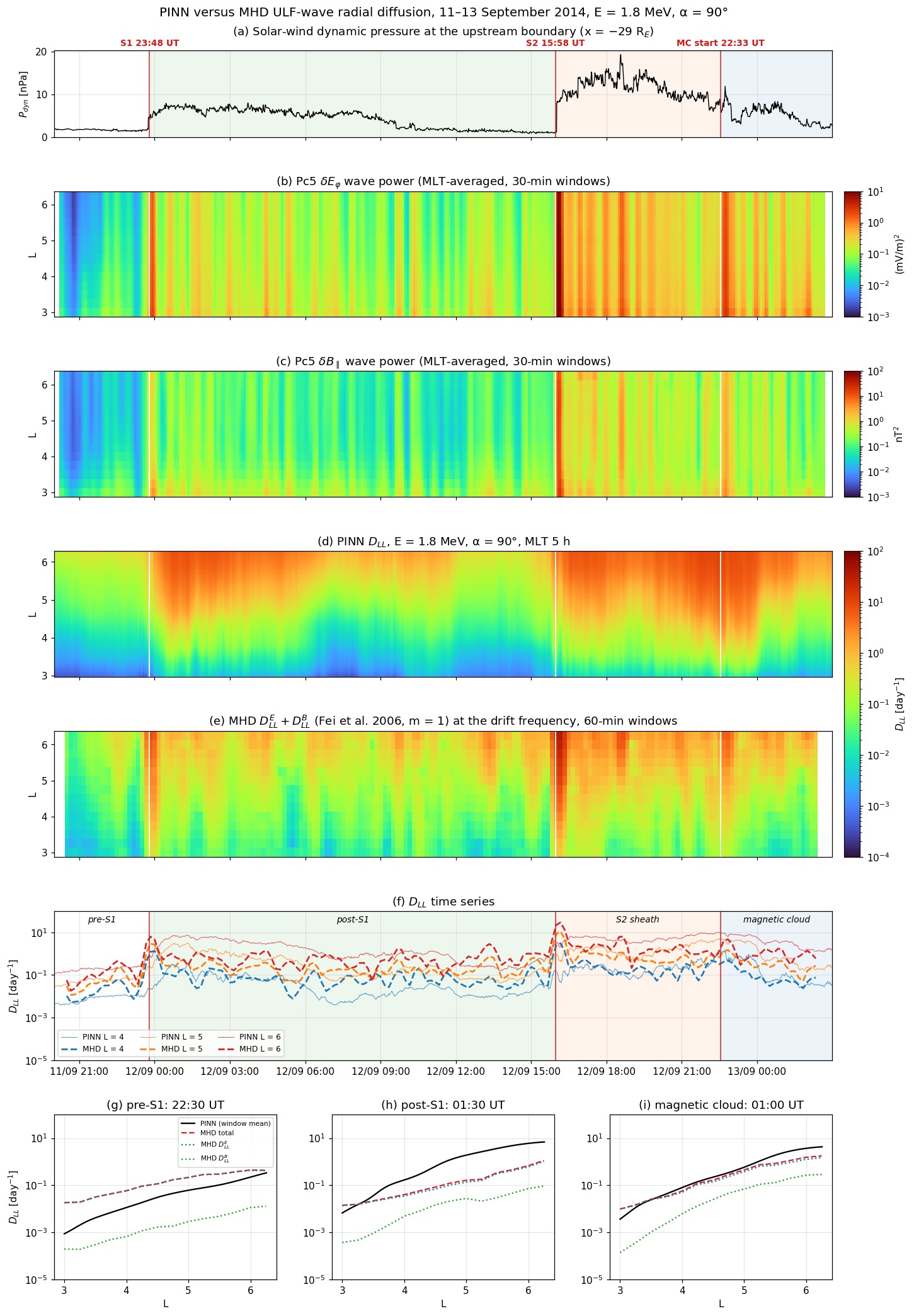}
\caption{Inferred and simulated radial diffusion coefficients at 1.8 MeV, 20:00 UT on 11 September to 03:00 UT on 13 September 2014. (a) Solar wind dynamic pressure at the upstream boundary of the run (\(x = -29\) \(R_E\)); (b, c) MLT-averaged Pc5 power of \(\delta E_\phi\) and \(\delta B_\parallel\) as a function of L and time, 30-min windows stepped by 5 min; (d) \(D_{LL}\) of the network at \ensuremath{\alpha} = 90\ensuremath{^\circ} and MLT = 5 h; (e) \(D_{LL}^{E} + D_{LL}^{B}\) from the simulated wave power (\citealt{fei2006}, \(m = 1\)) at the drift frequency, 60-min windows, on the same color scale as (d); (f) time series at L = 4, 5 and 6, network as thin lines and simulation as thick dashed lines; (g to i) L profiles at 22:30 UT on 11 September (before S1), 01:30 UT on 12 September (after S1) and 01:00 UT on 13 September (magnetic cloud), with the simulated total and its electric and magnetic parts. Vertical lines mark shocks S1 (23:48 UT) and S2 (15:58 UT) and the start of the magnetic cloud (22:33 UT) at the bow shock nose (OMNI); green shading is the interval between the shocks, orange the sheath of S2 and blue the cloud.}
\label{fig:14}
\end{figure*}

Figure~\ref{fig:14} compares the two coefficients. Both respond to each shock and fall back in the magnetic cloud, and both increase steeply with \(L\). The medians before S1, between the shocks, in the sheath of S2 and in the cloud are 0.013, 0.062, 0.19 and 0.064 day\(^{-1}\) in the simulation against 0.010, 0.024, 0.22 and 0.087 day\(^{-1}\) in the network at \(L = 4\); 0.044, 0.18, 0.59 and 0.28 against 0.061, 0.19, 1.5 and 0.65 at \(L = 5\); and 0.11, 0.58, 1.6 and 1.0 against 0.21, 1.1, 5.1 and 3.8 at \(L = 6\). S1 raises the simulated coefficient by a factor of 4 to 6 and the inferred one by a factor of 2.3 to 5.4, while S2 raises the simulated coefficient by a further factor of about 3 and the inferred one by a factor of 4.6 to 9.2; the network therefore responds less than the simulation to the first, weaker shock at \(L = 4\) and 5, and more to the second at every \(L\). At \(L = 4\) the network is lower than the simulation by a factor of 1.3 to 2.6 before S2 and higher by a factor of 1.2 to 1.4 in the sheath and the cloud; at \(L = 5\) the two agree within a factor of 1.4 before S2, while the network is 2.3 to 2.6 times larger in the sheath and the cloud; and at \(L = 6\) the network is 1.9 to 3.8 times larger throughout. The simulated coefficient scales approximately as \(L^{6} P_{E}\) with a power that varies little in \(L\), whereas the inferred profile is steeper: the median ratio of the inferred to the simulated coefficient rises monotonically from 0.12 at \(L = 3\) to 2.6 at \(L = 6\) and crosses unity at \(L \approx 4.4\), so that the simulated coefficient has a shallower \(L\) dependence than the inferred one by about \(L^{4}\) over this range (\(L^{3}\) for \(L \geq 4\)). The time series at \(L = 4\) and 5 show the same sequence, a quiet level before S1, a step at each shock, a plateau with slow decay after each step and a decrease after 23:00 UT in the cloud. The simulated steps coincide with the pressure jumps and with the broadband bursts of wave power, because the wave power is a direct response of the simulated magnetosphere to the compression; the inferred steps are smoother and later.

\begin{figure*}[t]
\centering
\includegraphics[width=0.85\textwidth]{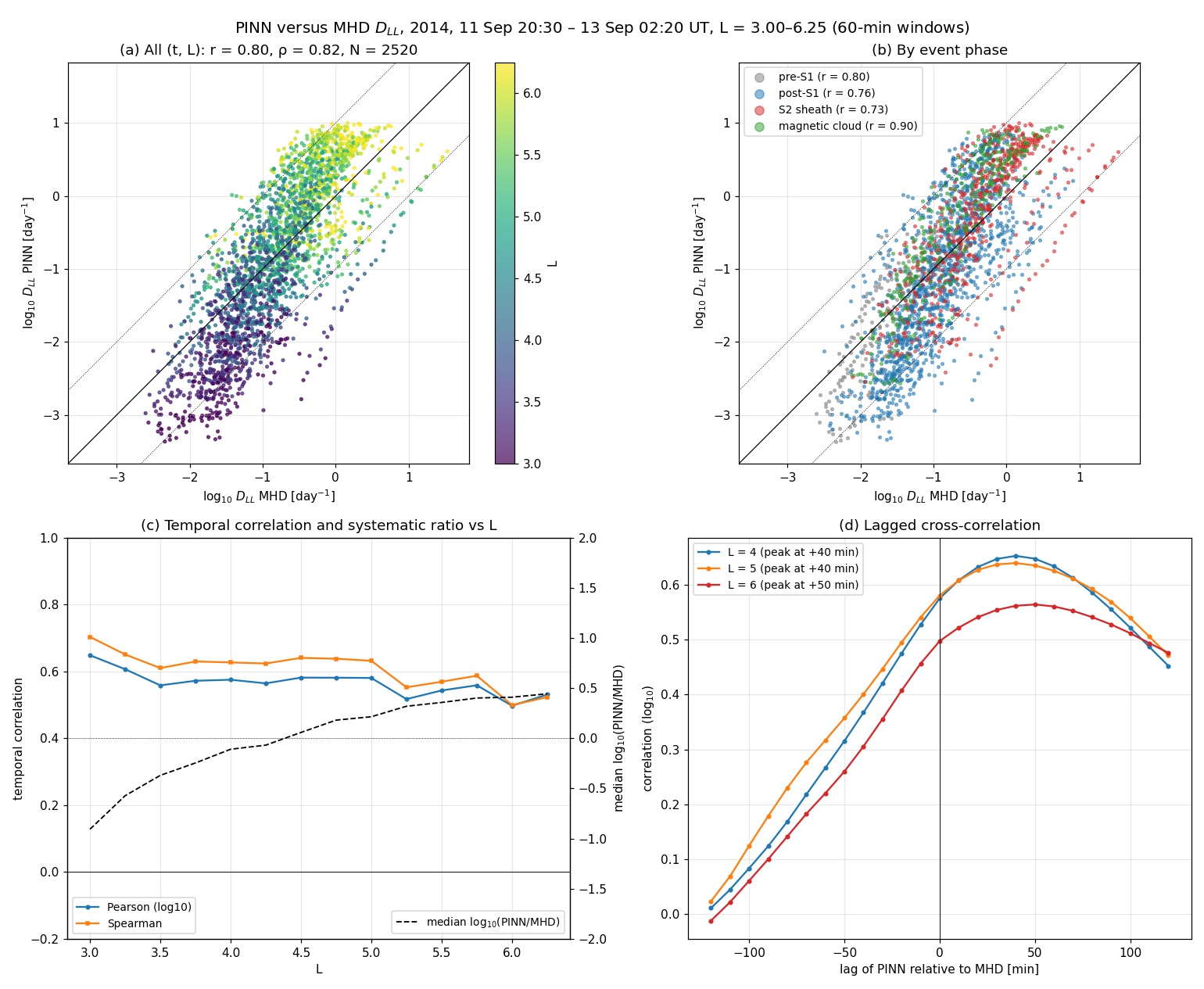}
\caption{Correlation between the inferred and the simulated radial diffusion coefficients of Figure~\ref{fig:14}, window centres from 20:30 UT on 11 September to 02:20 UT on 13 September, L = 3 to 6.25. (a) Inferred against simulated \(D_{LL}\) for all 2520 (t, L) pairs, colored by L (r = 0.80, \ensuremath{\rho} = 0.82); the solid line is equality and the dotted lines a factor of 10; (b) the same pairs by event phase, with pooled r of 0.80 (before S1), 0.76 (between the shocks), 0.73 (sheath of S2) and 0.90 (cloud); (c) temporal Pearson and Spearman correlation at each L and median \(\log_{10}\) ratio (dashed, right axis); (d) lagged cross-correlation at L = 4, 5 and 6, positive lag meaning that the network lags the simulation, with peaks at +40, +40 and +50 min.}
\label{fig:15}
\end{figure*}

The temporal correlation at fixed \(L\) (Figure~\ref{fig:15}), over the full interval, is \(r = 0.65\) at \(L = 3\) and 0.56 to 0.58 for \(L = 3.5\) to 5 (Pearson on \(\log_{10}\)), with \(\rho = 0.61\) to 0.70 (Spearman), falling to 0.50 at \(L = 6\). Within the magnetic cloud it is higher, 0.68 to 0.81 for \(L = 3\) to 5, falling to 0.52 at \(L = 5.5\) and 0.26 at \(L = 6\). The pooled correlation over all 2520 pairs of \((t, L)\) is \(r = 0.80\), but it is inflated by the common dependence on \(L\), and the per-\(L\) value is the one that carries information. By phase, the pooled correlation is 0.80 before S1, 0.76 between the shocks, 0.73 in the sheath of S2, when the simulated wave power varies most rapidly, and 0.90 in the cloud. The lagged cross-correlation peaks at +40 min at \(L = 4\) and 5 (\(r = 0.65\) and 0.64) and +50 min at \(L = 6\) (\(r = 0.56\)), the inferred coefficient lagging the simulated one. Since the simulated sudden commencements are 6 and 10 min late, the inferred coefficient lags the observed shocks by about 6 to 10 min more than these values. A lag of this order is comparable both to the effective temporal smoothing of the reconstruction, which is set by the 60-min smoothing of the drivers, and to the time for the shock-driven wave field to fill the inner magnetosphere, and the two are not separated at the present cadence.

The comparison of the inferred coefficient with its prior over the same windows shows where its time dependence comes from. The \citet{brautigam2000} prior follows the 3-h Kp, which does not resolve the shocks. Kp had risen at 21:00 UT on 11 September, before S1, and the median of the prior decreases by a factor of 0.7 from the interval before S1 to the interval between the shocks, whereas the inferred coefficient rises by a factor of 2.1 to 5.5 at \(L = 3\) to 6, as the simulated one does (3.6 to 5.5). At S2 the prior rises by a factor of 10 at 15:00 UT, the start of the Kp interval, 58 min before the shock; the inferred coefficient at \(L = 5\) is still 0.15 day\(^{-1}\) at 15:30 UT and reaches 1.3 day\(^{-1}\) at 16:30 UT. Over the 180 windows the inferred coefficient and the prior are correlated at 0.84 to 0.93 at fixed \(L\), with a dispersion of their ratio of 0.25 to 0.36 decade; the correlation of the prior with the simulated coefficient is 0.44 to 0.58, against 0.50 to 0.65 for the inferred one, and the partial correlation between the inferred and the simulated coefficients, with the prior removed, is 0.22 to 0.35. Kp is not an input of the network: it reproduces the prior from the drivers, which are sampled at 1 min and smoothed over 60 min, and with them it acquires their time resolution.

The agreement in timing and in the magnitude of the response to both shocks shows that the inferred \(D_{LL}\) responds to the solar wind drivers as the simulated wave activity of the magnetosphere does. It does not show that the fluxes determine that response: the network has learned the relation between the drivers and its Kp-based prior, and the partial correlation that remains once the prior is removed is 0.22 to 0.35. The \(L\)-dependent ratio has identifiable contributions on both sides. All the simulated power is assigned to \(m = 1\), and since higher azimuthal modes contribute to the electric term with a weight proportional to \(m^{2}\) \citep{fei2006}, the simulated coefficient is a lower bound at every \(L\); the mode spectrum can be computed from the MLT rings and will be. At 0.5 \(R_{E}\) the ring at \(L = 3\) is resolved by six cells, so that the wave power at low \(L\) is under-resolved: in the control run of the high-speed stream repeated at 0.25 \(R_{E}\), the simulated coefficient falls to 0.59 of its value at \(L = 3\) and to 0.74 at \(L = 4\) (Supplementary Material, Section S2), so that the coarser grid overestimates the simulated coefficient at low \(L\) and a finer one moves the ratio toward unity without closing it. The sampled plane is the geographic equator and \(L\) is the radial distance, not the magnetic \(L\), which displaces the magnetic equator by up to 1 \(R_{E}\) at \(L = 6\). On the side of the reconstruction, the cube is evaluated at a single MLT, and the steep \(L\) profile of the inferred coefficient is inherited from the \(L^{10}\) dependence of the \citet{brautigam2000} prior, from which Section~\ref{sec:5.5} showed that the inferred coefficient departs little. The comparison therefore tests the time dependence of the inferred coefficient, which the network derives from the drivers, more severely than its \(L\) dependence, which the prior determines, and it is consistent with both statements. The comparison ends with the solar wind input at 03:00 UT on 13 September, 4.5 h into the magnetic cloud. One event does not establish the relation in general, and the run is a single realization with fixed numerical parameters; a second event simulated at the same resolution would show whether the ratio profile is a property of the method or of this storm.

\begin{figure*}[t]
\centering
\includegraphics[width=0.55\textwidth]{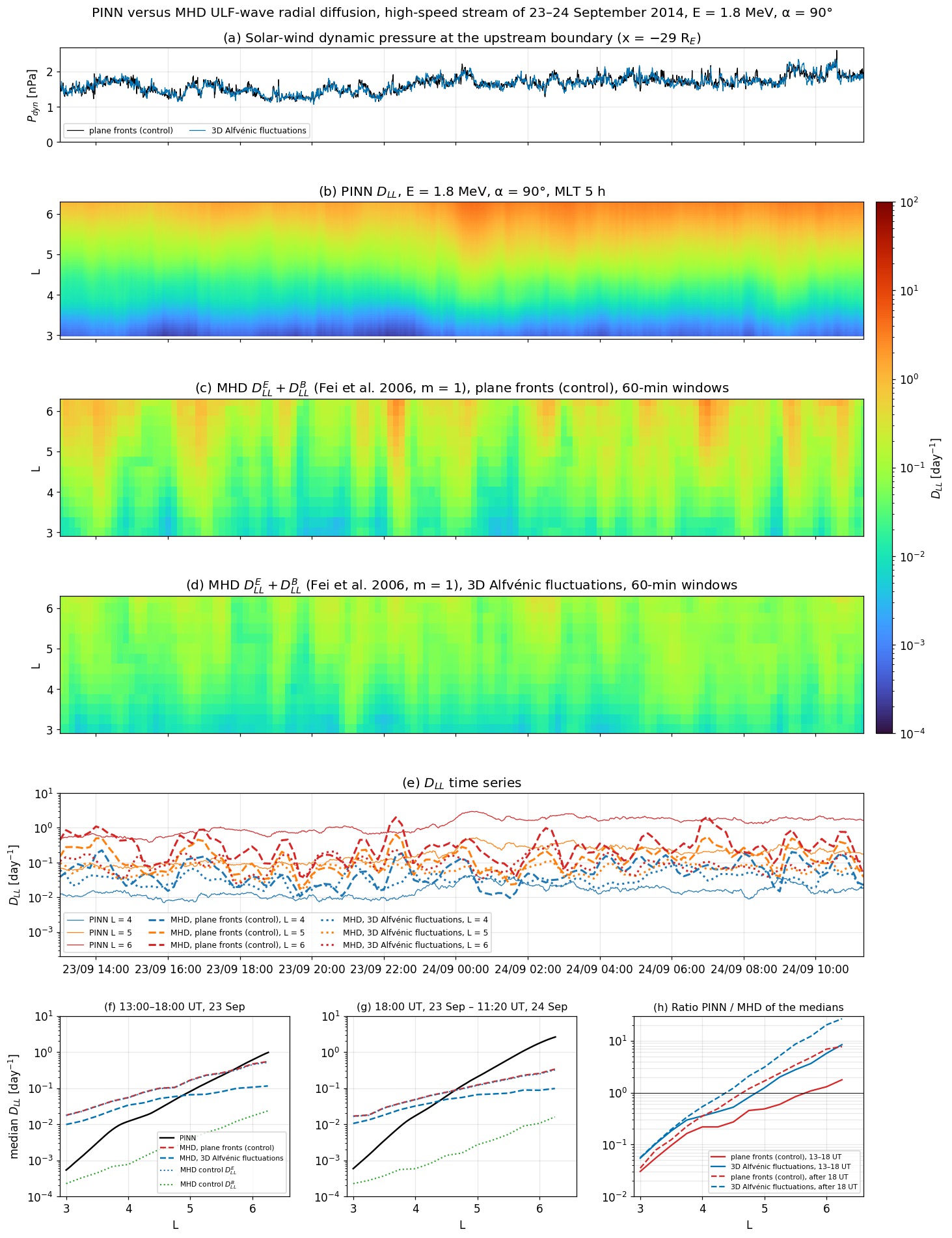}
\caption{Inferred and simulated radial diffusion coefficients at 1.8 MeV during the trailing part of the high-speed stream, 13:00 UT on 23 September to 11:20 UT on 24 September 2014, in the format of Figure~\ref{fig:14}. (a) Solar wind dynamic pressure at the upstream boundary (\(x = -29\) \(R_E\)) of the control run with plane fronts (black) and of the first of the four runs with three-dimensional Alfv\'enic fluctuations (blue); (b) \(D_{LL}\) of the network at \ensuremath{\alpha} = 90\ensuremath{^\circ} and MLT = 5 h; (c, d) \(D_{LL}^{E} + D_{LL}^{B}\) from the simulated wave power (\citealt{fei2006}, \(m = 1\)) at the drift frequency, 60-min windows, in the control run and in the run with fluctuations, on the same color scale as (b); (e) time series at L = 4, 5 and 6, network as thin lines, control as thick dashed lines and run with fluctuations as thick dotted lines; (f, g) median L profiles in the first five hours and in the remainder of the interval, with the electric and magnetic parts of the control; (h) ratio of the median inferred coefficient to the median simulated one in the two intervals.}
\label{fig:16}
\end{figure*}

\begin{figure*}[t]
\centering
\includegraphics[width=0.9\textwidth]{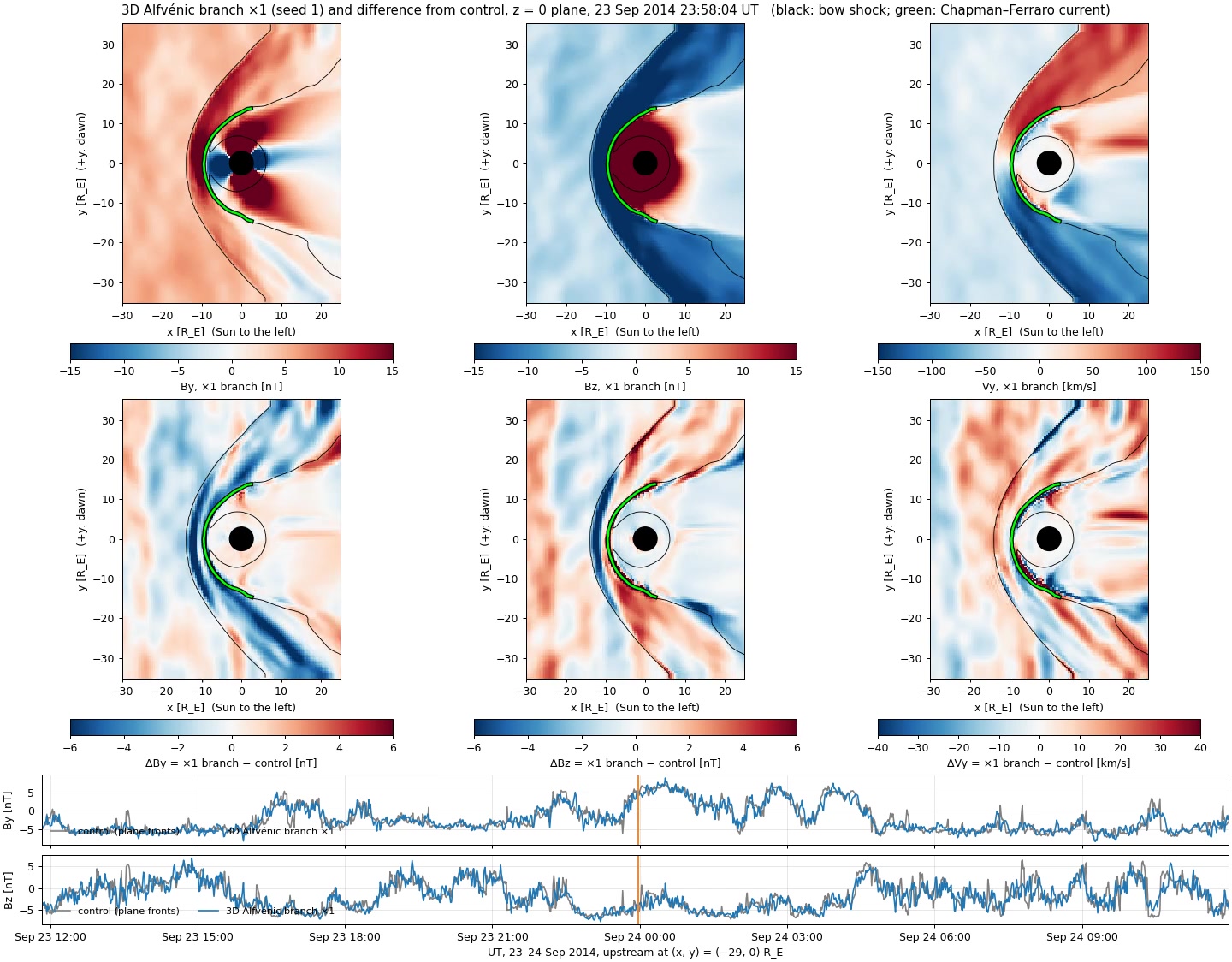}
\caption{Global MHD simulation of the trailing part of the high-speed stream with three-dimensional Alfv\'enic fluctuations upstream, equatorial plane at 23:58 UT on 23 September 2014 (frame of the animation). (Top) \(B_y\), \(B_z\) and \(V_y\) in the run with fluctuations, with the Sun to the left and dawn at the top; (middle) difference of the same quantities between the run with fluctuations and the control run with plane fronts; the black contour is the bow shock and the green line the Chapman--Ferraro current at the magnetopause. (Bottom) \(B_y\) and \(B_z\) of the solar wind at the upstream boundary, at \((x, y) = (-29, 0)\) \(R_E\), in the control run (grey) and in the run with fluctuations (blue), with the time of the frame marked. An animation of this figure is available as an ancillary file of this preprint. The animation runs from 11:50 UT on 23 September to 11:59 UT on 24 September 2014, one frame every 60 s; it shows the fluctuations convected through the magnetosheath and the differences from the control run, which are largest at the bow shock, in the magnetosheath and along the magnetopause. The animation has 1450 frames and lasts 72.5 s at 20 frames per second.}
\label{fig:animhss}
\end{figure*}

The runs of the trailing part of the high-speed stream test the comparison in a regime without pressure steps (Figure~\ref{fig:16}; Supplementary Material, Section S2 and Figure S7). Figure~\ref{fig:animhss} is a frame of an animation of the run with fluctuations and of its difference from the control. In the control run the measured solar wind enters as plane fronts; in four other runs the fluctuations of period below 20 min are replaced by independent realizations of a three-dimensional field of Alfv\'enic fluctuations of the same band (Section~\ref{sec:4.6}). With these fluctuations the radial diffusion coefficient at \(L = 4\) to 6 is lower than in the control, by the same amount in the four realizations. The simulated coefficient thus depends on how the upstream fluctuations are represented by a factor of 1.5 at \(L = 4\) to 3 at \(L = 6\) on the grid of 0.5 \(R_{E}\), and of 2 to 3.3 at 0.25 \(R_{E}\) (Supplementary Material, Section S2), which we take as the uncertainty of the simulated reference in a wind without pressure steps. The dependence of the simulated wave power on the three-dimensional structure of the upstream fluctuations is the subject of a separate study (L. E. A. Vieira et al. 2026, in preparation). The median simulated coefficient at 1.8 MeV is 0.052, 0.12 and 0.29 day\(^{-1}\) at \(L = 4\), 5 and 6 in the control and 0.031, 0.064 and 0.089 day\(^{-1}\) with the fluctuations (mean of the four realizations), against 0.015, 0.19 and 1.5 day\(^{-1}\) in the network, which in these 24 h, with Kp between 2.3 and 4, lies above its median of 22 to 28 September (Section~\ref{sec:5.3.2}). The ratio of the inferred to the simulated coefficient rises from between 0.03 and 0.06 at \(L = 3\) to between 5 and 17 at \(L = 6\), depending on the run, and crosses unity at \(L \approx 4.5\) to 4.7 (4.1 to 4.7 at 0.25 \(R_{E}\)), as it did at \(L \approx 4.4\) during the shocks: the difference of radial profile between the two is the same in both regimes. In time the two do not agree. At fixed \(L\) between 3 and 6 the correlation between the inferred coefficient and the simulated one is \ensuremath{-}0.04 to 0.19 for the control and \ensuremath{-}0.02 to 0.30 for the four runs with fluctuations (median 0.15). The runs with fluctuations are correlated with the control at a median of 0.35 and with each other at a median of 0.49, although they share the solar wind at periods above 20 min. The variations of the simulated coefficient in a nearly steady wind therefore depend largely on the realization of the upstream fluctuations: its level is reproducible from one realization to another, its time series is not, and the absence of a temporal correlation with the inferred coefficient cannot be held against either. The coefficient derived from the ground power of the IMAGE network in the same interval (Section~\ref{sec:4.7}) lies within a factor of 2.3 of the inferred one at every \(L\) in these 24 h (1.6 over 22 to 28 September, Section~\ref{sec:5.3.2}), the inferred one being the larger, whereas the simulated coefficients exceed it by a factor of 5 to 41 at \(L \leq 4\) and fall below it by a factor of 2 to 11 at \(L \geq 5.5\). The radial profile of the ground-based coefficient is that of the expression of \citet{ozeke2014} by construction, so that this comparison sets the level of the simulated coefficient against two empirical parameterizations and is not an independent measurement of the profile; the excess of the simulated coefficient at \(L \leq 4\) has the sign of the effect of the grid found above, but it is several times larger than the factor of 1.4 to 1.7 that the finer grid removes.

\section{Discussion}\label{sec:6}

\subsection{What flux data determine, and what they do not}\label{sec:6.1}

The identifiability analysis of Section~\ref{sec:5.5} gives a result that is negative for part of the original aim and that we consider the most useful outcome of the exercise. A single network fitted to the fluxes of two spacecraft, with the transport equation imposed at the measurement points, determines the flux, its gradients and the sum of the local terms along the orbits, and the Kennel--Petschek boundary ties the filling of the loss cone to the pitch-angle diffusion coefficient at its edge. It does not determine the radial diffusion coefficient and the lifetime independently of their priors, and it leaves the source unused and the pitch-angle diffusion coefficient near its floor, so that the energy diffusion coefficient is the one field that responds to the data (Section~\ref{sec:5.3}). The reason is in the equation. Where \(\partial f/\partial\alpha \approx 0\), \(D_{\alpha\alpha}\) is multiplied by zero and the residual is insensitive to it; where the radial gradient is weak, the same holds for \(D_{LL}\); and a lifetime can be traded against a source and against energy diffusion at every point where the equation is satisfied. \citet{camporeale2022} reached the same conclusion in one dimension, and three dimensions do not remove the degeneracy; they distribute it among more fields.

What breaks the degeneracy is information that is not in the flux. For the loss cone it is the low-altitude precipitation, measured by POES and MetOp, FIREBIRD-II or BARREL, which fixes the filling of the cone and therefore \(D_{\alpha\alpha}\) at its edge; that comparison is left to a separate study. For \(D_{LL}\) it is the ULF wave power, in situ from EMFISIS \citep{kletzing2013}, from the ground, or from a global simulation driven by the measured solar wind. The two comparisons of this paper show what the inferred coefficient contains. Kp is not an input of the network; it enters only through the prior, and the network reproduces the prior from the drivers, sampled at 1 min and smoothed over 60 min. Its coefficient therefore has the time resolution of the drivers, about one hour, and not the 3-h resolution of Kp: at shock S1 it rises by a factor of 2.1 to 5.5, as the simulated coefficient does (3.6 to 5.5), while the prior does not rise, and at S2 it rises at the shock and not at the start of the Kp interval, 58 min earlier. Over the two shocks its correlation with the simulated coefficient at fixed \(L\) is 0.50 to 0.65, against 0.44 to 0.58 for the prior, with a lag of 40 to 50 min, and its \(L\) dependence, which the prior sets, is steeper than the simulated one by about \(L^{4}\) (Section~\ref{sec:5.6}). This agreement tests the relation between the drivers and the Kp-based prior that the network has learned; it does not show that the fluxes constrain \(D_{LL}\), and the two could be separated only with a model trained on the prior alone. The simulation of 24 h of the trailing part of the high-speed stream supports this reading: in a nearly steady wind, without pressure steps, the correlation at fixed \(L\) vanishes (\ensuremath{-}0.04 to 0.30), while the difference of radial profile between the inferred and the simulated coefficients is the same as during the shocks (Section~\ref{sec:5.6}). Against the ground power of the IMAGE network the inferred coefficient has the right level during the trailing part of the high-speed stream and departs from it by factors of 2 to 4 in the quieter intervals (Section~\ref{sec:5.3.2}). A prior built from the measured or simulated wave power at each instant, in place of the Kp parameterization, would give \(D_{LL}\) a constraint independent of the flux, and the simulation of Section~\ref{sec:5.6} is the first element of that prior. For the partition between \(D_{\alpha\alpha}\) and \(D_{EE}\) the information is the chorus and hiss spectra, from which the quasi-linear coefficients can be computed \citep{glauert2014}; priors built from those coefficients were not used here. The method, as it stands, is therefore a framework for combining these measurements under a conservation law rather than a replacement for them, and the maps of Section~\ref{sec:5.3} must be read as the fields consistent with the fluxes and the priors together. The time dependence of the fields enters through the generator, which does not depend on \(L\), so that their variations are coherent across \(L\) by construction: at 2.1 MeV, \(D_{EE}\) filtered between 12 h and 2 days is correlated at 0.91 between \(L = 4\) and \(L = 6\). Such coherence is a property of the architecture and not evidence of a global process.

The September 2014 event allows two expectations to be tested against the inferred fields. The first concerns the recovery of 22 to 28 September. The fluctuations of the high-speed stream are Alfv\'enic throughout its trailing part, so that the southward phases of \(B_{z}\) sustain the substorm activity that supplies the seed population and drives the ULF and chorus waves (\citealp{tsurutani1987}; \citealp{dasilva2021}; Supplementary Material, Section S3), and the ULF power on the ground is enhanced across the \(L\) range of the magnetometer network (\citealp{dasilva2019}; Figure~\ref{fig:image}). \citet{dasilva2019} attribute the recovery to inward radial diffusion acting together with local acceleration. In the network, radial transport supplies a tenth of the inflow of the 2 to 4.2 MeV band and energy diffusion the rest (Section~\ref{sec:5.3.3}). The radial diffusion coefficient is at the level of the measured wave power during the trailing part of the stream, so that this partition is not the consequence of a coefficient that is too small; but with \(D_{LL}\) and \(\tau\) at their priors and \(S\) unused, \(D_{EE}\) is the only field free to supply what the fit requires, and the partition is not an independent measurement of local acceleration. The internal maximum of the reconstructed phase space density at \(L^{*} \approx 5.1\) to 5.3 is the evidence that does not depend on the priors, and it agrees with the observations. The second expectation concerns the depletion beyond \(L \approx 4.5\), which is complete by 06:00 UT on 13 September. For this event, \citet{alves2016} found that magnetopause shadowing alone can remove the electrons at \(L \geq 5.5\), and that pitch angle scattering by chorus and radial transport driven by ULF waves are viable loss mechanisms at lower \(L\); the same mechanisms were quantified for another storm by \citet{dasilva2020}. The lifetime of that interval, 0.33 to 0.39 d, is the chorus lifetime of the VERB prior at the Kp of the storm, not an inferred response to shadowing, and the geosynchronous comparison of Section~\ref{sec:5.4} found the outer boundary too full: the model reproduces the depletion along the orbits without representing the mechanism that produced it.

Three of the limits of Section~\ref{sec:3.8} bear on the reading of these results. The first is the diagonal tensor. The network attributes the recovery to energy diffusion, with a pitch-angle diffusion coefficient near its floor (Section~\ref{sec:5.3.2}). The scattering by chorus that accelerates the electrons also diffuses them in pitch angle and couples the two through the mixed term, which inhibits the local acceleration and delays the formation of the peak in phase space density relative to simulations without it \citep{subbotin2010}. The \(D_{EE}\) of the network is therefore an effective coefficient, which absorbs what the mixed term and the undetermined \(D_{\alpha\alpha}\) would contribute, and its magnitude should not be compared with a quasi-linear \(D_{EE}\). The second is the radial coordinate. During the recovery the McIlwain \(L\) of the probes exceeds \(L^{*}\) by a median of 0.53 (Section~\ref{sec:5.3.3}). The prior of \citet{brautigam2000}, which varies as \(L^{10}\), is evaluated at \(L\): a displacement of 0.5 at \(L = 5.5\) corresponds to a factor of 2.6 in the coefficient, of the order of the departures from the ground wave power found in Section~\ref{sec:5.3.2}. The third is local time. The equation has no term in MLT and the probes sampled 0 to 9 h MLT during the event (Section~\ref{sec:4.3}), so that the differences between day and night at geosynchronous orbit (Section~\ref{sec:5.4}) test an extrapolation in local time as well as in \(L\). The same limit appears inside the domain: near the apogee the observed pitch-angle distributions are flat or butterfly-shaped, and the model, which has no drift-shell splitting, reproduces them only weakly before the storm and not during the recovery (Section~\ref{sec:5.3.2}). The conversion to invariants in a dipole and the adiabatic correction based on SYM-H have not been tested against a realistic field model; their errors are expected to be largest in the main phase of 12 September 2014.

The limited identifiability of the pitch-angle diffusion coefficient is particularly relevant to the 12 September 2014 event, for which independent observations of EMIC waves and changes in relativistic electron pitch-angle distributions have been reported \citep{medeiros2019}. The weak inferred pitch-angle diffusion in the present model should therefore not be interpreted as evidence that EMIC-driven scattering was negligible. Rather, it reflects the limited ability of particle-flux observations alone, under the adopted priors and diagonal diffusion formulation, to distinguish among competing loss processes.
A future extension could incorporate bounce-averaged, wave-derived EMIC pitch-angle diffusion coefficients as independent physical constraints, enabling a direct assessment of their contribution to the electron loss budget. Such an approach would require consistent treatment of the residual pitch-angle diffusion and lifetime terms to avoid double counting losses already represented by the present model.

\subsection{Memory, conditioning and the calendar}\label{sec:6.2}

The generator conditions the fields on the drivers at the time of evaluation, smoothed with a centered 60-min running mean (Section~\ref{sec:2.2}): the model sees 30 min on either side of each instant and nothing else of the history of the solar wind. One driver carries a longer memory by construction. SYM-H follows a first-order equation driven by the rectified interplanetary electric field \citep{burton1975}, with a decay time that decreases from about 20 h in quiet conditions to 8 h or less under strong driving \citep{obrien2000}, so that its value is a decay-weighted integral of the preceding hours; models that predict Dst from the solar wind obtain the same memory from decay terms \citep{temerin2002} or from delay lines of up to 64 h \citep{wintoft2018}. This is the memory of the ring current. Radial transport has a different one. The Pc5 power depends foremost on the solar wind speed, and then on the southward interplanetary field and on density perturbations \citep{mathie2001,bentley2018}, and the radial diffusion coefficients derived from THEMIS correlate with the solar wind and with the geomagnetic indices at zero lag, a correlation that vanishes beyond 9 h \citep{katsavrias2022}: the coefficient responds to the drivers of the moment, and the instantaneous conditioning is adequate for it. The electrons, however, respond to the transport accumulated over days: multi-MeV electrons take one to two days to appear after strong driving \citep{baker2016}, and at 6.3 MeV they crossed 1.5 \(L\) in two days in March 2015 \citep{jaynes2018}. In a forward model that memory is the state, the phase space density integrated in time. Here no state is integrated, and what carries the belt from one day to the next is the time coordinate of the generator. The state of the plasma sheet that preconditions the response to a storm \citep{kozyra1998,kozyra2002,borovsky2016} is a further memory that none of the inputs represents.

The time coordinate is therefore also what ties the model to its training interval. Within 2014 to 2016 the network can associate a flux level with a date, which is what a reconstruction requires. Outside that interval the drivers of the moment do not specify the state of the belt, and the model has no other way of obtaining it: as it stands it is a reconstruction of the three years and cannot be applied to another epoch. Replacing the date by the history of the drivers would remove this limit. The solar wind speed of the preceding days, a proxy of the integrated ULF exposure, can be supplied as windowed channels, and the seed and plasma-sheet state requires a longer window; a representation with state-dependent time constants, as in liquid time-constant networks \citep{hasani2021}, is an alternative at a higher computational cost. Whether such inputs preserve the fit once the date is removed is a question for an ablation study on storms outside the training interval.

\subsection{Relation to previous inferences and to forward models}\label{sec:6.3}

The present work differs from \citet{camporeale2022} in three respects and shares their central difficulty. First, the equation is three-dimensional in the coordinates of the measurements, with the Jacobians of the bounce-averaged operator, the radial derivative at constant invariants and the adiabatic correction of the time derivative, where theirs is one-dimensional at \(\mu = 700\) MeV/G and \(K = 0.1\) G\(^{1/2}\) \(R_{E}\); the terms of the budget keep their physical meaning, and the energization of inward transport is not mistaken for local acceleration. Second, their coefficients are functions of \(L\) and time, whereas ours are functions of position, pitch angle, energy and the solar wind and geomagnetic drivers, over the seed and the relativistic populations, so that the model can be evaluated where the probes did not measure, including at geosynchronous orbit (Section~\ref{sec:5.4}). Third, the loss cone is part of the domain, through a boundary tied to the pitch-angle diffusion coefficient. They found that a drift term was as important as radial diffusion and identified intervals in which the one-dimensional radial description fails; in our reconstruction the corresponding role is played by energy diffusion, which supplies most of the inflow of the relativistic band during the recovery (Section~\ref{sec:5.3.3}). The difficulty is the non-uniqueness. In one dimension they could leave the coefficients without empirical priors and mitigate the non-uniqueness with an ensemble; with three dimensions and five fields we did not obtain a solution without priors, and the priors are visible in it (Section~\ref{sec:5.5}). They also withheld the last 30 \% of their interval as a test set, which we have not done: our fidelity statistics are those of a fit.

Relative to the forward models, VERB, Salammb\^o, the BAS-RBM and DREAM3D, the difference is one of direction and not of physics: they prescribe the coefficients and solve for the flux, and we fit the flux and solve for the coefficients under the same equation, with the prescribed radial diffusion coefficient and lifetime demoted from inputs to priors. Section~\ref{sec:5.5} qualifies this statement: where a prior was given, the solution kept it, so that \(D_{LL}\) and \(\tau\) remain close to the values that a forward model would prescribe. The two approaches meet in the quantities that both produce, the flux at geosynchronous orbit, the phase space density at fixed invariants and the precipitating flux. The first two comparisons are made here, against GOES (Section~\ref{sec:5.4}) and against the phase space density of \citet{dasilva2019} (Section~\ref{sec:5.3.3}); the third, against low-altitude precipitation, is the test of the loss cone that remains to be made. A forward simulation of the same event with the priors as coefficients would show how much the data add to them.

\subsection{The outer boundary and the dropouts}\label{sec:6.4}

The geosynchronous comparison found the outer boundary too full: above 0.8 MeV the model lies a median of 0.6 to 0.7 decade above GOES-13 and GOES-15 from 13 to 19 September 2014, and more than a decade above them in the deepest minima (Section~\ref{sec:5.4}). The reason is in the construction of the boundary. The hinge of Section~\ref{sec:3.5} acts only when \(L_{\mathrm{out}} = 0.85\, r_{0}\) lies inside the domain, that is, when the standoff distance of \citet{shue1998} is below 8.2 \(R_{E}\). With the hourly OMNI data this occurs in 1.8 \% of the hours of 2014 to 2016 and in 12 h of the three weeks of the event: 6 h between shock S2 and 06:00 UT on 13 September, when \(L_{\mathrm{out}}\) reaches 5.4, 4 h in the depleted interval, and none from 19 to 28 September, which contains the daytime dropouts of 19 and 24 September. For the rest of the time the model has no condition at its outer edge, and the flux between the apogee of the probes and \(L = 7\) is an extrapolation of the data. When the term acts, it requires one decade of depletion relative to \(L_{\mathrm{out}} - 0.3\) and it has no memory: once the magnetopause recedes, only the data keep the outer belt empty. The losses beyond the boundary must then be carried by \(\tau\), which remains at its prior (Section~\ref{sec:5.3.2}). Three changes follow. The boundary should be the last closed drift shell, computed from the drivers in a field model, which for the equatorially mirroring particles that drift-shell splitting carries outward on the dayside \citep{sibeck1987} lies inside the subsolar standoff distance, and the flux beyond it should be required to fall to the background, not by one decade. The lifetime prior should shorten to the order of the drift period where the drift shell is open, as the dropouts driven by magnetopause shadowing and outward transport require \citep{turner2012}. And the domain should extend beyond \(L = 7\), since GOES-13 lies at \(L > 7\) in 39 \% of its samples (Section~\ref{sec:4.4}).

\section{Summary}\label{sec:7}

We have presented FIRE, a physics-informed neural network that reconstructs the outer radiation belt electron flux from the Van Allen Probes REPT and MagEIS measurements, continuously in \(L\), magnetic local time, equatorial pitch angle, energy and time over 2014 to 2016 and 0.24 to 4.2 MeV, and that infers at the same time the five fields of the bounce- and drift-averaged Fokker--Planck equation. The model is one network, conditioned on the solar wind and on the geomagnetic state through feature-wise linear modulation, and the equation is imposed at the measurement points with the Jacobians of \citet{schulz1974}, the radial derivative at constant first and second invariants, the adiabatic correction of the time derivative and the Kennel--Petschek loss-cone boundary.

Over 2014 to 2016 the reconstruction fits the assimilated REPT fluxes at 2.1 to 4.2 MeV with a prediction efficiency of 0.94 to 0.97, the withheld 1.8 MeV channel with 0.89, and the MagEIS seed population (0.24 to 0.9 MeV) with 0.79 to 0.90. These are the statistics of a fit; no interval was withheld. At geosynchronous orbit, outside the training domain, the model follows the dayside fluxes of GOES-13 and GOES-15 with correlations of 0.73 to 0.89, at 0.6 to 1.6 times the observed level without cross-calibration, and it does not empty the orbit as deeply as observed during the depleted interval of September 2014. Along the orbits of the probes during that event the equation explains the time derivative with \(R^{2}\) of 0.58 to 0.59 at 2.1 MeV (0.35 to 0.37 without the 1 \% of the samples with the largest right-hand side), with a median residual comparable to the time derivative itself, and it does not close at 4.2 MeV.

Of the five fields, the data move one. The radial diffusion coefficient and the lifetime remain at the \citet{brautigam2000} and VERB priors at the Kp of the moment, with a median ratio of 1.0 and 86 \% of the points within 0.3 decade; the source is not used; the pitch-angle diffusion coefficient stays near its floor outside the loss cone and is not determined where the distribution is flat; and the energy diffusion coefficient varies over two decades and follows the flux. In the network, therefore, the recovery of 22 to 28 September 2014 is fed by energy diffusion across 2 MeV at ten times the rate of radial transport. This partition reflects the fields that were free to respond and is not an independent measurement of local acceleration. The result that does not depend on the priors is the phase space density at fixed first and second invariants: as a function of \(L^{*}\), the reconstruction develops an internal maximum at \(L^{*} = 5.1\) to 5.3 from the end of 24 September, at the place and time at which \citet{dasilva2019} observed it, with two to four times the observed amplitude.

The inferred radial diffusion coefficient was compared with two independent estimates of the wave power. Against the Pc5 power of a global MHD simulation of the interplanetary shocks of 11 and 12 September 2014 it has a correlation at fixed \(L\) of 0.50 to 0.65 and a lag of 40 to 50 min, and it rises at each shock, which the 3-h Kp of its prior does not resolve: the network reproduces the prior from the drivers, smoothed over 60 min. Its \(L\) dependence, which the prior sets, is steeper than the simulated one by about \(L^{4}\). In a simulation of 24 h of the trailing part of the high-speed stream, without pressure steps, the correlation vanishes while the difference of radial profile remains, and the level of the simulated coefficient depends on the representation of the upstream fluctuations of period below 20 min: with a three-dimensional field of Alfv\'enic fluctuations in their place it is lower than in the control by a factor of 1.5 at \(L = 4\) to 3 at \(L = 6\). Against the Pc5 power of the IMAGE magnetometers, converted with the scaling of \citet{ozeke2014}, it agrees within a factor of 1.6 during the trailing part of the high-speed stream and departs by factors of 2 to 4 in the quieter intervals. None of these comparisons shows that the fluxes constrain the coefficient.

Making the coefficients measured quantities requires information that is not in the flux: the wave power at each instant for \(D_{LL}\), the chorus and hiss spectra for the local coefficients, the low-altitude precipitation for the loss cone, and the last closed drift shell for the outer boundary, whose present form acts in 1.8 \% of the time. The model carries the state of the belt through its time coordinate, and it is therefore a reconstruction of 2014 to 2016 and not a forecast model; conditioning the fields on the history of the drivers and withholding part of the interval as a test are the next steps. The framework presented here is the means of combining those measurements under a conservation law.

\section*{Data and software availability}\label{data-and-software-availability}
\addcontentsline{toc}{section}{Data and software availability}

The Van Allen Probes REPT and MagEIS Level 3 data and the magnetic ephemeris are available from the RBSP-ECT Science Operations and Data Center (https://rbsp-ect.newmexicoconsortium.org/), and the EMFISIS magnetometer data from the University of Iowa (https://emfisis.physics.uiowa.edu/); the EMFISIS wave spectra (WFR spectral matrix, level 2) and electron densities (level 4) are available from the NASA Space Physics Data Facility (https://spdf.gsfc.nasa.gov/). The OMNI solar wind data and the SYM-H, AU, AL and Kp indices distributed with them, and the ACE (AC\_H0\_MFI, AC\_H0\_SWE) and Wind (WI\_H0\_MFI, WI\_H1\_SWE) data, are available from NASA's Space Physics Data Facility (https://omniweb.gsfc.nasa.gov/ and https://cdaweb.gsfc.nasa.gov/); the Kp index is produced by the GFZ German Research Centre for Geosciences, Potsdam (https://kp.gfz-potsdam.de/). The GOES-13 and GOES-15 EPEAD, MAGED and magnetometer data are available from the NOAA National Centers for Environmental Information (https://www.ncei.noaa.gov/). The 10-s data of the IMAGE magnetometer network are available from the Finnish Meteorological Institute (https://space.fmi.fi/image/). The PyTorch implementation of FIRE, the configuration files, the training and evaluation scripts, the checkpoint of the reference model and the reconstruction cube of the September 2014 event will be made available in a public repository, which is in preparation; its DOI will be given in the published version. The scripts of the ULF analysis of the simulations and of the ground magnetometer data, and the ULF power and the radial diffusion coefficients derived from the runs, will be available at the same repository.
The \texttt{MHD3D} simulation code is a proprietary research solver developed and maintained by P.~R.~Jauer at INPE and is not publicly available; simulation outputs and specific model configurations are available from the developer upon reasonable request.

\begin{acknowledgments}
We thank the Van Allen Probes ECT (REPT and MagEIS) and EMFISIS teams for the particle, magnetic field and wave data, the ACE and Wind instrument teams and NASA's CDAWeb for the solar wind data, the NOAA National Centers for Environmental Information for the GOES data, the World Data Center for Geomagnetism, Kyoto, for the SYM-H, AU and AL indices, and GFZ Potsdam for the Kp index. We acknowledge use of NASA/GSFC's Space Physics Data Facility's OMNIWeb service, and OMNI data. This work used the Jaci high-performance computing system of the National Institute for Space Research (INPE), operated by its Data Infrastructure and Supercomputing Coordination (COIDS) and acquired through the RISC project with funding from Finep and FNDCT; the magnetohydrodynamic simulations and the analysis were run on other computing facilities of INPE. We acknowledge the use of the IRBEM library (5.1.1), the latest version of which can be found at https://doi.org/10.5281/zenodo.6867552. LEAV was supported by the Brazilian Space Agency (AEB; TED grant no. 004/2020-AEB, PO 20VB.0009), by CNPq (grants 308355/2020-2 and 309735/2025-4) and by the S\~ao Paulo Research Foundation (FAPESP, processes 2025/17984-0 and 2025/09361-3). LADS was supported by FAPESP (grants 2025/04528-7, 2025/25881-7 and 2025/19726-9) and by CNPq/MCTI (grant 312906/2023-4). JPM would like to thank National Fund for Scientific and Technological Development (FNDCT) and National Council for Scientific and Technological Development (CNPq), grants 447404/2024-5, and 315133/2025-2. PJAS acknowledges funding from CNPq 302740/2026-0 and MackPesquisa. TMF acknowledges scholarship support from Mackenzie Presbyterian University. We thank the institutes who maintain the IMAGE Magnetometer Array: Troms{\o} Geophysical Observatory of UiT the Arctic University of Norway (Norway), Finnish Meteorological Institute (Finland), Institute of Geophysics Polish Academy of Sciences (Poland), GFZ German Research Centre for Geosciences (Germany), Geological Survey of Sweden (Sweden), Swedish Institute of Space Physics (Sweden), Sodankyl{\"a} Geophysical Observatory of the University of Oulu (Finland), DTU Technical University of Denmark (Denmark), and Science Institute of the University of Iceland (Iceland). The provisioning of data from AAL, GOT, HAS, NRA, VXJ, FKP, SIN, BOR, SCO and KUL is supported by the ESA contracts number 4000128139/19/D/CT as well as 4000138064/22/D/KS. The authors used Claude (Anthropic; Claude Fable 5 models) as an assistant in the preparation of this manuscript: in drafting and revising the text, in writing analysis and plotting scripts, including the script that draws the schematic of Figure~\ref{fig:1}, in checking the equations and the quoted numbers against the implementation and the data, and in the review of the literature. The authors verified the results, are responsible for all scientific content and conclusions, and take full responsibility for the manuscript. The AI tool is not listed as an author.

\end{acknowledgments}

\facilities{RBSP (ECT: REPT, MagEIS; EMFISIS), GOES (EPEAD, MAGED, MAG), ACE, Wind, OMNIWeb, IMAGE}

\software{PyTorch \citep{paszke2019}, NumPy \citep{harris2020}, SciPy \citep{virtanen2020}, Matplotlib \citep{hunter2007}, h5py \citep{collette2013}, cdflib (\url{https://github.com/MAVENSDC/cdflib}), IRBEM~\citep{IRBEM2026} (\url{https://github.com/PRBEM/IRBEM}), MATLAB (The MathWorks, Inc.), MHD3D (developed by P.~R.~Jauer, INPE)}

\bibliography{references}{}

\begin{thebibliography}{}
\expandafter\ifx\csname natexlab\endcsname\relax\def\natexlab#1{#1}\fi
\providecommand{\url}[1]{\href{#1}{#1}}
\providecommand{\dodoi}[1]{doi:~\href{http://doi.org/#1}{\nolinkurl{#1}}}
\providecommand{\doeprint}[1]{\href{http://ascl.net/#1}{\nolinkurl{http://ascl.net/#1}}}
\providecommand{\doarXiv}[1]{\href{https://arxiv.org/abs/#1}{\nolinkurl{https://arxiv.org/abs/#1}}}

% type= article
\bibitem[{J.~C. {Allred} {et~al.}(2020){Allred}, {Alaoui}, {Kowalski}, \&
  {Kerr}}]{Allred2020ApJ...902...16A}
{Allred}, J.~C., {Alaoui}, M., {Kowalski}, A.~F., \& {Kerr}, G.~S. 2020,
  \bibinfo{title}{{Modeling the Transport of Nonthermal Particles in Flares
  Using Fokker-Planck Kinetic Theory},} \apj, 902, 16,
  \dodoi{10.3847/1538-4357/abb239}

% type= article
\bibitem[{L.~R. Alves {et~al.}(2016)Alves, Da~Silva, Souza,
  {et~al.}}]{alves2016}
Alves, L.~R., Da~Silva, L.~A., Souza, V.~M., {et~al.} 2016,
  \bibinfo{title}{Outer radiation belt dropout dynamics following the arrival
  of two interplanetary coronal mass ejections,} Geophysical Research Letters,
  43, 978, \dodoi{10.1002/2015GL067066}

% type= article
\bibitem[{L.~R. Alves {et~al.}(2017)Alves, Souza, Jauer, {et~al.}}]{alves2017}
Alves, L.~R., Souza, V.~M., Jauer, P.~R., {et~al.} 2017, \bibinfo{title}{The
  role of solar wind structures in the generation of {ULF} waves in the inner
  magnetosphere,} Solar Physics, 292, 92, \dodoi{10.1007/s11207-017-1113-4}

% type= article
\bibitem[{M.~E. Andersson {et~al.}(2014)Andersson, Verronen, Rodger, Clilverd,
  \& Sepp{\"a}l{\"a}}]{andersson2014}
Andersson, M.~E., Verronen, P.~T., Rodger, C.~J., Clilverd, M.~A., \&
  Sepp{\"a}l{\"a}, A. 2014, \bibinfo{title}{Missing driver in the {Sun--Earth}
  connection from energetic electron precipitation impacts mesospheric ozone,}
  Nature Communications, 5, 5197, \dodoi{10.1038/ncomms6197}

% type= article
\bibitem[{D.~N. Baker {et~al.}(2018)Baker, Erickson, Fennell, Foster, Jaynes,
  \& Verronen}]{baker2018}
Baker, D.~N., Erickson, P.~J., Fennell, J.~F., {et~al.} 2018,
  \bibinfo{title}{Space Weather Effects in the {Earth's} Radiation Belts,}
  Space Science Reviews, 214, 17, \dodoi{10.1007/s11214-017-0452-7}

% type= article
\bibitem[{D.~N. Baker {et~al.}(2016)Baker, Jaynes, Kanekal,
  {et~al.}}]{baker2016}
Baker, D.~N., Jaynes, A.~N., Kanekal, S.~G., {et~al.} 2016,
  \bibinfo{title}{Highly relativistic radiation belt electron acceleration,
  transport, and loss: Large solar storm events of {March} and {June} 2015,}
  Journal of Geophysical Research: Space Physics, 121, 6647,
  \dodoi{10.1002/2016JA022502}

% type= article
\bibitem[{D.~N. Baker \& S.~G. Kanekal(2008)Baker \& Kanekal}]{baker2008}
Baker, D.~N., \& Kanekal, S.~G. 2008, \bibinfo{title}{Solar cycle changes,
  geomagnetic variations, and energetic particle properties in the inner
  magnetosphere,} Journal of Atmospheric and Solar-Terrestrial Physics, 70,
  195, \dodoi{10.1016/j.jastp.2007.08.031}

% type= article
\bibitem[{D.~N. Baker {et~al.}(2013)Baker, Kanekal, Hoxie,
  {et~al.}}]{baker2013}
Baker, D.~N., Kanekal, S.~G., Hoxie, V.~C., {et~al.} 2013, \bibinfo{title}{The
  {Relativistic Electron-Proton Telescope (REPT)} instrument on board the
  {Radiation Belt Storm Probes (RBSP)} spacecraft: Characterization of
  {Earth's} radiation belt high-energy particle populations,} Space Science
  Reviews, 179, 337, \dodoi{10.1007/s11214-012-9950-9}

% type= article
\bibitem[{S.~N. Bentley {et~al.}(2018)Bentley, Watt, Owens, \&
  Rae}]{bentley2018}
Bentley, S.~N., Watt, C. E.~J., Owens, M.~J., \& Rae, I.~J. 2018,
  \bibinfo{title}{{ULF} wave activity in the magnetosphere: Resolving solar
  wind interdependencies to identify driving mechanisms,} Journal of
  Geophysical Research: Space Physics, 123, 2745, \dodoi{10.1002/2017JA024740}

% type= article
\bibitem[{T. Beutier \& D. Boscher(1995)Beutier \& Boscher}]{beutier1995}
Beutier, T., \& Boscher, D. 1995, \bibinfo{title}{A three-dimensional analysis
  of the electron radiation belt by the {Salammb\^o} code,} Journal of
  Geophysical Research, 100, 14853, \dodoi{10.1029/94JA03066}

% type= article
\bibitem[{J.~B. Blake {et~al.}(2013)Blake, Carranza, Claudepierre,
  {et~al.}}]{blake2013}
Blake, J.~B., Carranza, P.~A., Claudepierre, S.~G., {et~al.} 2013,
  \bibinfo{title}{The {Magnetic Electron Ion Spectrometer (MagEIS)} instruments
  aboard the {Radiation Belt Storm Probes (RBSP)} spacecraft,} Space Science
  Reviews, 179, 383, \dodoi{10.1007/s11214-013-9991-8}

% type= article
\bibitem[{S.~J. Bolton {et~al.}(2002)Bolton, Janssen, Thorne, Levin, Klein,
  Gulkis, Bastian, Sault, Elachi, Hofstadter, Bunker, Dulk, Gudim, Hamilton,
  Johnson, Leblanc, Liepack, McLeod, Roller, Roth, \& West}]{bolton2002}
Bolton, S.~J., Janssen, M., Thorne, R., {et~al.} 2002,
  \bibinfo{title}{Ultra-relativistic electrons in {Jupiter's} radiation belts,}
  Nature, 415, 987, \dodoi{10.1038/415987a}

% type= article
\bibitem[{J.~E. Borovsky {et~al.}(2016)Borovsky, Cayton, Denton, Belian,
  Christensen, \& Ingraham}]{borovsky2016}
Borovsky, J.~E., Cayton, T.~E., Denton, M.~H., {et~al.} 2016,
  \bibinfo{title}{The proton and electron radiation belts at geosynchronous
  orbit: Statistics and behavior during high-speed-stream-driven storms,}
  Journal of Geophysical Research: Space Physics, 121, 5449,
  \dodoi{10.1002/2016JA022520}

% type=
\bibitem[{D. Boscher {et~al.}(2026)Boscher, Bourdarie, O'Brien, Guild,
  Heynderickx, Morley, Kellerman, Roth, Evans, Brunet, Nicolle, Shumko, Lemon,
  Claudepierre, Nilsson, Donder, Friedel, Huston, Min, Drozdov, \&
  Community}]{IRBEM2026}
Boscher, D., Bourdarie, S., O'Brien, P., {et~al.} 2026, PRBEM/IRBEM: v5.1.1,
  IRBEM-5.1.1 Zenodo, \dodoi{10.5281/zenodo.24285523}

% type= article
\bibitem[{A.~J. Boyd {et~al.}(2019)Boyd, Reeves, Spence, {et~al.}}]{boyd2019}
Boyd, A.~J., Reeves, G.~D., Spence, H.~E., {et~al.} 2019,
  \bibinfo{title}{{RBSP-ECT} combined spin-averaged electron flux data
  product,} Journal of Geophysical Research: Space Physics, 124, 9124,
  \dodoi{10.1029/2019JA026733}

% type= article
\bibitem[{D.~H. Brautigam \& J.~M. Albert(2000)Brautigam \&
  Albert}]{brautigam2000}
Brautigam, D.~H., \& Albert, J.~M. 2000, \bibinfo{title}{Radial diffusion
  analysis of outer radiation belt electrons during the {October} 9, 1990,
  magnetic storm,} Journal of Geophysical Research, 105, 291,
  \dodoi{10.1029/1999JA900344}

% type= article
\bibitem[{R.~K. Burton {et~al.}(1975)Burton, McPherron, \&
  Russell}]{burton1975}
Burton, R.~K., McPherron, R.~L., \& Russell, C.~T. 1975, \bibinfo{title}{An
  empirical relationship between interplanetary conditions and {Dst},} Journal
  of Geophysical Research, 80, 4204, \dodoi{10.1029/JA080i031p04204}

% type= article
\bibitem[{E. Camporeale {et~al.}(2022)Camporeale, Wilkie, Drozdov, \&
  Bortnik}]{camporeale2022}
Camporeale, E., Wilkie, G.~J., Drozdov, A.~Y., \& Bortnik, J. 2022,
  \bibinfo{title}{Data-driven discovery of {Fokker--Planck} equation for the
  {Earth's} radiation belts electrons using physics-informed neural networks,}
  Journal of Geophysical Research: Space Physics, 127, e2022JA030377,
  \dodoi{10.1029/2022JA030377}

% type= article
\bibitem[{D.~L. Carpenter \& R.~R. Anderson(1992)Carpenter \&
  Anderson}]{carpenter1992}
Carpenter, D.~L., \& Anderson, R.~R. 1992, \bibinfo{title}{An {ISEE}/whistler
  model of equatorial electron density in the magnetosphere,} Journal of
  Geophysical Research, 97, 1097, \dodoi{10.1029/91JA01548}

% type= article
\bibitem[{X. Chu {et~al.}(2021)Chu, Ma, Bortnik, Tobiska, Cruz, Bouwer, Zhao,
  Ma, Zhang, Baker, Li, Spence, \& Reeves}]{chu2021}
Chu, X., Ma, D., Bortnik, J., {et~al.} 2021, \bibinfo{title}{Relativistic
  Electron Model in the Outer Radiation Belt Using a Neural Network Approach,}
  Space Weather, 19, e2021SW002808, \dodoi{10.1029/2021SW002808}

% type= article
\bibitem[{J.~B. Climent {et~al.}(2023)Climent, Guirado, P{\'e}rez-Torres,
  Marcaide, \& Pe{\~n}a-Mo{\~n}ino}]{climent2023}
Climent, J.~B., Guirado, J.~C., P{\'e}rez-Torres, M., Marcaide, J.~M., \&
  Pe{\~n}a-Mo{\~n}ino, L. 2023, \bibinfo{title}{Evidence for a radiation belt
  around a brown dwarf,} Science, 381, 1120, \dodoi{10.1126/science.adg6635}

% type= book
\bibitem[{A. Collette(2013)Collette}]{collette2013}
Collette, A. 2013, Python and {HDF5} (Sebastopol, CA: O'Reilly Media)

% type= article
\bibitem[{L.~A. {Da Silva} {et~al.}(2021{\natexlab{a}}){Da Silva}, Shi, Alves,
  Sibeck, Marchezi, Medeiros, {et~al.}}]{dasilva2021}
{Da Silva}, L.~A., Shi, J., Alves, L.~R., {et~al.} 2021{\natexlab{a}},
  \bibinfo{title}{High-energy electron flux enhancement pattern in the outer
  radiation belt in response to the {Alfv\'enic} fluctuations within high-speed
  solar wind stream: {A} statistical analysis,} Journal of Geophysical
  Research: Space Physics, 126, e2021JA029363, \dodoi{10.1029/2021JA029363}

% type= article
\bibitem[{L.~A. {Da Silva} {et~al.}(2021{\natexlab{b}}){Da Silva}, Shi, Alves,
  {et~al.}}]{dasilva2020}
{Da Silva}, L.~A., Shi, J., Alves, L.~R., {et~al.} 2021{\natexlab{b}},
  \bibinfo{title}{Dynamic mechanisms associated with high-energy electron flux
  dropout in the {Earth's} outer radiation belt under the influence of a
  coronal mass ejection sheath region,} Journal of Geophysical Research: Space
  Physics, 126, e2020JA028492, \dodoi{10.1029/2020JA028492}

% type= article
\bibitem[{L.~A. {Da Silva} {et~al.}(2023){Da Silva}, Shi, Marchezi, Agapitov,
  Sibeck, Alves, {et~al.}}]{dasilva2023}
{Da Silva}, L.~A., Shi, J., Marchezi, J.~P., {et~al.} 2023,
  \bibinfo{title}{High-energy electron flux enhancement pattern in the outer
  radiation belt in response to the interplanetary coronal mass ejections,}
  Journal of Geophysical Research: Space Physics, 128, e2023JA031360,
  \dodoi{10.1029/2023JA031360}

% type= article
\bibitem[{L.~A. {Da Silva} {et~al.}(2019){Da Silva}, Sibeck, Alves,
  {et~al.}}]{dasilva2019}
{Da Silva}, L.~A., Sibeck, D., Alves, L.~R., {et~al.} 2019,
  \bibinfo{title}{Contribution of {ULF} wave activity to the global recovery of
  the outer radiation belt during the passage of a high-speed solar wind stream
  observed in {September} 2014,} Journal of Geophysical Research: Space
  Physics, 124, 1660, \dodoi{10.1029/2018JA026184}

% type= article
\bibitem[{A.~Y. Drozdov {et~al.}(2021)Drozdov, Allison, Shprits, Elkington, \&
  Aseev}]{drozdov2021}
Drozdov, A.~Y., Allison, H.~J., Shprits, Y.~Y., Elkington, S.~R., \& Aseev,
  N.~A. 2021, \bibinfo{title}{A comparison of radial diffusion coefficients in
  1-{D} and 3-{D} long-term radiation belt simulations,} Journal of Geophysical
  Research: Space Physics, 126, e2020JA028707, \dodoi{10.1029/2020JA028707}

% type= article
\bibitem[{Y. Fei {et~al.}(2006)Fei, Chan, Elkington, \& Wiltberger}]{fei2006}
Fei, Y., Chan, A.~A., Elkington, S.~R., \& Wiltberger, M.~J. 2006,
  \bibinfo{title}{Radial diffusion and {MHD} particle simulations of
  relativistic electron transport by {ULF} waves in the {September} 1998
  storm,} Journal of Geophysical Research, 111, A12209,
  \dodoi{10.1029/2005JA011211}

% type= article
\bibitem[{S.~A. Glauert {et~al.}(2014)Glauert, Horne, \&
  Meredith}]{glauert2014}
Glauert, S.~A., Horne, R.~B., \& Meredith, N.~P. 2014,
  \bibinfo{title}{Three-dimensional electron radiation belt simulations using
  the {BAS} {Radiation Belt Model} with new diffusion models for chorus,
  plasmaspheric hiss, and lightning-generated whistlers,} Journal of
  Geophysical Research: Space Physics, 119, 268, \dodoi{10.1002/2013JA019281}

% type= article
\bibitem[{R.~J. {Hamilton} {et~al.}(1990){Hamilton}, {Lu}, \&
  {Petrosian}}]{Hamilton1990ApJ...354..726H}
{Hamilton}, R.~J., {Lu}, E.~T., \& {Petrosian}, V. 1990,
  \bibinfo{title}{{Numerical Solution of the Time-dependent Kinetic Equation
  for Electrons in Magnetized Plasma},} \apj, 354, 726, \dodoi{10.1086/168729}

% type= article
\bibitem[{C.~R. Harris {et~al.}(2020)Harris, Millman, van~der Walt,
  {et~al.}}]{harris2020}
Harris, C.~R., Millman, K.~J., van~der Walt, S.~J., {et~al.} 2020,
  \bibinfo{title}{Array programming with {NumPy},} Nature, 585, 357,
  \dodoi{10.1038/s41586-020-2649-2}

% type= article
\bibitem[{R. Hasani {et~al.}(2021)Hasani, Lechner, Amini, Rus, \&
  Grosu}]{hasani2021}
Hasani, R., Lechner, M., Amini, A., Rus, D., \& Grosu, R. 2021,
  \bibinfo{title}{Liquid time-constant networks,} Proceedings of the AAAI
  Conference on Artificial Intelligence, 35, 7657,
  \dodoi{10.1609/aaai.v35i9.16936}

% type= article
\bibitem[{R.~B. Horne {et~al.}(2013)Horne, Glauert, Meredith, Boscher, Maget,
  Heynderickx, \& Pitchford}]{horne2013}
Horne, R.~B., Glauert, S.~A., Meredith, N.~P., {et~al.} 2013,
  \bibinfo{title}{Space weather impacts on satellites and forecasting the
  {Earth's} electron radiation belts with {SPACECAST},} Space Weather, 11, 169,
  \dodoi{10.1002/swe.20023}

% type= article
\bibitem[{J.~D. Hunter(2007)Hunter}]{hunter2007}
Hunter, J.~D. 2007, \bibinfo{title}{Matplotlib: a {2D} graphics environment,}
  Computing in Science \& Engineering, 9, 90, \dodoi{10.1109/MCSE.2007.55}

% type= article
\bibitem[{R. Jarolim {et~al.}(2025)Jarolim, Molnar, Tremblay, Centeno, \&
  Rempel}]{jarolim2025}
Jarolim, R., Molnar, M.~E., Tremblay, B., Centeno, R., \& Rempel, M. 2025,
  \bibinfo{title}{{PINN ME}: A physics-informed neural network framework for
  accurate {Milne-Eddington} inversions of solar magnetic fields,} The
  Astrophysical Journal Letters, 985, L7, \dodoi{10.3847/2041-8213/add342}

% type= article
\bibitem[{R. Jarolim {et~al.}(2023)Jarolim, Thalmann, Veronig, \&
  Podladchikova}]{jarolim2023}
Jarolim, R., Thalmann, J.~K., Veronig, A.~M., \& Podladchikova, T. 2023,
  \bibinfo{title}{Probing the solar coronal magnetic field with
  physics-informed neural networks,} Nature Astronomy, 7, 1171,
  \dodoi{10.1038/s41550-023-02030-9}

% type= article
\bibitem[{R. Jarolim {et~al.}(2024)Jarolim, Tremblay, Rempel, Molnar, Veronig,
  Thalmann, \& Podladchikova}]{jarolim2024}
Jarolim, R., Tremblay, B., Rempel, M., {et~al.} 2024, \bibinfo{title}{Advancing
  solar magnetic field extrapolations through multi-height magnetic field
  measurements,} The Astrophysical Journal Letters, 963, L21,
  \dodoi{10.3847/2041-8213/ad2450}

% type= article
\bibitem[{A.~N. Jaynes {et~al.}(2018)Jaynes, Ali, Elkington,
  {et~al.}}]{jaynes2018}
Jaynes, A.~N., Ali, A.~F., Elkington, S.~R., {et~al.} 2018,
  \bibinfo{title}{Fast diffusion of ultrarelativistic electrons in the outer
  radiation belt: 17 {March} 2015 storm event,} Geophysical Research Letters,
  45, 10874, \dodoi{10.1029/2018GL079786}

% type= article
\bibitem[{A.~N. Jaynes {et~al.}(2015)Jaynes, Baker, Singer,
  {et~al.}}]{jaynes2015}
Jaynes, A.~N., Baker, D.~N., Singer, H.~J., {et~al.} 2015,
  \bibinfo{title}{Source and seed populations for relativistic electrons: Their
  roles in radiation belt changes,} Journal of Geophysical Research: Space
  Physics, 120, 7240, \dodoi{10.1002/2015JA021234}

% type= article
\bibitem[{M.~M. Kao {et~al.}(2023)Kao, Mioduszewski, Villadsen, \&
  Shkolnik}]{kao2023}
Kao, M.~M., Mioduszewski, A.~J., Villadsen, J., \& Shkolnik, E.~L. 2023,
  \bibinfo{title}{Resolved imaging confirms a radiation belt around an
  ultracool dwarf,} Nature, 619, 272, \dodoi{10.1038/s41586-023-06138-w}

% type= article
\bibitem[{C. Katsavrias {et~al.}(2022)Katsavrias, Nasi, Daglis,
  Aminalragia-Giamini, Dahmen, Papadimitriou, Georgiou, Brunet, \&
  Bourdarie}]{katsavrias2022}
Katsavrias, C., Nasi, A., Daglis, I.~A., {et~al.} 2022, \bibinfo{title}{The
  ``{SafeSpace}'' database of {ULF} power spectral density and radial diffusion
  coefficients: dependencies and application to simulations,} Annales
  Geophysicae, 40, 379, \dodoi{10.5194/angeo-40-379-2022}

% type= article
\bibitem[{C.~F. Kennel \& H.~E. Petschek(1966)Kennel \& Petschek}]{kennel1966}
Kennel, C.~F., \& Petschek, H.~E. 1966, \bibinfo{title}{Limit on stably trapped
  particle fluxes,} Journal of Geophysical Research, 71, 1,
  \dodoi{10.1029/JZ071i001p00001}

% type= article
\bibitem[{H.-J. Kim \& A.~A. Chan(1997)Kim \& Chan}]{kim1997}
Kim, H.-J., \& Chan, A.~A. 1997, \bibinfo{title}{Fully adiabatic changes in
  storm time relativistic electron fluxes,} Journal of Geophysical Research,
  102, 22107, \dodoi{10.1029/97JA01814}

% type= article
\bibitem[{J.~H. King \& N.~E. Papitashvili(2005)King \&
  Papitashvili}]{king2005}
King, J.~H., \& Papitashvili, N.~E. 2005, \bibinfo{title}{Solar wind spatial
  scales in and comparisons of hourly {Wind} and {ACE} plasma and magnetic
  field data,} Journal of Geophysical Research, 110, A02104,
  \dodoi{10.1029/2004JA010649}

% type= article
\bibitem[{C.~A. Kletzing {et~al.}(2013)Kletzing, Kurth, Acuna,
  {et~al.}}]{kletzing2013}
Kletzing, C.~A., Kurth, W.~S., Acuna, M., {et~al.} 2013, \bibinfo{title}{The
  {Electric and Magnetic Field Instrument Suite and Integrated Science
  (EMFISIS)} on {RBSP},} Space Science Reviews, 179, 127,
  \dodoi{10.1007/s11214-013-9993-6}

% type= article
\bibitem[{J. Koller {et~al.}(2007)Koller, Chen, Reeves, Friedel, Cayton, \&
  Vrugt}]{koller2007}
Koller, J., Chen, Y., Reeves, G.~D., {et~al.} 2007, \bibinfo{title}{Identifying
  the radiation belt source region by data assimilation,} Journal of
  Geophysical Research, 112, A06244, \dodoi{10.1029/2006JA012196}

% type= book
\bibitem[{H.~E. Koskinen \& E.~K. Kilpua(2022)Koskinen \&
  Kilpua}]{koskinen2022physics}
Koskinen, H.~E., \& Kilpua, E.~K. 2022, Physics of Earth's radiation belts:
  Theory and observations (Springer)

% type= article
\bibitem[{J.~U. Kozyra {et~al.}(1998)Kozyra, Jordanova, Borovsky,
  {et~al.}}]{kozyra1998}
Kozyra, J.~U., Jordanova, V.~K., Borovsky, J.~E., {et~al.} 1998,
  \bibinfo{title}{Effects of a high-density plasma sheet on ring current
  development during the {November} 2--6, 1993, magnetic storm,} Journal of
  Geophysical Research, 103, 26285, \dodoi{10.1029/98JA01964}

% type= article
\bibitem[{J.~U. Kozyra {et~al.}(2002)Kozyra, Liemohn, Clauer,
  {et~al.}}]{kozyra2002}
Kozyra, J.~U., Liemohn, M.~W., Clauer, C.~R., {et~al.} 2002,
  \bibinfo{title}{Multistep {Dst} development and ring current composition
  changes during the 4--6 {June} 1991 magnetic storm,} Journal of Geophysical
  Research, 107, 1224, \dodoi{10.1029/2001JA000023}

% type= article
\bibitem[{R.~P. Lepping {et~al.}(1995)Lepping, Acu{\~n}a, Burlaga,
  {et~al.}}]{lepping1995}
Lepping, R.~P., Acu{\~n}a, M.~H., Burlaga, L.~F., {et~al.} 1995,
  \bibinfo{title}{The {WIND} magnetic field investigation,} Space Science
  Reviews, 71, 207, \dodoi{10.1007/BF00751330}

% type= article
\bibitem[{P. Leto {et~al.}(2021)Leto, Trigilio, Krti{\v{c}}ka, Fossati, Ignace,
  Shultz, Buemi, Cerrigone, Umana, Ingallinera, Bordiu, Pillitteri, Bufano,
  Oskinova, Agliozzo, Cavallaro, Riggi, Loru, Todt, Giarrusso, Phillips,
  Robrade, \& Leone}]{leto2021}
Leto, P., Trigilio, C., Krti{\v{c}}ka, J., {et~al.} 2021, \bibinfo{title}{A
  scaling relationship for non-thermal radio emission from ordered
  magnetospheres: from the top of the main sequence to planets,} Monthly
  Notices of the Royal Astronomical Society, 507, 1979,
  \dodoi{10.1093/mnras/stab2168}

% type= article
\bibitem[{H. Li {et~al.}(2020)Li, Wang, Tu, \& Xu}]{li2020}
Li, H., Wang, C., Tu, C., \& Xu, F. 2020, \bibinfo{title}{Machine learning
  approach for solar wind categorization,} Earth and Space Science, 7,
  e2019EA000997, \dodoi{10.1029/2019EA000997}

% type= article
\bibitem[{R.~E. Lopez(1987)Lopez}]{lopez1987}
Lopez, R.~E. 1987, \bibinfo{title}{Solar cycle invariance in solar wind proton
  temperature relationships,} Journal of Geophysical Research, 92, 11189,
  \dodoi{10.1029/JA092iA10p11189}

% type= inproceedings
\bibitem[{I. Loshchilov \& F. Hutter(2017)Loshchilov \&
  Hutter}]{loshchilov2017}
Loshchilov, I., \& Hutter, F. 2017, \bibinfo{title}{{SGDR}: Stochastic gradient
  descent with warm restarts,} in International Conference on Learning
  Representations ({ICLR} 2017).
\newblock \doarXiv{1608.03983}

% type= article
\bibitem[{N. Lugaz {et~al.}(2017)Lugaz, Temmer, Wang, \& Farrugia}]{lugaz2017}
Lugaz, N., Temmer, M., Wang, Y., \& Farrugia, C.~J. 2017, \bibinfo{title}{The
  Interaction of Successive Coronal Mass Ejections: A Review,} Solar Physics,
  292, 64, \dodoi{10.1007/s11207-017-1091-6}

% type= article
\bibitem[{L.~R. Lyons \& R.~M. Thorne(1973)Lyons \& Thorne}]{lyons1973}
Lyons, L.~R., \& Thorne, R.~M. 1973, \bibinfo{title}{Equilibrium structure of
  radiation belt electrons,} Journal of Geophysical Research, 78, 2142,
  \dodoi{10.1029/JA078i013p02142}

% type= article
\bibitem[{J.~P. Marchezi {et~al.}(2022)Marchezi, Dai, Alves, {Da Silva},
  Sibeck, {Dal Lago}, Souza, Jauer, Vieira, {et~al.}}]{marchezi2022}
Marchezi, J.~P., Dai, L., Alves, L.~R., {et~al.} 2022, \bibinfo{title}{Electron
  flux variability and ultra-low frequency wave activity in the outer radiation
  belt under the influence of interplanetary coronal mass ejections and
  high-speed solar wind streams: A statistical analysis from the {Van Allen
  Probes} era,} Journal of Geophysical Research: Space Physics, 127,
  e2021JA029887, \dodoi{10.1029/2021JA029887}

% type= article
\bibitem[{R.~A. Mathie \& I.~R. Mann(2001)Mathie \& Mann}]{mathie2001}
Mathie, R.~A., \& Mann, I.~R. 2001, \bibinfo{title}{On the solar wind control
  of {Pc5} {ULF} pulsation power at mid-latitudes: Implications for {MeV}
  electron acceleration in the outer radiation belt,} Journal of Geophysical
  Research, 106, 29783, \dodoi{10.1029/2001JA000002}

% type= article
\bibitem[{B.~H. Mauk \& N.~J. Fox(2010)Mauk \& Fox}]{mauk2010}
Mauk, B.~H., \& Fox, N.~J. 2010, \bibinfo{title}{Electron radiation belts of
  the solar system,} Journal of Geophysical Research, 115, A12220,
  \dodoi{10.1029/2010JA015660}

% type= article
\bibitem[{B.~H. Mauk {et~al.}(2013)Mauk, Fox, Kanekal, Kessel, Sibeck, \&
  Ukhorskiy}]{mauk2013}
Mauk, B.~H., Fox, N.~J., Kanekal, S.~G., {et~al.} 2013, \bibinfo{title}{Science
  Objectives and Rationale for the Radiation Belt Storm Probes Mission,} Space
  Science Reviews, 179, 3, \dodoi{10.1007/s11214-012-9908-y}

% type= article
\bibitem[{C. Medeiros {et~al.}(2019)Medeiros, Souza, Vieira, Sibeck, Halford,
  Kang, Da~Silva, Alves, Marchezi, {et~al.}}]{medeiros2019}
Medeiros, C., Souza, V.~M., Vieira, L. E.~A., {et~al.} 2019, \bibinfo{title}{On
  the contribution of {EMIC} waves to the reconfiguration of the relativistic
  electron butterfly pitch angle distribution shape on 2014 {September} 12---A
  case study,} The Astrophysical Journal, 872, 36,
  \dodoi{10.3847/1538-4357/aaf970}

% type= article
\bibitem[{C. Medeiros {et~al.}(2020)Medeiros, Souza, Vieira, Sibeck, Remya,
  Da~Silva, Alves, Marchezi, Jauer, Rockenbach, Dal~Lago, \&
  Kletzing}]{medeiros2020}
Medeiros, C., Souza, V.~M., Vieira, L. E.~A., {et~al.} 2020,
  \bibinfo{title}{Electromagnetic ion cyclotron waves pattern recognition based
  on a deep learning technique: {Bag-of-Features} algorithm applied to
  spectrograms,} The Astrophysical Journal Supplement Series, 249, 13,
  \dodoi{10.3847/1538-4365/ab9697}

% type= article
\bibitem[{D.~B. Melrose \& J.~C. Brown(1976)Melrose \& Brown}]{melrose1976}
Melrose, D.~B., \& Brown, J.~C. 1976, \bibinfo{title}{Precipitation in trap
  models for solar hard {X}-ray bursts,} Monthly Notices of the Royal
  Astronomical Society, 176, 15, \dodoi{10.1093/mnras/176.1.15}

% type= article
\bibitem[{K. Mursula {et~al.}(2022)Mursula, Qvick, Holappa, \&
  Asikainen}]{mursula2022}
Mursula, K., Qvick, T., Holappa, L., \& Asikainen, T. 2022,
  \bibinfo{title}{Magnetic storms during the space age: Occurrence and relation
  to varying solar activity,} Journal of Geophysical Research: Space Physics,
  127, e2022JA030830, \dodoi{10.1029/2022JA030830}

% type= article
\bibitem[{T.~P. O'Brien \& R.~L. McPherron(2000)O'Brien \&
  McPherron}]{obrien2000}
O'Brien, T.~P., \& McPherron, R.~L. 2000, \bibinfo{title}{An empirical phase
  space analysis of ring current dynamics: Solar wind control of injection and
  decay,} Journal of Geophysical Research, 105, 7707,
  \dodoi{10.1029/1998JA000437}

% type= article
\bibitem[{K.~W. Ogilvie {et~al.}(1995)Ogilvie, Chornay, Fritzenreiter,
  {et~al.}}]{ogilvie1995}
Ogilvie, K.~W., Chornay, D.~J., Fritzenreiter, R.~J., {et~al.} 1995,
  \bibinfo{title}{{SWE}, a comprehensive plasma instrument for the {WIND}
  spacecraft,} Space Science Reviews, 71, 55, \dodoi{10.1007/BF00751326}

% type= techreport
\bibitem[{W.~P. Olson \& K.~A. Pfitzer(1977)Olson \& Pfitzer}]{olson1977}
Olson, W.~P., \& Pfitzer, K.~A. 1977, Magnetospheric magnetic field modeling,
  Annual scientific report, afosr contract f44620-75-c-0033, McDonnell Douglas
  Astronautics Company

% type= article
\bibitem[{L.~G. Ozeke {et~al.}(2014)Ozeke, Mann, Murphy, Rae, \&
  Milling}]{ozeke2014}
Ozeke, L.~G., Mann, I.~R., Murphy, K.~R., Rae, I.~J., \& Milling, D.~K. 2014,
  \bibinfo{title}{Analytic expressions for {ULF} wave radiation belt radial
  diffusion coefficients,} Journal of Geophysical Research: Space Physics, 119,
  1587, \dodoi{10.1002/2013JA019204}

% type= inproceedings
\bibitem[{A. Paszke {et~al.}(2019)Paszke, Gross, Massa, {et~al.}}]{paszke2019}
Paszke, A., Gross, S., Massa, F., {et~al.} 2019, \bibinfo{title}{{PyTorch}: an
  imperative style, high-performance deep learning library,} in Advances in
  Neural Information Processing Systems 32 (Curran Associates, Inc.),
  8024--8035

% type= article
\bibitem[{E. Perez {et~al.}(2018)Perez, Strub, de~Vries, Dumoulin, \&
  Courville}]{perez2018}
Perez, E., Strub, F., de~Vries, H., Dumoulin, V., \& Courville, A. 2018,
  \bibinfo{title}{{FiLM}: Visual reasoning with a general conditioning layer,}
  Proceedings of the AAAI Conference on Artificial Intelligence, 32, 3942,
  \dodoi{10.1609/aaai.v32i1.11671}

% type= article
\bibitem[{R. {Pires de Lima} {et~al.}(2020){Pires de Lima}, Chen, \&
  Lin}]{piresdelima2020}
{Pires de Lima}, R., Chen, Y., \& Lin, Y. 2020, \bibinfo{title}{Forecasting
  Megaelectron-Volt Electrons Inside {Earth's} Outer Radiation Belt: {PreMevE}
  2.0 Based on Supervised Machine Learning Algorithms,} Space Weather, 18,
  e2019SW002399, \dodoi{10.1029/2019SW002399}

% type= article
\bibitem[{M. Raissi {et~al.}(2019)Raissi, Perdikaris, \&
  Karniadakis}]{raissi2019}
Raissi, M., Perdikaris, P., \& Karniadakis, G.~E. 2019,
  \bibinfo{title}{Physics-informed neural networks: A deep learning framework
  for solving forward and inverse problems involving nonlinear partial
  differential equations,} Journal of Computational Physics, 378, 686,
  \dodoi{10.1016/j.jcp.2018.10.045}

% type= article
\bibitem[{G.~D. Reeves {et~al.}(2003)Reeves, McAdams, Friedel, \&
  O'Brien}]{reeves2003}
Reeves, G.~D., McAdams, K.~L., Friedel, R. H.~W., \& O'Brien, T.~P. 2003,
  \bibinfo{title}{Acceleration and loss of relativistic electrons during
  geomagnetic storms,} Geophysical Research Letters, 30, 1529,
  \dodoi{10.1029/2002GL016513}

% type= article
\bibitem[{G.~D. Reeves {et~al.}(2013)Reeves, Spence, Henderson,
  {et~al.}}]{reeves2013}
Reeves, G.~D., Spence, H.~E., Henderson, M.~G., {et~al.} 2013,
  \bibinfo{title}{Electron acceleration in the heart of the {Van Allen}
  radiation belts,} Science, 341, 991, \dodoi{10.1126/science.1237743}

% type= article
\bibitem[{J.-F. Ripoll {et~al.}(2020)Ripoll, Claudepierre, Ukhorskiy, Colpitts,
  Li, Fennell, \& Crabtree}]{ripoll2020}
Ripoll, J.-F., Claudepierre, S.~G., Ukhorskiy, A.~Y., {et~al.} 2020,
  \bibinfo{title}{Particle dynamics in the {Earth's} radiation belts: Review of
  current research and open questions,} Journal of Geophysical Research: Space
  Physics, 125, e2019JA026735, \dodoi{10.1029/2019JA026735}

% type= book
\bibitem[{J.~G. Roederer(1970)Roederer}]{roederer1970}
Roederer, J.~G. 1970, Dynamics of Geomagnetically Trapped Radiation (Berlin:
  Springer-Verlag)

% type= book
\bibitem[{M. Schulz \& L.~J. Lanzerotti(1974)Schulz \& Lanzerotti}]{schulz1974}
Schulz, M., \& Lanzerotti, L.~J. 1974, Physics and Chemistry in Space, Vol.~7,
  Particle Diffusion in the Radiation Belts (Berlin: Springer-Verlag),
  \dodoi{10.1007/978-3-642-65675-0}

% type= article
\bibitem[{Y. Shprits {et~al.}(2007)Shprits, Kondrashov, Chen, Thorne, Ghil,
  Friedel, \& Reeves}]{shprits2007}
Shprits, Y., Kondrashov, D., Chen, Y., {et~al.} 2007,
  \bibinfo{title}{Reanalysis of relativistic radiation belt electron fluxes
  using {CRRES} satellite data, a radial diffusion model, and a {Kalman}
  filter,} Journal of Geophysical Research, 112, A12216,
  \dodoi{10.1029/2007JA012579}

% type= article
\bibitem[{Y.~Y. Shprits {et~al.}(2009)Shprits, Subbotin, \& Ni}]{shprits2009}
Shprits, Y.~Y., Subbotin, D.~A., \& Ni, B. 2009, \bibinfo{title}{Evolution of
  electron fluxes in the outer radiation belt computed with the {VERB} code,}
  Journal of Geophysical Research, 114, A11209, \dodoi{10.1029/2008JA013784}

% type= article
\bibitem[{J.-H. Shue {et~al.}(1998)Shue, Song, Russell, {et~al.}}]{shue1998}
Shue, J.-H., Song, P., Russell, C.~T., {et~al.} 1998,
  \bibinfo{title}{Magnetopause location under extreme solar wind conditions,}
  Journal of Geophysical Research, 103, 17691, \dodoi{10.1029/98JA01103}

% type= article
\bibitem[{D.~G. Sibeck {et~al.}(1987)Sibeck, McEntire, Lui, Lopez, \&
  Krimigis}]{sibeck1987}
Sibeck, D.~G., McEntire, R.~W., Lui, A. T.~Y., Lopez, R.~E., \& Krimigis, S.~M.
  1987, \bibinfo{title}{Magnetic field drift shell splitting: Cause of unusual
  dayside particle pitch angle distributions during storms and substorms,}
  Journal of Geophysical Research, 92, 13485, \dodoi{10.1029/JA092iA12p13485}

% type= article
\bibitem[{P.~J.~A. {Sim{\~o}es} {et~al.}(2024){Sim{\~o}es}, {Fletcher},
  {Hudson}, {Kerr}, {Penn}, \& {Lopez}}]{Simoes2024MNRAS.532..705S}
{Sim{\~o}es}, P. J.~A., {Fletcher}, L., {Hudson}, H.~S., {et~al.} 2024,
  \bibinfo{title}{{Precise timing of solar flare footpoint sources from
  mid-infrared observations},} \mnras, 532, 705, \dodoi{10.1093/mnras/stae1511}

% type= article
\bibitem[{V. Souza {et~al.}(2017)Souza, Lopez, Jauer, Sibeck, Pham, Da~Silva,
  Marchezi, Alves, Koga, Medeiros, {et~al.}}]{souza2017acceleration}
Souza, V., Lopez, R., Jauer, P., {et~al.} 2017, \bibinfo{title}{Acceleration of
  radiation belt electrons and the role of the average interplanetary magnetic
  field Bz component in high-speed streams,} Journal of Geophysical Research:
  Space Physics, 122, 10084, \dodoi{10.1002/2017JA024187}

% type= article
\bibitem[{V.~M. Souza {et~al.}(2016)Souza, Vieira, Medeiros,
  {et~al.}}]{souza2016}
Souza, V.~M., Vieira, L. E.~A., Medeiros, C., {et~al.} 2016, \bibinfo{title}{A
  neural network approach for identifying particle pitch angle distributions in
  {Van Allen Probes} data,} Space Weather, 14, 275,
  \dodoi{10.1002/2015SW001349}

% type= article
\bibitem[{E.~C. Stone {et~al.}(1998)Stone, Frandsen, Mewaldt, Christian,
  Margolies, Ormes, \& Snow}]{stone1998}
Stone, E.~C., Frandsen, A.~M., Mewaldt, R.~A., {et~al.} 1998,
  \bibinfo{title}{The Advanced Composition Explorer,} Space Science Reviews,
  86, 1, \dodoi{10.1023/A:1005082526237}

% type= article
\bibitem[{D.~A. Subbotin \& Y.~Y. Shprits(2009)Subbotin \&
  Shprits}]{subbotin2009}
Subbotin, D.~A., \& Shprits, Y.~Y. 2009, \bibinfo{title}{Three-dimensional
  modeling of the radiation belts using the {Versatile Electron Radiation Belt
  (VERB)} code,} Space Weather, 7, S10001, \dodoi{10.1029/2008SW000452}

% type= article
\bibitem[{D.~A. Subbotin {et~al.}(2010)Subbotin, Shprits, \& Ni}]{subbotin2010}
Subbotin, D.~A., Shprits, Y.~Y., \& Ni, B. 2010,
  \bibinfo{title}{Three-dimensional {VERB} radiation belt simulations including
  mixed diffusion,} Journal of Geophysical Research, 115, A03205,
  \dodoi{10.1029/2009JA015070}

% type= inproceedings
\bibitem[{M. Tancik {et~al.}(2020)Tancik, Srinivasan, Mildenhall,
  Fridovich-Keil, Raghavan, Singhal, Ramamoorthi, Barron, \& Ng}]{tancik2020}
Tancik, M., Srinivasan, P.~P., Mildenhall, B., {et~al.} 2020,
  \bibinfo{title}{Fourier features let networks learn high frequency functions
  in low dimensional domains,} in Advances in Neural Information Processing
  Systems, Vol.~33, 7537--7547.
\newblock \doarXiv{2006.10739}

% type= article
\bibitem[{E.~I. Tanskanen(2009)Tanskanen}]{tanskanen2009}
Tanskanen, E.~I. 2009, \bibinfo{title}{A comprehensive high-throughput analysis
  of substorms observed by {IMAGE} magnetometer network: Years 1993--2003
  examined,} Journal of Geophysical Research: Space Physics, 114, A05204,
  \dodoi{10.1029/2008JA013682}

% type= article
\bibitem[{M. Temerin \& X. Li(2002)Temerin \& Li}]{temerin2002}
Temerin, M., \& Li, X. 2002, \bibinfo{title}{A new model for the prediction of
  {Dst} on the basis of the solar wind,} Journal of Geophysical Research, 107,
  1472, \dodoi{10.1029/2001JA007532}

% type= article
\bibitem[{R.~M. Thorne {et~al.}(2013)Thorne, Li, Ni, {et~al.}}]{thorne2013}
Thorne, R.~M., Li, W., Ni, B., {et~al.} 2013, \bibinfo{title}{Rapid local
  acceleration of relativistic radiation-belt electrons by magnetospheric
  chorus,} Nature, 504, 411, \dodoi{10.1038/nature12889}

% type= article
\bibitem[{B.~T. Tsurutani \& W.~D. Gonzalez(1987)Tsurutani \&
  Gonzalez}]{tsurutani1987}
Tsurutani, B.~T., \& Gonzalez, W.~D. 1987, \bibinfo{title}{The cause of
  high-intensity long-duration continuous {AE} activity ({HILDCAAs}):
  Interplanetary {Alfv\'en} wave trains,} Planetary and Space Science, 35, 405,
  \dodoi{10.1016/0032-0633(87)90097-3}

% type= article
\bibitem[{W. Tu {et~al.}(2013)Tu, Cunningham, Chen, Henderson, Camporeale, \&
  Reeves}]{tu2013}
Tu, W., Cunningham, G.~S., Chen, Y., {et~al.} 2013, \bibinfo{title}{Modeling
  radiation belt electron dynamics during {GEM} challenge intervals with the
  {DREAM3D} diffusion model,} Journal of Geophysical Research: Space Physics,
  118, 6197, \dodoi{10.1002/jgra.50560}

% type= article
\bibitem[{D.~L. Turner {et~al.}(2012)Turner, Shprits, Hartinger, \&
  Angelopoulos}]{turner2012}
Turner, D.~L., Shprits, Y., Hartinger, M., \& Angelopoulos, V. 2012,
  \bibinfo{title}{Explaining sudden losses of outer radiation belt electrons
  during geomagnetic storms,} Nature Physics, 8, 208, \dodoi{10.1038/nphys2185}

% type= phdthesis
\bibitem[{L.~E.~A. Vieira(2002)Vieira}]{vieira2002}
Vieira, L. E.~A. 2002, \bibinfo{title}{Estruturas geoefetivas e a previs{\~a}o
  de tempestades magn{\'e}ticas intensas,} PhD thesis, Instituto Nacional de
  Pesquisas Espaciais (INPE), S{\~a}o Jos{\'e} dos Campos, Brazil

% type= article
\bibitem[{L.~E.~A. Vieira {et~al.}(2004)Vieira, Gonzalez, Echer, \&
  Tsurutani}]{vieira2004}
Vieira, L. E.~A., Gonzalez, W.~D., Echer, E., \& Tsurutani, B.~T. 2004,
  \bibinfo{title}{Storm-intensity criteria for several classes of the driving
  interplanetary structures,} Solar Physics, 223, 245,
  \dodoi{10.1007/s11207-004-1163-2}

% type= article
\bibitem[{L.~E.~A. Vieira {et~al.}(2003)Vieira, Gonzalez, Echer, Guarnieri,
  Prestes, Gonzalez, Santos, Dal~Lago, \& Schuch}]{vieira2003}
Vieira, L. E.~A., Gonzalez, W.~D., Echer, E., {et~al.} 2003,
  \bibinfo{title}{Multi-scale analysis of the geomagnetic symmetric index
  ({Sym}),} Solar Physics, 217, 383, \dodoi{10.1023/B:SOLA.0000006858.86646.9f}

% type= article
\bibitem[{P. Virtanen {et~al.}(2020)Virtanen, Gommers, Oliphant,
  {et~al.}}]{virtanen2020}
Virtanen, P., Gommers, R., Oliphant, T.~E., {et~al.} 2020,
  \bibinfo{title}{{SciPy} 1.0: fundamental algorithms for scientific computing
  in {Python},} Nature Methods, 17, 261, \dodoi{10.1038/s41592-019-0686-2}

% type= article
\bibitem[{P. Wintoft \& M. Wik(2018)Wintoft \& Wik}]{wintoft2018}
Wintoft, P., \& Wik, M. 2018, \bibinfo{title}{Evaluation of {Kp} and {Dst}
  predictions using {ACE} and {DSCOVR} solar wind data,} Space Weather, 16,
  1972, \dodoi{10.1029/2018SW001994}

% type= article
\bibitem[{G.~L. Wrenn \& R.~J.~K. Smith(1996)Wrenn \& Smith}]{wrenn1996}
Wrenn, G.~L., \& Smith, R. J.~K. 1996, \bibinfo{title}{Probability factors
  governing {ESD} effects in geosynchronous orbit,} IEEE Transactions on
  Nuclear Science, 43, 2783, \dodoi{10.1109/23.556867}

\end{thebibliography}
\bibliographystyle{aasjournalv7}

\end{document}